\pdfoutput=1
\documentclass[11pt]{article}

\usepackage[journal=jcap, stage=submission, logging=stdout]{jsty3-author}
\AtBeginDocument{\nolinenumbers}

\usepackage{longtable}
\usepackage{booktabs}
\usepackage[normalem]{ulem}
\usepackage{comment}
\usepackage{tipa}
\DeclareFontFamily{T3}{lmr}{}
\DeclareFontShape{T3}{lmr}{m}{n}{<-> tipa10}{}
\usepackage{upgreek}

\usepackage{orcidlink}
\usepackage{rorlink}

\DeclareMathAlphabet{\mathpzc}{OT1}{pzc}{m}{it}
\newcommand{\glat}{\mathpzc{b}}

\title{Gamma rays from dark matter annihilation in the triaxial halo of the Milky Way}

\author{a \orcidlink{0009-0000-5589-8311}}{Margherita Scuderi}{mscuderi@lpthe.jussieu.fr}{}
\author{a \orcidlink{0000-0003-0268-463X}}{Silvia Manconi }{manconi@lpthe.jussieu.fr}{}
\author{\ a \orcidlink{0000-0002-4264-6323}}{Marco Cirelli}{marco.cirelli@gmail.com}{}

\affiliation{a}{
    Laboratoire de Physique Théorique et Hautes Énergies (LPTHE)~\rorlink{https://ror.org/01r9htc13},\\
    CNRS \& Sorbonne Université,\
    4 Place Jussieu, Paris, France
}

\abstract{Recent results from Galactic astrometric surveys, such as {\sc Gaia}, and from hydrodynamical cold dark matter simulations of Milky Way-like galaxies have shown that the Galactic dark matter halo likely deviates from spherical symmetry. Its shape and orientation may constitute an additional significant source of modelling uncertainty for indirect dark matter searches. 
In this work we explore parametric density profiles with arbitrary triaxial halo shapes and orientations and predict the corresponding gamma-ray flux maps as observed from Earth. 
We  inspect the different triaxial Galactic dark matter halo configurations by means of pixel-wise morphological difference estimators.
This allows to quantify which haloes  yield annihilation signals whose morphologies are degenerate with, or clearly distinguishable from, a spherical benchmark, and therefore assess which configurations would need a dedicated template to be  properly investigated in gamma-ray indirect dark matter searches. Furthermore, we separate the role of the shape and orientation parameters from that of the profile scale parameters in their interplay to generate an annihilation signal and find that, except for specific close-to-spherical cases where the orientation seems to play a fundamental role, the most relevant parameters are the two axis ratios. This morphological study is carried out at the level of the projected two-dimensional $J$-factor map of the inner Galactic region, without assuming any specific particle physics model or instrument response functions, in order to provide a baseline framework that can be tailored to the requirements of specific indirect detection studies. 
Results are compared to halo shape and orientation constraints coming from our survey of recent results from observations and cosmological simulations.
}

\begin{document}

\vspace{10pt}

\tableofcontents

\vspace{10pt}

\section{Introduction}
\label{sec:introduction}
Dark Matter (DM) still eludes our attempts
to detect non-gravitational signals that
could shed light on its nature (for a recent summary, see~\cite{Cirelli:2024ssz}). 
The current quest is highly diversified, ranging from direct detection laboratory experiments and particle colliders, to searches in cosmological and astrophysical observations. 
These latter searches are defined as \textit{indirect}, as they aim at unveiling the nature of DM indirectly through detecting the products of DM interactions in astrophysical environments, in the form of stable Standard Model particles such as photons at different energies, neutrinos and charged cosmic rays.
Among these messengers, gamma rays are particularly appealing as they travel in straight lines and are almost unabsorbed over Galactic length scales. 

Gamma rays can be produced through prompt emission from DM annihilations and decays, as well as from subsequent secondary emission from the primary particles in the astrophysical environment. 
Many well-motivated particle DM models predict the production of gamma rays from DM interactions. 
However, for the purpose of many phenomenological analyses, the gamma-ray fluxes are computed and tested against data in a model-independent way, benchmarking on a number of representative primary annihilation/decay channels that could be combined to reproduce specific DM model realisations.  

\medskip

Gamma-ray searches for indirect DM signals focus on targets  with expected high DM density and/or low expected astrophysical backgrounds ranging from Galactic (e.g. the satellite galaxies of the Milky Way~\cite{McDaniel:2023bju,Fermi-LAT:2025gei}) to extragalactic distances (e.g. galaxy clusters~\cite{Han:2012uw,DiMauro:2023qat}). 
The DM halo of the Milky Way, and in particular the Galactic Centre (GC) region,  provides a particularly promising target for indirect detection searches, owing to its proximity and the availability of detailed observational data at GeV and TeV energies from experiments such as the {\sc Fermi}-Large Area Telescope ({\sc Lat})~\cite{TheFermi-LAT:2015kwa} and {\sc Hess}~\cite{HESS:2026ila}. 

Regardless of the underlying DM particle physics model, the expected gamma-ray emission from DM interactions depends on the DM density integrated along the line of sight (l.o.s.), making the spatial distribution of the halo a key ingredient in predicting the signal. 
In the case of DM annihilation, this is quantified by the so-called $J$-factor, obtained from the DM density squared integrated along the l.o.s.~\cite{Bergstr_m_1998}.  
Spherically symmetric density profiles are commonly adopted in indirect DM searches as a reference description of the Galactic DM halo~\cite{1980_Peebles, Binney_Tremaine, KUHLEN201250}.  
Benchmarks include the Navarro--Frenk--White (NFW) profile~\cite{Navarro_Frenk_White_1996} and its generalised version~\cite{Zhao_1996}, Einasto~\cite{Einasto_1965}, Burkert~\cite{Burkert_1995} and isothermal~\cite{Begeman_1991} profiles, different primarily in their  behaviour in the inner few tens of parsecs towards the GC. 

\medskip

However, departure from spherical symmetry is expected in realistic DM haloes (see references in section~\ref{sec:state_of_the_art}). This can be the result of DM interactions with baryons, of galaxy formation history or of the microscopic nature of DM.
Departures from spherical symmetry are corroborated by recent results from Galactic astrometric surveys, and from hydrodynamical cold DM simulations.
Data from astrometric surveys such as {\sc Gaia} can constrain the gravitational field of the Galaxy by using dynamical measurements of stars, globular clusters and stellar streams moving in it. Their observed positions and velocities constrain the gravitational potential and, through it, the mass distribution.
Cosmological simulations, which follow the growth of DM haloes from
primordial fluctuations, can predict the shapes and orientations expected for Milky Way-like
systems, with or without baryons. However, neither dynamical constraints nor cosmological simulations single out a unique shape or orientation of the Milky Way halo, as greatly detailed in the rest of this paper. 
All this motivates a systematic study of Milky Way DM halo geometries that go beyond spherical symmetry, and of their consequences for indirect searches. 

\medskip

The long-standing Galactic Centre excess (GCE from now on), detected in {\sc Fermi-Lat} data at GeV energies~\cite{Goodenough:2009gk,Vitale:2009hr,Hooper:2010mq,Hooper:2011ti,Abazajian:2012pn,Gordon:2013vta,Zhou:2014lva,Calore:2014xka,Daylan:2014rsa,TheFermi-LAT:2015kwa,DiMauro2021,Murgia:2020dzu} and independently confirmed also by the {\sc Dampe} experiment~\cite{DAMPE:2025ndf}, further motivates our studies. 
Its nature remains debated, with the two primary interpretations currently investigated  being either a truly diffuse emission coming from annihilating DM, or a population of faint point sources, specifically millisecond pulsar-like sources in the stellar bulge~\cite{Abazajian:2010zy,Gordon:2013vta,Yuan:2014rca,Petrovic:2014xra}.
In order to disentangle the different hypotheses concerning its origin, the study of the morphology of the excess has proven useful, even if hampered by systematics connected to the modelling of the Galactic diffuse emission~\cite{Song:2024iup}. 
A spherical generalised NFW profile has been used to model the DM hypothesis in most previous studies, as opposed to a stellar-like morphology tracing the stellar bulge of the Milky Way. The latter, predicting a specific non-spherically symmetric signal in the sky~\cite{Coleman:2019kax}, is consistently found to better explain the GCE once the residual mismodelling from the Galactic diffuse emission is robustly reduced~\cite{Bartels_bulgelum,Macias:2016nev,Macias:2019omb,Calore:2021jvg,Manconi:2024tgh,Song:2024iup,Manconi:2025ogr}. However, a number of recent results from cosmological simulations of Milky Way-like galaxies suggest that a certain level of non-sphericity could also be associated with annihilating DM at the GC~\cite{hussein2025theoreticalpredictionsinnerdark,McKeown_2025,Muru:2025vpz,Abazajian_2026}. 
While a number of recent studies have explored the relevance of specific non-spherical geometries for the predicted DM annihilation morphology at the GC~\cite{McKeown_2025,Hu:2026apn,Abazajian:2026zgg}, 
a systematic exploration of the parameter space of intrinsic shapes and orientations currently allowed by dynamical constraints and simulations, independently of a specific simulation or a direct fit to gamma-ray data, has not been performed yet. 

\medskip

In this work, we investigate how the geometry of the underlying Galactic DM density distribution affects the gamma-ray annihilation signal received at Earth, focusing on  the inner Galactic region. Our goal is to identify which DM halo shapes and orientations yield annihilation signals morphologically degenerate with, or clearly distinguishable from, a spherical reference. Our work extends and generalises previous attempts to quantify these effects for gamma-ray observations~\cite{Bernal2016,Eckner:2022swf,McKeown_2025,Hu:2026apn}, which were focused on specific realisations of DM halo morphologies.
Triaxial DM haloes are modelled by using a parametric generalisation of a spherical density profile, and introducing an ellipsoidal radius, which fixes the intrinsic shape of the halo in terms of its axis ratios $(b,c)$, described in detail in section~\ref{sec:formalism}. 
To characterise a generic halo orientation, three right-handed rotation angles are also introduced. The intrinsic shape and the orientation of the halo are two independent ingredients of the model. While $(b,c)$ determine the relative
lengths of the principal axes, the three additional angles are required to specify their orientation with respect to the galactocentric reference frame.

The current status of the estimates on the halo shape and orientation from dynamical measurements and simulations is reviewed and discussed in section~\ref{sec:state_of_the_art}, by introducing a unified convention for their geometries. 
We then establish in section~\ref{sec:analysis} the methodology adopted to compute the $J$-factors, and to quantify the impact of the DM halo geometry on the resulting annihilation signal morphology. 
A  pixel-wise morphological difference estimator is introduced  to perform the comparison with a reference template, which in this work we consider to be a spherical DM halo.  This comparison is performed at the level of the projected two-dimensional $J$-factor map of the inner Galactic region. 
In fact, since the $J$-factor map effectively captures the dependence of the gamma-ray signal on the spatial distribution of DM in the Galaxy, we use it as a proxy for the expected morphological differences. 
We thus do not assume any specific DM particle physics model or instrument response functions, with the aim of building a generic framework that can be tailored to  specific DM models, gamma-ray energy ranges and corresponding observatories. 

Our results are discussed in section~\ref{sec:results}. 
To isolate and investigate the effect of the intrinsic shape and orientation of the DM halo, we first set the scale parameters of each DM profile ($r_s, \rho_s$) to reference values. 
We then consider the impact of physically calibrated scale parameters that reproduce the observed local DM density and virial mass. To capture the minimum, maximum and overall averaged behaviour of the $J$-factor maps for the full space of halo shape and orientation parameters, various morphological difference estimators are introduced. 
Finally, the trends in our results are compared to the halo shape and orientation constraints coming from dynamical measurements and cosmological simulations.
Conclusions and prospects of our work are summarised in section~\ref{sec:conclusions}. 

\medskip 

\section{Triaxial dark matter halo modelling} 
\label{sec:formalism}
In this section, we introduce the formalism that we employ to describe, rotate and modify the Galactic DM haloes. We begin by recalling the definitions and normalisation conditions for standard, spherically symmetric profiles, then we delve into the details of the generalisation to triaxial haloes.

\subsection{Spherically symmetric dark matter haloes}
\label{sec:spherical_haloes}
Among the most widely used parametrisations are the NFW~\cite{Navarro_Frenk_White_1996}, Einasto~\cite{Einasto_1965}, Burkert~\cite{Burkert_1995} and isothermal~\cite{Begeman_1991} profiles. Their characteristic shapes differ primarily in their  behaviour in the inner Galaxy: the NFW profile exhibits a central cusp, the Einasto profile has a smoothly varying logarithmic slope, whereas the Burkert and isothermal profiles possess a central core.
In the following, we will focus specifically on the generalised NFW (gNFW) profile~\cite{Zhao_1996}, which can be written as:
\begin{equation}
    \rho_{\mathrm{gNFW}}(r)
    =
    \frac{\rho_s}
    {\left(r/r_s\right)^{\text{\textramshorns} }
    \left(1+r/r_s\right)^{3-\text{\textramshorns}}},
    \label{eq:gnfw_spherical}
\end{equation}
where $r$ is the galactocentric distance, $r_s$ is the scale radius,
$\rho_s$ is the scale density and \text{\textramshorns} determines the inner
logarithmic slope. 
The standard NFW profile corresponds to
$\text{\textramshorns} =1$. 

\medskip

The parameters entering these profiles can be determined by
observations of the Milky Way, including stellar kinematics, rotation curves and local measurements of the Galactic gravitational potential.
In particular, the local DM density at the position of the Sun, $\rho_\odot$, provides an important normalisation condition. 
Following~\cite{Cirelli:2024ssz}, we adopt   
\begin{equation}
    \rho_\odot \equiv \rho(r_\odot)
    = (0.40\pm0.10)~\mathrm{GeV\,cm^{-3}},
    \label{eq:rho_sun}
\end{equation}
where $r_\odot = 8.277 \pm 0.031~\mathrm{kpc}$ is the distance of the Sun from the GC~\cite{Gravity_2022}.

An additional normalisation condition is provided by the estimate of the total DM mass in the Galaxy ($M_{200}^{\mathrm{DM}}$) within the virial radius. Following again~\cite{Cirelli:2024ssz} (see also~\cite{Cautun_2020}), we assume   
\begin{equation}
    M_{200}^{\mathrm{DM}}
    = (1.0\pm0.25)\times10^{12}\,M_\odot,
    \label{eq:M200}
\end{equation}
with a virial radius of $r_{200} = 200~\mathrm{kpc}$.
These two conditions can be used to determine the scale parameters, $r_s$ and $\rho_s$, of the different spherical density profiles.

\subsection{Triaxial parametrisation}
\label{sec:triaxial_parametrisation}
To describe triaxial DM density distributions, as done in Jing and Suto (2002)~\cite{Jing_2002} and many more afterwards (see section~\ref{sec:state_of_the_art}), we  generalise the spherical density
profiles by introducing a triaxial, or ellipsoidal, radius.
Let $(x_h,y_h,z_h)$ denote cartesian coordinates in the principal-axis
frame of the halo. We define
\begin{equation}
    r_h^2
    =
    \left(\frac{x_h}{a}\right)^2
    +
    \left(\frac{y_h}{b}\right)^2
    +
    \left(\frac{z_h}{c}\right)^2,
    \label{eq:ellipsoidal_radius}
\end{equation}
where $a\geq b\geq c$ are the major, intermediate and minor
semi-axis scale factors of the ellipsoid, respectively. The density is then expressed
as
\begin{equation}
    \rho=\rho(r_h),
    \label{eq:triaxial_density}
\end{equation}
so that the spherical profiles introduced above can be generalised
by replacing the spherical radius $r$ with the ellipsoidal radius
$r_h$.
Since a common rescaling of all three axes can be absorbed into the
definition of the radial scale, we set $a=1$, so that $b$ and $c$ directly give the intermediate-to-major and
minor-to-major axis ratios. The intrinsic shape is then fully characterised by
\begin{equation}
    (b,c)\,\,\,\,\text{with} \,\,\,\,0<c\leq b\leq a=1.
    \label{eq:axis_ratios}
\end{equation}
In the literature these axis ratios are often denoted by $p\equiv b/a$ and $q\equiv c/a$, a notation that
we use only in section~\ref{sec:state_of_the_art} and appendix~\ref{app:conversion_formalism}.

With this convention, the ellipsoidal radius becomes
\begin{equation}
    r_h^2=x_h^2+\frac{y_h^2}{b^2}
    +\frac{z_h^2}{c^2}.
    \label{eq:ellipsoidal_radius_normalised}
\end{equation}
The spherical limit is recovered for $b=c=1$, whereas $b=1$ and
$c<1$ describe an oblate configuration, and $b=c<1$ a prolate
configuration.
Thus $(b,c)$ determine the relative lengths of the principal axes, i.e.~the {\em intrinsic shape} of the halo. The other independent ingredient needed to fully characterise a halo is its {\em orientation} with respect to the galactocentric reference frame. For this, one needs three additional angles, as we proceed to discuss next.

\subsection{Coordinate systems and halo orientation}
\label{sec:coordinate_systems}
\begin{figure*}[!t]
    \centering
    \includegraphics[width=\textwidth]{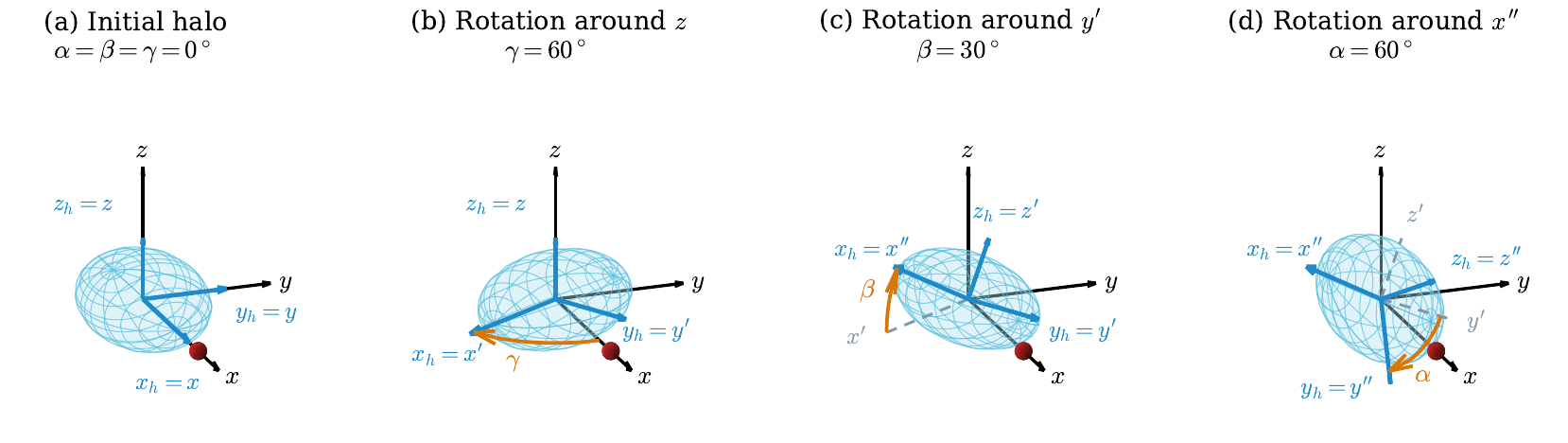}
    \caption{\em Sequence of {\bfseries rotations defining the halo orientation}, shown for
    $(\alpha, \beta, \gamma)=(60^\circ, 30^\circ, 60^\circ)$. Black arrows: fixed galactocentric axes $(x, y, z)$; blue arrows: halo principal axes
    $(x_h, y_h, z_h)$; grey dashed arrows: axes before the last rotation; orange
    arcs: the angle applied at each step; red sphere: Sun. (a)~Initial halo, $\alpha=\beta=\gamma=0^\circ$.
    (b)~Rotation by $\gamma$ around $z$ ($x\rightarrow x'$).
    (c)~Rotation by $\beta$ around $y'$ ($x'\rightarrow x''$).
    (d)~Rotation by $\alpha$ around $x''$ ($y'\rightarrow y''$). The ellipsoid has
    axis ratios $b=0.7$, $c=0.5$.}
    \label{fig:euler_sequence}
\end{figure*}

\begin{figure}[!t]
    \centering
    \includegraphics[width=0.8\textwidth]{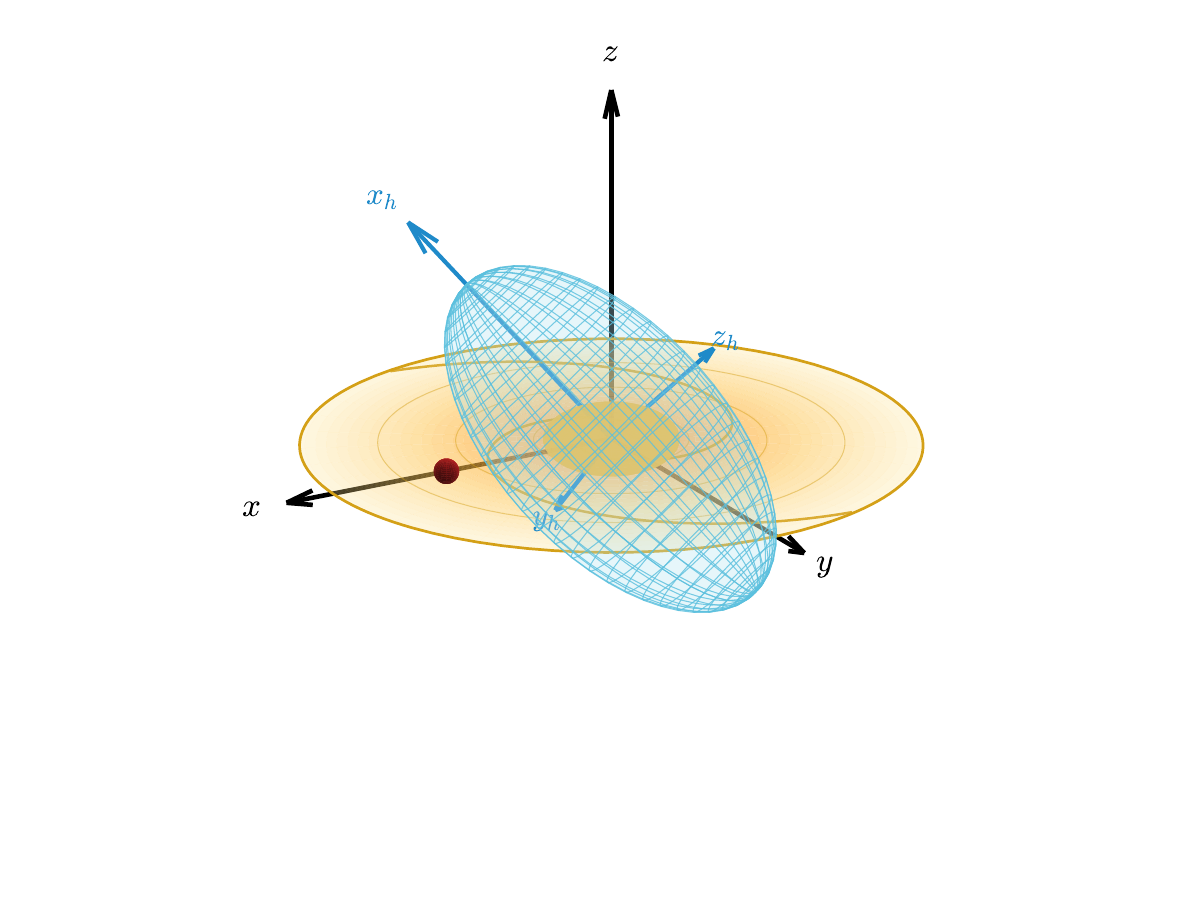}
    \vspace{-2.75cm}
    \caption{\em Schematic of the {\bfseries adopted geometry}. The ellipsoid (light blue) represents an inner isodensity contour of the DM halo, illustrating its orientation with respect to the Galactic disc (yellow) and the galactocentric coordinate frame $(x,y,z)$ (black). The Sun (red) lies on the positive galactocentric $x$-axis, and the Galactic disc lies in the $x$--$y$ plane. The halo principal-axis frame $(x_h,y_h,z_h)$ is rotated with respect to the galactocentric frame by the Euler angles $(\alpha,\beta,\gamma)=(0^\circ,45^\circ,45^\circ)$; the ellipsoid has axis ratios $b=0.7$ and $c=0.5$.}
    \label{fig:halo_geometry}
\end{figure}

We adopt a right-handed galactocentric cartesian  reference frame $(x,y,z)$, with its origin at the GC and the Sun located
on the positive $x$-axis:
\begin{equation}
    \mathbf{x}_\odot=(r_\odot,0,0).
    \label{eq:sun_Galactocentric}
\end{equation}
The $z$-axis is perpendicular to the Galactic plane. We introduce a
heliocentric cartesian frame $(X,Y,Z)$, with its origin at the Sun and axes parallel to those of the galactocentric frame. The two coordinate systems are therefore related by a simple translation:
\begin{equation}
    \mathbf{r}
    =
    \begin{pmatrix}x\\y\\z\end{pmatrix}
    =
    \begin{pmatrix}r_\odot\\0\\0\end{pmatrix}
    +
    \begin{pmatrix}X\\Y\\Z\end{pmatrix}.
    \label{eq:translation}
\end{equation}
The heliocentric cartesian coordinates can then be expressed in terms of the standard galactic coordinates $(s,\ell,\glat)$, where $s$ denotes the heliocentric distance, and $\ell$ and $\glat$ are the galactic longitude and latitude, respectively. Along a given line of sight, we adopt the convention
\begin{equation}
    \begin{cases}
    X=-s\cos \glat \cos\ell,\\
    Y=-s\cos \glat \sin\ell,\\
    Z=s\sin \glat.
    \end{cases}
    \label{eq:heliocentric_coordinates}
\end{equation}
Let us now consider a generic DM halo, with a generic orientation. Its principal-axis frame is related to the galactocentric frame
through three right-handed rotations, with Euler angles
$(\alpha,\beta,\gamma)$. We define
\begin{equation}
    \mathbf{r}_h
    =
    R(\alpha,\beta,\gamma)\,\mathbf{r},
    \qquad
    R(\alpha,\beta,\gamma)
    =
    R_x(\alpha)R_y(\beta)R_z(\gamma).
    \label{eq:rotation_convention}
\end{equation}
The standard rotation matrices are
\begin{equation}
    R_x(\alpha)=
    \begin{pmatrix}
    1&0&0\\
    0&\cos\alpha&-\sin\alpha\\
    0&\sin\alpha&\cos\alpha
    \end{pmatrix},\,\,\,\,\,R_y(\beta)=
    \begin{pmatrix}
    \cos\beta&0&\sin\beta\\
    0&1&0\\
    -\sin\beta&0&\cos\beta
    \end{pmatrix}, \,\,\,\,\,R_z(\gamma)=
    \begin{pmatrix}
    \cos\gamma&-\sin\gamma&0\\
    \sin\gamma&\cos\gamma&0\\
    0&0&1
    \end{pmatrix}.
    \label{eq:Rot_matrices}
\end{equation}
Writing $c_\theta=\cos\theta$ and $s_\theta=\sin\theta$, their
product is
\begin{equation}
R(\alpha, \beta, \gamma)=
\begin{pmatrix}
c_\beta c_\gamma & -c_\beta s_\gamma & s_\beta\\
c_\alpha s_\gamma+s_\alpha s_\beta c_\gamma
&
c_\alpha c_\gamma-s_\alpha s_\beta s_\gamma
&
-s_\alpha c_\beta\\
s_\alpha s_\gamma-c_\alpha s_\beta c_\gamma
&
s_\alpha c_\gamma+c_\alpha s_\beta s_\gamma
&
c_\alpha c_\beta
\end{pmatrix}.
\label{eq:full_rotation_matrix}
\end{equation}
The rotation $R(\alpha,\beta,\gamma)$ can be read as a sequence of three
intrinsic rotations of the halo frame, applied in the order
$\gamma\rightarrow\beta\rightarrow\alpha$, each around an axis of the frame
produced by the previous step (figure~\ref{fig:euler_sequence}). We start from a
halo whose principal axes coincide with the galactocentric ones,
$(x_h,y_h,z_h)=(x,y,z)$ (panel a). A first rotation by $\gamma$ around $z$
takes $(x,y)$ into $(x',y')$ and leaves $z$ unchanged (panel b). A second
rotation by $\beta$ around the new axis $y'$ takes $(x',z)$ into $(x'',z')$ and
leaves $y'$ unchanged (panel c). Finally, a rotation by $\alpha$ around $x''$
takes $(y',z')$ into $(y'',z'')$, so that the resulting frame
$(x'',y'',z'')$ coincides with the halo principal axes $(x_h,y_h,z_h)$
(panel d). Since eq.~\eqref{eq:rotation_convention} transforms the
coordinates of a point, the unit vectors of the halo axes, expressed in
the galactocentric frame, are the columns of
$R^{\mathsf T}=R_z(-\gamma)R_y(-\beta)R_x(-\alpha)$; this is the rotation of the
axes actually drawn in figure~\ref{fig:euler_sequence}. 
Combining the translation and the rotation, the halo-frame position
of a point along a l.o.s.\ is
\begin{equation}
    \mathbf{r}_h(s,\ell, \glat )
    =
    R(\alpha,\beta,\gamma)
    \begin{pmatrix}r_\odot
    -s\cos \glat \cos\ell\\
    -s\cos \glat \sin\ell\\
    s\sin \glat
    \end{pmatrix}
    .
    \label{eq:complete_coordinate_transformation}
\end{equation}
This expression provides the geometric mapping required to evaluate
the triaxial density along every l.o.s.
The resulting geometry is sketched in figure~\ref{fig:halo_geometry}. The
galactocentric axes $(x,y,z)$ are drawn in black, with the Galactic disc
(yellow) in the $x$--$y$ plane and the Sun (red) on the positive $x$-axis, at
$\mathbf{x}_\odot=(r_\odot,0,0)$. The halo principal axes $(x_h,y_h,z_h)$, in
light blue, are obtained from the galactocentric ones through the sequence of
rotations of figure~\ref{fig:euler_sequence}, here for
$(\alpha,\beta,\gamma)=(0^\circ,45^\circ,45^\circ)$. The
translucent ellipsoid is an isodensity surface of the halo, elongated along
$x_h$ with axis ratios $b=0.7$ along $y_h$ and $c=0.5$ along $z_h$.

\subsection{Gamma-ray flux and $J$-factor}
\label{sec:jfactor}
Once the density profile is fixed, the expected gamma-ray signal follows from integrating the DM distribution along the l.o.s.\ $s$, either in the spherical or triaxial density case. Considering a spherical DM distribution, and for a given direction $\theta$ and photon energy $E$, the differential flux from DM annihilation factorises into a particle-physics term (the spectrum at production) and an astrophysical term (the l.o.s.\ integral over the DM distribution)~\cite{Bergstr_m_1998}:
\begin{equation}
    \frac{d\Phi_\gamma}{d\Omega\,dE}
    = S\,\frac{r_\odot}{4\pi}
    \left(\frac{\rho_\odot}{m_\chi}\right)^{2}
    J\,\langle\sigma v\rangle\,\frac{dN_\gamma}{dE},
    \qquad
    J(\theta)=\int_{\mathrm{l.o.s.}}\frac{ds}{r_\odot}
    \left(\frac{\rho(r(s,\theta))}{\rho_\odot}\right)^{2}.
    \label{eq:flux_ann}
\end{equation}
Here $\langle\sigma v\rangle$ is the thermally averaged annihilation cross section, $m_\chi$ is the DM mass and $dN_\gamma/dE$ is the photon spectrum per annihilation. The factor $S$ accounts for the nature of the DM particle: $S=1/2$ for self-conjugate (e.g.\
Majorana) DM and $S=1/4$ for Dirac DM with equal particle and antiparticle densities. The galactocentric radius along the l.o.s.\ is
\begin{equation}
    r(s,\theta)=\left(r_\odot^{2}+s^{2}-2\,r_\odot\,s\cos\theta\right)^{1/2},
    \label{eq:r_los}
\end{equation}
where $s$ parametrises the l.o.s.\ distance and $\theta$ is the aperture angle between the l.o.s.\ and the axis joining the Earth to the GC. The dimensionless $J$-factor encapsulates the entire dependence of the annihilation signal on the spatial distribution of DM, and is thus used as a proxy for the induced morphological differences.
The signal coming from a region of the sky   is obtained by taking the average over the corresponding solid angle $\Delta\Omega$: $\bar{J}=\frac{1}{\Delta\Omega}\int_{\Delta\Omega}J(\theta)\,d\Omega$. 

In the triaxial case, these expressions can be generalised by evaluating the density at the position $(s,\ell,\glat)$ along each l.o.s.\ and expressing it in terms of the ellipsoidal radius $r_h$ (see eq.~\eqref{eq:complete_coordinate_transformation}). While the factorisation of the particle-physics and astrophysical terms remains, the generalised $J$-factor now reads
\begin{equation}
    J(\ell,\glat)
    =
    \int_{\mathrm{l.o.s.}}\frac{ds}{r_\odot}
    \left[
    \frac{\rho\bigl(r_h(s,\ell, \glat )\bigr)}{\rho_\odot}
    \right]^2.
    \label{eq:triaxial_jfactor}
\end{equation}
Therefore the triaxial $J$-factor depends not only on the intrinsic axis ratios $(b,c)$ but also on the orientation angles $(\alpha,\beta,\gamma)$, through $r_h$.

\subsection{Geometrical symmetries and equivalence under the normalisation conditions}
\label{sec:constraint_equivalence}
The triaxial parametrisation contains both intrinsic shape and orientation parameters $(b,c,\alpha,\beta,\gamma)$. It is therefore useful to distinguish two classes of
configurations. The first contains configurations with different parameters that describe the same physical density distribution.
The second contains configurations that share the same intrinsic shape but have different orientations, and that satisfy the normalisation conditions of eqs.~\eqref{eq:rho_sun}--\eqref{eq:M200} with the same scale parameters $r_s$ and $\rho_s$. The latter are physically different haloes and can produce different $J$-factor maps.

\paragraph{Symmetries of the principal axes.}

The triaxial radius in eq.~\eqref{eq:ellipsoidal_radius_normalised}
depends only on the squares of the halo-frame coordinates. Consequently,
the density is invariant under independent sign reversals of the
principal-axis coordinates:
\begin{equation}
    \rho(x_h,y_h,z_h)
    =
    \rho(\pm x_h,\,\pm y_h,\,\pm z_h).
    \label{eq:axis_sign_symmetry}
\end{equation}
In other words, reversing the direction of a principal axis does not change the physical ellipsoid.
As a consequence, two sets of Euler angles related by a rotation of $\pi$ around a principal axis describe the same physical halo, and the map from the angles to the physical orientations is not one-to-one. If each angle were allowed to span
the full range $[0^\circ,360^\circ)$, every distinct orientation would be
counted multiple times. We reduce this redundancy by restricting the angles to
\begin{equation}
    \alpha,\,\beta,\,\gamma \in \left[-90^\circ,\,90^\circ\right],
    \label{eq:euler_range}
\end{equation}
which suffices to cover all independent rotations producing inequivalent triaxial distributions with respect to a fixed observer.

\paragraph{Normalisation conditions on the triaxial halo.}
We now consider the implications of the two Milky Way normalisation conditions introduced in section~\ref{sec:spherical_haloes}: the local DM density at the solar position and the total DM mass within the virial radius.

\medskip

For a fixed radial density profile and fixed intrinsic axis ratios
$(b,c)$, the total mass enclosed within a spherical virial volume can be obtained by integrating the density over that volume. In the absence of rotations, the density is expressed as a function of the ellipsoidal radius $r_h$ (see eq.~\eqref{eq:ellipsoidal_radius_normalised}), which can be written as $\sqrt{\mathbf{r}^{\mathsf T} A \mathbf{r}}$, where we have defined the shape matrix $A=\operatorname{diag}(1,b^{-2},c^{-2})$. Introducing a rotation of the halo with respect to the galactic reference frame, according to the convention of eq.~\eqref{eq:rotation_convention}, the ellipsoidal radius becomes $r_h=\sqrt{\mathbf{r}^{\mathsf T} R^{\mathsf T} A R\mathbf{r}}$, where $R$ is the rotation matrix $R=R(\alpha, \beta, \gamma)$ defined in eq.~\eqref{eq:full_rotation_matrix}. The total mass enclosed within the spherical virial radius $r_{200}$ is therefore 
\begin{equation}
    M_{200}
    =
    \int_{|\mathbf{r}|<r_{200}}
    \rho\left(
    \sqrt{\mathbf{r}^{\mathsf T}
    R^{\mathsf T} A R\mathbf{r}}
    \right)d^3\mathbf{r}.
    \label{eq:mass_integral_triaxial}
\end{equation}
Since the integration domain is spherical, the dependence on $R$ can be removed by
a change of variables to the halo principal-axis frame, $\mathbf{r}'=R\,\mathbf{r}$.
This transformation is a proper rotation, so its Jacobian is $|\det R\,|=1$ and
$d^3\mathbf{r}'=d^3\mathbf{r}$. The argument of the density becomes
\begin{equation}
    \mathbf{r}^{\mathsf T}R^{\mathsf T}AR\,\mathbf{r}
    =\mathbf{r}'^{\mathsf T}A\,\mathbf{r}',
\end{equation}
while the domain is mapped onto itself,
$|\mathbf{r}'|^{2}=\mathbf{r}^{\mathsf T}R^{\mathsf T}R\,\mathbf{r}=|\mathbf{r}|^{2}<r_{200}^{2}$.
The mass integral therefore reads
\begin{equation}
    M_{200}
    =
    \int_{|\mathbf{r}'|<r_{200}}
    \rho\left(\sqrt{\mathbf{r}'^{\mathsf T}A\,\mathbf{r}'}\right)d^3\mathbf{r}',
\end{equation}
which does not depend on $R$. Hence, for a fixed density profile and fixed $(b,c)$,
the total mass constraint does not depend on the Euler angles, which agrees with intuition.
In particular, configurations with the same intrinsic axis ratios
can satisfy the same mass constraint regardless of their orientation.

\bigskip

The local-density normalisation condition behaves differently because the Sun
occupies a fixed position in the galactocentric frame. At the solar
position, the halo-frame coordinates are
\begin{equation}
    \mathbf{r}_{h,\odot}
    =
    R(\alpha,\beta,\gamma)
    \begin{pmatrix}r_\odot\\0\\0\end{pmatrix}.
    \label{eq:solar_position_halo_frame}
\end{equation}
The corresponding ellipsoidal radius is, considering the rotation matrix $R$ in eq.~\eqref{eq:full_rotation_matrix}:
\begin{equation}
    r_{h,\odot}^2
    =
    r_\odot^2
    \left[
    R_{11}^2+\frac{R_{21}^2}{b^2}
    +\frac{R_{31}^2}{c^2}
    \right],
    \label{eq:solar_ellipsoidal_radius}
\end{equation}
which can be rewritten as
\begin{equation}
    r_{h,\odot}=r_\odot\sqrt{T}, \,\,\,\,\,\,\,\,T(\alpha,\beta,\gamma;b,c)
    \equiv
    R_{11}^2+\frac{R_{21}^2}{b^2}
    +\frac{R_{31}^2}{c^2}.
    \label{eq:T_orientation}
\end{equation}
Using the rotation matrix in eq.~\eqref{eq:full_rotation_matrix},
this can be expressed explicitly as
\begin{equation}
    T(\alpha,\beta,\gamma;b,c)
    =c_\beta^2c_\gamma^2
    +\frac{
    \left(c_\alpha s_\gamma+
    s_\alpha s_\beta c_\gamma\right)^2}{b^2}
    +\frac{
    \left(s_\alpha s_\gamma-
    c_\alpha s_\beta c_\gamma\right)^2}{c^2}.
    \label{eq:T_explicit}
\end{equation}
Equivalently, $T$ can be rewritten as
\begin{equation}
    T = c_\beta^2c_\gamma^2
    + s_\gamma^2\left(\frac{c_\alpha^2}{b^2}+\frac{s_\alpha^2}{c^2}\right)
    + s_\beta^2c_\gamma^2\left(\frac{s_\alpha^2}{b^2}+\frac{c_\alpha^2}{c^2}\right)
    + \frac{1}{2}\sin(2\alpha)\sin(2\gamma)\sin\beta
    \left(\frac{1}{b^2}-\frac{1}{c^2}\right).
    \label{eq:T_expanded}
\end{equation}
The first three terms contain only squared sines and cosines, so they are
invariant under any sign reversal of the angles. The last (cross) term is odd
in each angle separately, and is the only one that can change $T$ under angle sign reversal.\\
Two classes of angle transformations therefore leave $T$ unchanged:
\begin{itemize}
    \item[$\circ$] Configurations for which the cross term remains unchanged, obtained by reversing the sign of two of the three angles,
    \begin{equation}
        (\alpha,\beta,\gamma)\to(-\alpha,-\beta,\gamma),\,
        (-\alpha,\beta,-\gamma),\,
        (\alpha,-\beta,-\gamma).
        \label{eq:T_sign_symmetries}
    \end{equation}
     In general, $T$ is
    invariant under $(\epsilon_\alpha\alpha,\epsilon_\beta\beta,\epsilon_\gamma\gamma)$
    with $\epsilon_\alpha\epsilon_\beta\epsilon_\gamma=+1$.
    \item[$\circ$] Configurations for which the cross term vanishes, i.e.\
    $\sin(2\alpha)\sin(2\gamma)\sin\beta=0$ (equivalently
    $\alpha\in\{0^\circ,\pm90^\circ\}$, $\gamma\in\{0^\circ,\pm90^\circ\}$ or
    $\beta=0^\circ$), or $b=c$. In these cases $T$ is made only of squared
    trigonometric terms and is also invariant under the reversal of a single
    angle. For $b=c$, moreover, the dependence on $\alpha$ drops out entirely,
    as expected for a halo that is axisymmetric about its $x_h$ axis.
\end{itemize}
The local-density condition is
\begin{equation}
    \rho(r_{h,\odot})=\rho_\odot.
    \label{eq:local_density_triaxial}
\end{equation}
For a fixed radial profile, this condition depends on the orientation
only through $T$. Consequently, two configurations with the same
intrinsic axis ratios and the same value of $T$ have the same
triaxial radius at the solar position and satisfy the same local
density constraint, provided that their radial analytical profiles are
identical.
Since these two configurations define the same system of two equations in the two unknowns $(r_s, \rho_s)$, they have the same solutions for the scale parameters $r_s$ and $\rho_s$ or, when the two conditions cannot be satisfied exactly, the same best-fit values (section~\ref{sec:parameter_calibration}).

\paragraph{Equivalence classes under the Milky Way normalisation conditions.}
We can formalise this observation by defining two halo configurations,
$\mathcal{H}_1=(b_1,c_1,\alpha_1,\beta_1,\gamma_1)$ and
$\mathcal{H}_2=(b_2,c_2,\alpha_2,\beta_2,\gamma_2)$, to be equivalent
with respect to the adopted mass and local-density normalisation conditions if
they share the same intrinsic shape and the same solar ellipsoidal
radius. This amounts to
\begin{equation}
    b_1=b_2,\qquad c_1=c_2,
    \label{eq:equiv_shape}
\end{equation}
and
\begin{equation}
    T(\alpha_1,\beta_1,\gamma_1;b,c)
    =
    T(\alpha_2,\beta_2,\gamma_2;b,c) \,\,\,\,\text{or equivalently }\,\,\,\,r_{h,\odot}^{(1)}=r_{h,\odot}^{(2)}.
    \label{eq:equiv_T}
\end{equation}
These conditions define equivalence classes of triaxial halo
configurations with respect to the two normalisation conditions, with the key consequence that all configurations belonging to the same class
share the same scale parameters $r_s$ and $\rho_s$.

Since satisfying the same Milky Way normalisation conditions does not
uniquely determine the three-dimensional orientation of the DM halo, configurations in the same equivalence class do not necessarily produce the same l.o.s.\ density distribution or the same projected $J$-factor map.
For instance, consider a strongly oblate halo ($a=b=1$ and $c<1$ in our formalism), with its two longer principal axes oriented such that one lies along the `axis of sight' (i.e.~the direction connecting the Sun to the GC), while the other lies along the perpendicular direction in the Galactic plane. From the Sun's perspective, the projected density distribution would therefore exhibit an elongated high-density region aligned with the Galactic plane. A rotation of the halo around the l.o.s.\ axis, parametrised by $\alpha$ in the formalism introduced above, leaves both the local DM density at the solar position and the total mass enclosed within the virial radius unchanged. However, it modifies the projected $J$-factor map: the elongated high-density region, rather than remaining aligned with the Galactic plane, becomes tilted by an angle determined by $\alpha$.

\section{Halo shape and orientation from observations and simulations} 
\label{sec:state_of_the_art}
The shape of the Milky Way DM halo, quantified by its axis
ratios $p\equiv b$ and $q\equiv c$ (with $a=1$, see section~\ref{sec:triaxial_parametrisation}), and its orientation, quantified by the angles
$(\alpha,\beta,\gamma)$ relating its principal axes to the stellar disc, can be investigated with two complementary approaches. The first is based on
dynamical measurements: stars, globular clusters and stellar streams move
under the influence of the gravitational field of the Galaxy, so their observed positions and
velocities constrain the gravitational potential and, through it, the
distribution of the mass that generates it. The second relies on cosmological
simulations, which follow the growth of DM haloes from primordial fluctuations
and predict the shapes and orientations expected for Milky Way-like systems, with or
without baryons.
In the rest of this section, we will review many recent results on shapes and orientations from these two approaches.

Before presenting them, however, let us point out that a comparison across these results must account for several differences between studies. Firstly, the analyses producing the dynamical constraints probe different galactocentric
distances and, similarly, cosmological simulations have varying resolutions. Secondly, some constrain the shape of the density distribution and
others that of the gravitational potential. Furthermore, in simulations, different estimators are used to quantify the shape. Moreover, the halo model adopted is often not free to
describe the most general configurations: it is frequently restricted to
axisymmetry, or it is not allowed to rotate in space with respect to the
Galactic frame.  Such restrictions
limit what the fitted parameters can capture. A restricted model cannot entirely reproduce an
arbitrary DM density distribution, such as the one measured in a simulated
halo, nor can it fully exploit a likelihood built on data that may prefer a
more general triaxial and tilted configuration. The inferred shape and
orientation are then conditional on the adopted parametrisation. Finally, axis ratios and angles are not always defined in the
same coordinate convention, a point addressed in
section~\ref{sec:unified_convention}. Throughout this section, and following the
definitions of section~\ref{sec:triaxial_parametrisation}, a halo is called spherical if
$a=b=c$, oblate if $a=b>c$, prolate if $a>b=c$, and triaxial if all three
axes differ. It is said to be tilted if its symmetry axis (or minor axis) is
not aligned with the rotation axis of the disc.

\subsection{Milky Way dynamical constraints}
\label{sec:sota_dynamical}
Dynamical constraints are so called because they are derived from the motion
of objects orbiting in the Galaxy. Any such tracer responds to the total
gravitational force, so its six-dimensional phase-space coordinates (three
positions and three velocities) carry information on the underlying
potential. Parametrising the potential, typically as a DM halo with free
axis ratios and orientation plus a baryonic disc and bulge, one searches for
the parameters that allow to reproduce the observations of the tracer.

The main tracers used for this purpose are: stellar streams, namely thin, elongated structures of stars formed when a globular cluster or dwarf galaxy is tidally disrupted along its
orbit; the stellar halo, the diffuse population of old stars surrounding the
disc, which includes the debris of past mergers such as
{\sc Gaia}--Sausage--Enceladus (GSE)~\cite{Dillamore_2026}; globular clusters and individual halo giants,
such as K giants and blue horizontal-branch stars; and disc stars, such as
red-clump stars. Streams and halo tracers typically extend from about
$10\,\mathrm{kpc}$ to several tens of kpc from the GC, and
beyond for the most distant ones, whereas disc tracers sample the inner
Galaxy.
Since DM dominates the mass budget at large radii, the former are the most
sensitive to the halo shape, while the latter constrain it only through the
combined disc and halo potential. This illustrates why different tracers
constrain different regions of the halo.

The {\sc Gaia} mission has been decisive in this field. Its second and third data releases (DR2 and DR3)~\cite{GaiaCollaboration2018_DR2, GaiaCollaboration2023_DR3} provide parallaxes and proper motions for about a billion stars. Combined with
l.o.s.\ velocities from spectroscopic surveys, these measurements yield full phase-space
information for large samples, making it possible to trace streams and halo
substructures in three dimensions and to measure accelerations directly from
their kinematics. Different modelling techniques are used to turn these data
into constraints on the potential. Stream modelling integrates the orbit of
the progenitor in a trial potential, generates the corresponding stream and
compares it with the observed track and kinematics. Jeans modelling relates
the density and velocity dispersions of a stellar population in equilibrium to
the gradient of the potential. Orbit-superposition modelling builds a library
of orbits in a trial potential and looks for the weights for which their
combination reproduces the observed density and kinematics of the tracer, the
potential admitting a good fit being the preferred one. Finally,
distribution-function modelling fits an analytic description of the tracer
population, for example in action space, for a given potential.

An early constraint on the outer halo came from the Sagittarius stream, whose
modelling by Law and Majewski (2010) yielded a mildly non-axisymmetric halo with an
unusual orientation relative to the Galactic disc~\cite{Law_2010}.
This result was later revisited because the Milky Way is not an isolated system. The
Large Magellanic Cloud (LMC) is a massive satellite currently on its first passage near the Galaxy; it
exerts a time-dependent force on the Milky Way, displacing the disc relative to the
outer halo and deforming the halo itself, so that neglecting it can bias the
inferred shape. Models of the Sagittarius stream that include the LMC allow
different outer-halo configurations and radial variations of the
shape~\cite{Vera_Ciro_2013,Vasiliev_2020}. Analyses of the Orphan stream
including the interaction with the LMC find both oblate and prolate solutions, with
different preferred orientations~\cite{Erkal_2019}. The Orphan--Chenab
analysis favours an oblate halo, although a prolate solution remains viable
and a spherical one is disfavoured~\cite{Koposov_2023}, while a so-called action--angle
model of the Sagittarius leading arm in an axisymmetric halo with a tilted
symmetry axis constrains the orientation only weakly~\cite{Panithanpaisal_2022}.
At smaller distances, the GD-1 stream has been used to measure the flattening
of an axisymmetric halo (i.e.~$q<1$ in our convention)~\cite{Malhan_2019}.
When triaxiality is allowed, the acceleration analysis of
Nibauer and Bonaca (2025) identifies a preferred tilted triaxial solution and a
second viable one with a different orientation~\cite{Nibauer_2025}. Stream
data therefore do not necessarily select a unique three-dimensional geometry.

Stellar-halo and disc tracers provide complementary results. Orbit-superposition
models of the GSE debris, the remnant of an ancient merger with a massive
dwarf galaxy, favour a near-prolate DM halo whose long axis is even more tilted with respect to the disc plane than that of the stellar halo; a spherical
halo does not reproduce the observed equilibrium of GSE in that
framework~\cite{Dillamore_2026}. In the solar neighbourhood, the data-driven
ClearPotential reconstruction, which infers the potential from {\sc Gaia} DR3
red-clump stars within about $4\,\mathrm{kpc}$ without imposing any symmetry,
finds evidence for a tilted oblate halo~\cite{putney2026clearpotentialrevealinglocaldark}.
Globular-cluster kinematics from {\sc Gaia} DR2 and Hubble Space Telescope proper motions, modelled
with an equilibrium action-space distribution function, instead favour a
mildly prolate axisymmetric NFW halo once the clusters associated with
Sagittarius are removed, and disfavour strongly oblate configurations~\cite{Posti_2019}.
Jeans modelling of {\sc Gaia} DR2 disc stars finds a halo close to spherical over
the region sampled by the disc~\cite{Nitschai_2020}, whereas Jeans models of
K giants and blue horizontal-branch stars, which reach larger distances,
prefer a radially varying flattening with a more flattened outer
halo~\cite{zhang_2025}. Finally, orbit-superposition models of K giants that
include a barred bulge and disc show that the inferred triaxial geometry
depends on whether the shape is held constant or allowed to vary with
radius~\cite{Zhu_2026}. A different probe is the flaring of the H\,\textsc{i} gas disc, which Banerjee and Jog~\cite{Banerjee_2011} model with an axisymmetric halo whose flattening varies with radius, becoming progressively more prolate in the outer Galaxy.

Taken together, the dynamical constraints do not point to a single shape nor
a single orientation. Some analyses favour nearly spherical or mildly flattened haloes,
whereas others find substantially flattened, triaxial or tilted ones. As already anticipated, this
spread reflects the different tracers and radial ranges, the imposed symmetry
(axisymmetric or triaxial, constant or radially varying shape) and the
treatment of time-dependent perturbations, in particular the interaction with the LMC.
Models with a radially varying shape can in fact accommodate a
nearly oblate, disc-aligned inner halo together with a more triaxial or
misaligned outer halo~\cite{Vera_Ciro_2013,Vasiliev_2020}.
In table~\ref{tab:dyn_constraints} all axis ratios refer to the DM density: results that constrain only
the flattening of the potential, without the information needed to recover the density, are discussed
but not tabulated~\cite{Vera_Ciro_2013}, while for Erkal et al.~\cite{Erkal_2019} we derive the density axis ratios
from the best-fitting potential.

\subsection{Milky Way-like galaxies in cosmological simulations}
\label{sec:sota_sims}
Cosmological simulations allow us to predict the shapes and orientations that DM haloes have within the $\Lambda$CDM model. In dark-matter-only (DMO) simulations, DM is represented by particles that interact only through gravity in an expanding Universe, from early times to the present. Hydrodynamical simulations also include baryons: besides gravity, the gas obeys the equations of fluid dynamics and undergoes processes such as radiative cooling and star formation, which reshape the gravitational potential in which the DM evolves.

Haloes obtained from DMO simulations are generally triaxial and can be strongly elongated~\cite{Allgood2006,Schneider_2012}, whereas baryons tend to modify halo shapes, especially in their inner regions where their contribution to the potential is dominant~\cite{Nunez_Castineyra_2023}. Different baryonic processes produce different modifications, making it relevant to distinguish between simulation runs with different baryonic physics included. In non-radiative simulations, the gas is subject to gravity and shocks but cannot cool, so it cannot efficiently condense into a cold, dense disc~\cite{Zemp_2012}. When radiative cooling is included, the gas loses energy and sinks towards the centre, forming a dense disc, and the DM responds to the deepened potential by contracting, which makes the inner halo denser and rounder~\cite{Abadi_2010,Zemp_2012}. Abadi et al.~\cite{Abadi_2010} demonstrated this by comparing DMO runs with runs that include gas cooling but neglect star formation and feedback; in their haloes, the shape changes from triaxial and nearly prolate to nearly axisymmetric and oblate.

When star formation is included, gas that becomes sufficiently cold and dense is converted into stars, further contributing to the central baryonic mass and potentially deepening the gravitational potential~\cite{Schaye_2010,Crain_2015}. Conversely, baryonic feedback injects energy and momentum into the surrounding gas through processes such as supernova explosions, stellar winds and active galactic nuclei~\cite{Schaye_2010,Crain_2015}. This injected energy heats the gas and can drive it away from the centre, partly counteracting the contraction induced by radiative cooling. In full-physics simulations, both of these processes are implemented through subgrid prescriptions, whose details and efficiencies vary between models. These differences can lead to different predictions for halo shapes, as shown, for instance, in the study by Bryan et al.~\cite{Bryan_2013} for the OWLS suite~\cite{Schaye_2010}.
The simulations also differ in design: zoom-in simulations re-simulate one halo, or a small sample, at high
resolution inside a larger low-resolution volume, whereas cosmological-box
simulations follow a whole representative volume, with lower resolution per
halo but far better statistics. Examples of the former are Eris and its DMO
counterpart ErisDark~\cite{Dai_2018}, the Aquarius DMO simulations of six
Milky Way-sized haloes~\cite{VeraCiro_2011}, and Auriga~\cite{Prada_2019}, a
suite of 30 hydrodynamical zooms of Milky Way-sized haloes; examples of the
latter are Illustris and its DMO counterpart Illustris-Dark~\cite{Chua2019,Bernal2016}, TNG50~\cite{Emami_2021} and EAGLE~\cite{Shao_2020}.
The shape measured starting from the simulated DM density also depends on the estimator defined to quantify it. It can be derived either from isodensity or isopotential contours, or from the eigenvalues and eigenvectors of the (reduced) inertia tensor of the particles~\cite{Allgood2006}, computed within either an enclosed volume or a shell. The choice of enclosed volume or shell, the particle weighting, the use of isodensity or isopotential contours and the radial range all affect the result. In particular, Zemp et al.~\cite{Zemp_2012} showed that enclosed volumes combined with radial weighting can bias the inferred axis ratios and smooth out radial variations, and recommended an iterative unweighted tensor computed in ellipsoidal shells for local shapes.

Beyond the overall tendency of baryons to make the inner halo
rounder, cosmological simulations show that both halo shape and
orientation can vary with radius. DMO simulations generally find
more elongated inner regions and rounder outer regions
\cite{VeraCiro_2011}, although this radial dependence can be modified
by baryonic dissipation~\cite{Abadi_2010}. The inner and outer halo
can also be misaligned, as the former is more strongly influenced
by the stellar disc, while the latter is more sensitive to the
accretion and merger history of the halo~\cite{Zemp_2012,VeraCiro_2011}.
Such radial variations in orientation, sometimes referred to as
halo twisting, have been investigated in TNG50~\cite{Emami_2021}
and EAGLE~\cite{Shao_2020}. Studies of Auriga~\cite{Prada_2019}
and of the impact of different baryonic prescriptions, leading to
adiabatically contracted (AC) haloes or to haloes shaped by strong baryonic feedback (SBF)
\cite{hussein2025theoreticalpredictionsinnerdark} further illustrate
the diversity of halo geometries that can arise from different
galaxy formation histories. The resulting shapes and orientations
therefore depend on the numerical implementation, the baryonic
model, the halo sample, the radial range and the shape estimator.

Simulations have also been used more directly to constrain the Milky Way
halo: to infer the orientation of the outer halo from the satellite orbital
plane~\cite{Shao_2020}, to test which simulated haloes are able to reproduce the K-giant dynamical constraints~\cite{Zhu_2026}, and to show that a tilted halo can contribute to the Galactic warp and flare~\cite{Han_2023b}. Recent works have also investigated the morphology of the inner DM halo and its implications for the GCE using constrained cosmological simulations from the HESTIA suite~\cite{Muru:2025vpz, Abazajian:2026zgg}.

\subsection{Unified convention and comparison} 
\label{sec:unified_convention}
The results mentioned above are reported in the original publications using various conventions,  so we express them
all in the convention of section~\ref{sec:formalism}: ordered principal axes
$a\geq b\geq c$ with $a$ normalised to 1 and therefore $p=b$, $q=c$ and
$0<q\leq p\leq1$ (oblate haloes have $p=1$, prolate haloes $p=q$), and Euler
angles $(\alpha,\beta,\gamma)$ defined by eq.~\eqref{eq:full_rotation_matrix}
in the galactocentric frame of section~\ref{sec:coordinate_systems}, with angles in the
range $[-90^\circ,90^\circ]$. Tables~\ref{tab:dyn_constraints}
and~\ref{tab:sims} report, separately for the Milky Way dynamical constraints and for
the simulations, the shape and orientation parameters $p$, $q$, $\alpha$,
$\beta$ and $\gamma$ of each publication in this unified convention, either with the
uncertainties or in the ranges quoted by the authors.
For completeness, the last column lists the
conversions that we applied to each entry. 
The  details of each class of transformation are given in appendix~\ref{app:conversion_formalism}.

\begin{table*}[t]
\centering
\scriptsize
\setlength{\tabcolsep}{1.5pt}
\begin{tabular}{lcccccc}
\hline
{\footnotesize Model} & $p$ & $q$ & $\alpha$ & $\beta$ & $\gamma$ & {\footnotesize Conversion(s)} \\
\hline
\noalign{\vskip 1mm}
Law+ '10~\cite{Law_2010}
& 0.970 & 0.440 & $-90^{\circ}$ & $0^{\circ}$ & $83^{\circ}$ & {\tiny AR, CF, PA} \\

Banerjee+ '11, {\tiny 24 kpc}~\cite{Banerjee_2011}
& 0.500 & 0.500 & -- & $90^{\circ}$ & $0^{\circ}$ & {\tiny AR} \\

Posti+ '19,  {\tiny axisym}~\cite{Posti_2019}
& $0.820^{+0.190}_{-0.130}$ & $0.820^{+0.190}_{-0.130}$
& -- & $90^{\circ}$ & $0^{\circ}$ & {\tiny AR} \\

Malhan+ '19,  {\tiny axisym}~\cite{Malhan_2019}
& 1.000 & $0.82^{+0.25}_{-0.13}$
& $0^{\circ}$ & $0^{\circ}$ & $0^{\circ}$ & -- \\

Erkal+ '19,  {\tiny obl MW+LMC}$^{\dagger}$~\cite{Erkal_2019}
& 1.000 & $0.760^{+0.042}_{-0.061}$
& $0^{\circ}$ & $-86^{\circ}\,^{+13.6^{\circ}}_{-15.8^{\circ}}$
& $-17.5^{\circ}\,^{+11.9^{\circ}}_{-8.4^{\circ}}$ & {\tiny CF, PA, ANG} \\

Erkal+ '19,  {\tiny prol MW+LMC}$^{\dagger}$~\cite{Erkal_2019}
& $0.695^{+0.035}_{-0.032}$ & $0.695^{+0.035}_{-0.032}$
& -- & $37.2^{\circ}\,^{+8.1^{\circ}}_{-6.8^{\circ}}$
& $85.8^{\circ}\,^{+7.5^{\circ}}_{-6.9^{\circ}}$ & {\tiny AR, CF, PA}  \\

Erkal+ '19, {\tiny obl rMW+LMC}$^{\dagger}$~\cite{Erkal_2019}
& 1.000 & $0.719^{+0.083}_{-0.079}$
& $0^{\circ}$ & $76.9^{\circ}\,^{+15.1^{\circ}}_{-13.9^{\circ}}$
& $3.8^{\circ}\,^{+34.2^{\circ}}_{-17.5^{\circ}}$ & {\tiny CF, PA, ANG}  \\

Erkal+ '19, {\tiny prol rMW+LMC}$^{\dagger}$~\cite{Erkal_2019}
& $0.678^{+0.034}_{-0.041}$ & $0.678^{+0.034}_{-0.041}$
& -- & $32.0^{\circ}\,^{+5.4^{\circ}}_{-4.5^{\circ}}$
& $84.5^{\circ}\,^{+8.6^{\circ}}_{-6.3^{\circ}}$ & {\tiny AR, CF, PA}  \\

Nitschai+ '20, {\tiny axisym}~\cite{Nitschai_2020}
& $0.877^{+0.198}_{-0.136}$ & $0.877^{+0.198}_{-0.136}$
& -- & $90^{\circ}$ & $0^{\circ}$ & {\tiny AR} \\

Vasiliev+ '21, {\tiny inner}~\cite{Vasiliev_2020}
& 1.000 & 0.60--0.64 & $0^{\circ}$ & $0^{\circ}$ & -- & -- \\

Vasiliev+ '21, {\tiny no LMC}~\cite{Vasiliev_2020}
& 0.518 & 0.332 & $0^{\circ}$ & $38^{\circ}$ & $-46^{\circ}$ & {\tiny AR, CF, PA} \\

Vasiliev+ '21, {\tiny axisym MW+LMC}~\cite{Vasiliev_2020}
& 0.769 & 0.769 & -- & $90^{\circ}$ & $0^{\circ}$ & {\tiny AR} \\

Vasiliev+ '21, {\tiny triax MW+LMC}~\cite{Vasiliev_2020}
& 0.945 & 0.690 & $0^{\circ}$ & $90^{\circ}$ & $25^{\circ}$ & {\tiny AR, CF, PA} \\

Panithanpaisal+ '22~\cite{Panithanpaisal_2022}
& 1.000 & $0.720$ & $0^{\circ}$ & $42^{\circ}$ & $-42^{\circ}$ & {\tiny PA, ANG} \\

Koposov+ '23, {\tiny prol}~\cite{Koposov_2023}
& $0.714^{+0.055}_{-0.056}$ & $0.714^{+0.055}_{-0.056}$
& -- & $35.99^{\circ}\,^{+11.26^{\circ}}_{-9.39^{\circ}}$
& $78.51^{\circ}\,^{+12.67^{\circ}}_{-9.48^{\circ}}$ & {\tiny AR, CF, PA} \\

Koposov+ '23, {\tiny obl}~\cite{Koposov_2023}
& 1.000 & $0.550^{+0.100}_{-0.080}$
& $0^{\circ}$ & $57.02^{\circ}\,^{+6.81^{\circ}}_{-5.19^{\circ}}$
& $-16.19^{\circ}\,^{+8.27^{\circ}}_{-4.83^{\circ}}$ & {\tiny CF, PA, ANG} \\

Nibauer+ '25, {\tiny A}~\cite{Nibauer_2025}
& $0.750^{+0.050}_{-0.050}$ & $0.700^{+0.060}_{-0.040}$
& $0^{\circ}$ & $18^{\circ}\,^{+8^{\circ}}_{-5^{\circ}}$
& $-23^{\circ}\,^{+13^{\circ}}_{-7^{\circ}}$ & {\tiny CF, ANG} \\

Nibauer+ '25, {\tiny B}~\cite{Nibauer_2025}
& $0.950^{+0.060}_{-0.040}$ & $0.650^{+0.050}_{-0.050}$
& $0^{\circ}$ & $-56^{\circ}\,^{+8^{\circ}}_{-8^{\circ}}$
& $83^{\circ}\,^{+11^{\circ}}_{-8^{\circ}}$ & {\tiny CF} \\

Zhang+ '25, {\tiny $r_{\rm GC}\leq10$ kpc}~\cite{zhang_2025}
& 1.000 & $0.934^{+0.072}_{-0.104}$ & $0^{\circ}$ & $0^{\circ}$ & -- & -- \\

Zhang+ '25, {\tiny $10<r_{\rm GC}\leq15$ kpc}~\cite{zhang_2025}
& 1.000 & $0.880^{+0.059}_{-0.069}$ & $0^{\circ}$ & $0^{\circ}$ & -- & -- \\

Zhang+ '25, {\tiny $15<r_{\rm GC}\leq20$ kpc}~\cite{zhang_2025}
& 1.000 & $0.516^{+0.032}_{-0.062}$ & $0^{\circ}$ & $0^{\circ}$ & -- & -- \\

Zhang+ '25, {\tiny $20<r_{\rm GC}\leq30$ kpc}~\cite{zhang_2025}
& 1.000 & $0.792^{+0.155}_{-0.111}$ & $0^{\circ}$ & $0^{\circ}$ & -- & -- \\

Zhang+ '25, {\tiny $r_{\rm GC}>30$ kpc}~\cite{zhang_2025}
& 1.000 & $0.645^{+0.046}_{-0.080}$ & $0^{\circ}$ & $0^{\circ}$ & -- & -- \\

Zhu+ '26~\cite{Zhu_2026}
& $0.920^{+0.080}_{-0.080}$ & $0.800^{+0.200}_{-0.200}$
& $90^{\circ}$ & $0^{\circ}$ & $0^{\circ}$ & {\tiny AR, PA} \\

Putney+ '26~\cite{putney2026clearpotentialrevealinglocaldark}
& $0.890^{+0.090}_{-0.090}$ & $0.330^{+0.060}_{-0.060}$
& $0^{\circ}$ & $-52^{\circ}\,^{+11^{\circ}}_{-11^{\circ}}$ & $89^{\circ}\,^{+1^{\circ}}_{-2^{\circ}}$ & {\tiny CF} \\

Dillamore+ '26, {\tiny prol}~\cite{Dillamore_2026}
& $0.870^{+0.050}_{-0.090}$ & $0.870^{+0.050}_{-0.090}$
& -- & $43^{\circ}\,^{+22^{\circ}}_{-8^{\circ}}$
& $-24.33^{\circ}\,^{+5.23^{\circ}}_{-5.23^{\circ}}$ & {\tiny CF, PA} \\

Dillamore+ '26, {\tiny triax}~\cite{Dillamore_2026}
& $0.880$ & $0.850^{+0.060}_{-0.110}$
& $0^{\circ}$ & $41^{\circ}\,^{+21^{\circ}}_{-8^{\circ}}$
& $-24.33^{\circ}\,^{+5.23^{\circ}}_{-5.23^{\circ}}$ & {\tiny CF, PA} \\[1mm]
\hline
\end{tabular}
\caption{\em Shape and orientation parameters from direct Milky Way {\bfseries dynamical constraints}, expressed in our convention. Conversion codes and the corresponding formalism are presented in appendix~\ref{app:conversion_formalism}. MW: fixed Milky Way; rMW: Milky Way free to respond to the LMC. $^\dagger$Erkal+ '19 constrain the potential: we give the density axis ratios at $r=20$~kpc obtained from their best-fitting potential (the variation over 15--30~kpc is $\approx0.02$).}
\label{tab:dyn_constraints}
\end{table*}

\begin{figure}[t]
    \centering
    \includegraphics[width=\linewidth]{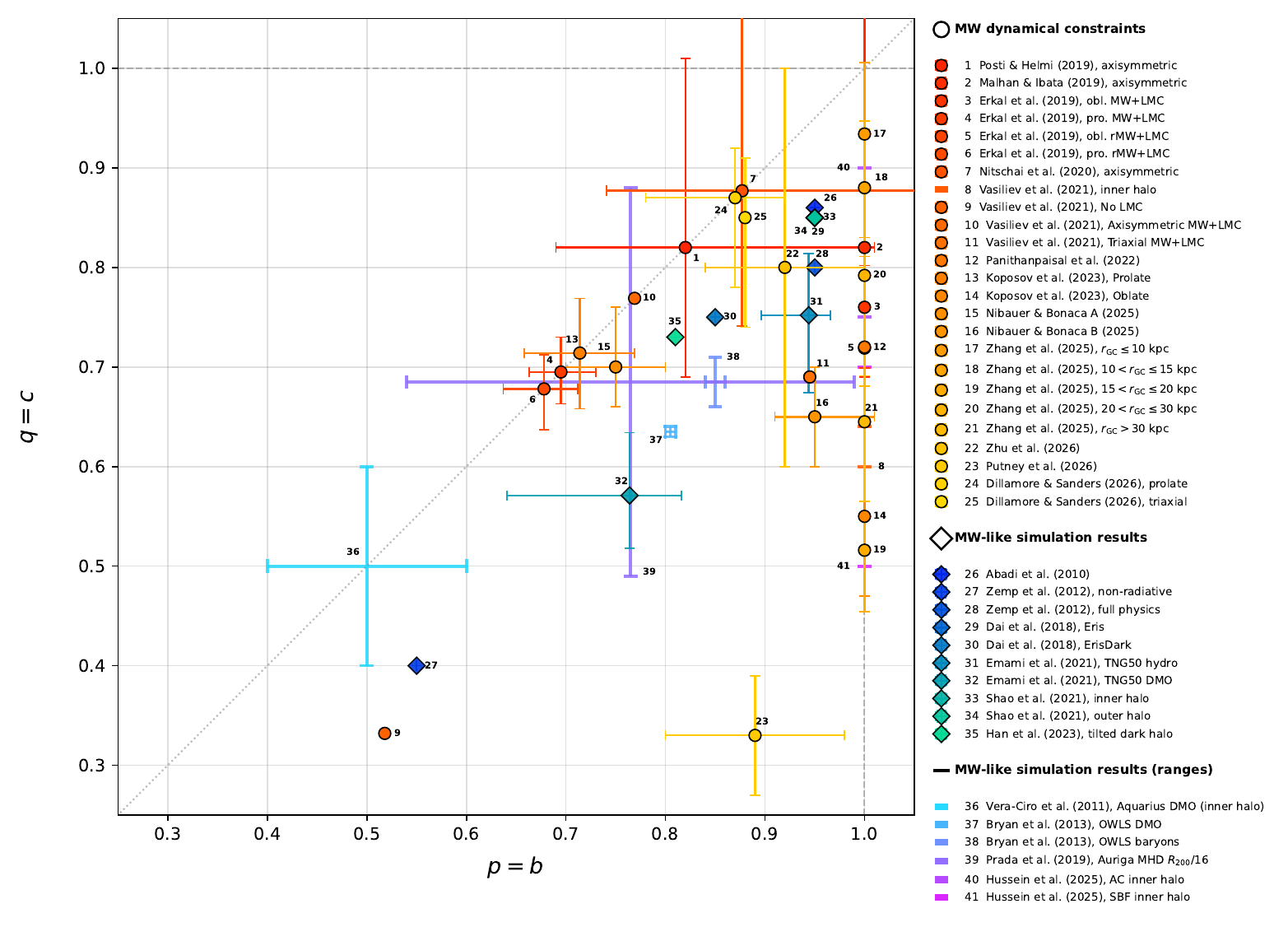}
    \caption{\em {\bfseries Axis ratios} $p$ versus $q$ of post-{\sc Gaia}-DR2 Milky Way dynamical
    constraints (circles) and Milky Way-like simulations (diamonds; ranges as thick
    bars). Oblate models lie on $p=1$ and prolate models on the diagonal.}
    \label{fig:pq}
\end{figure}

\begin{figure}[t]
    \centering
    \includegraphics[width=\linewidth]{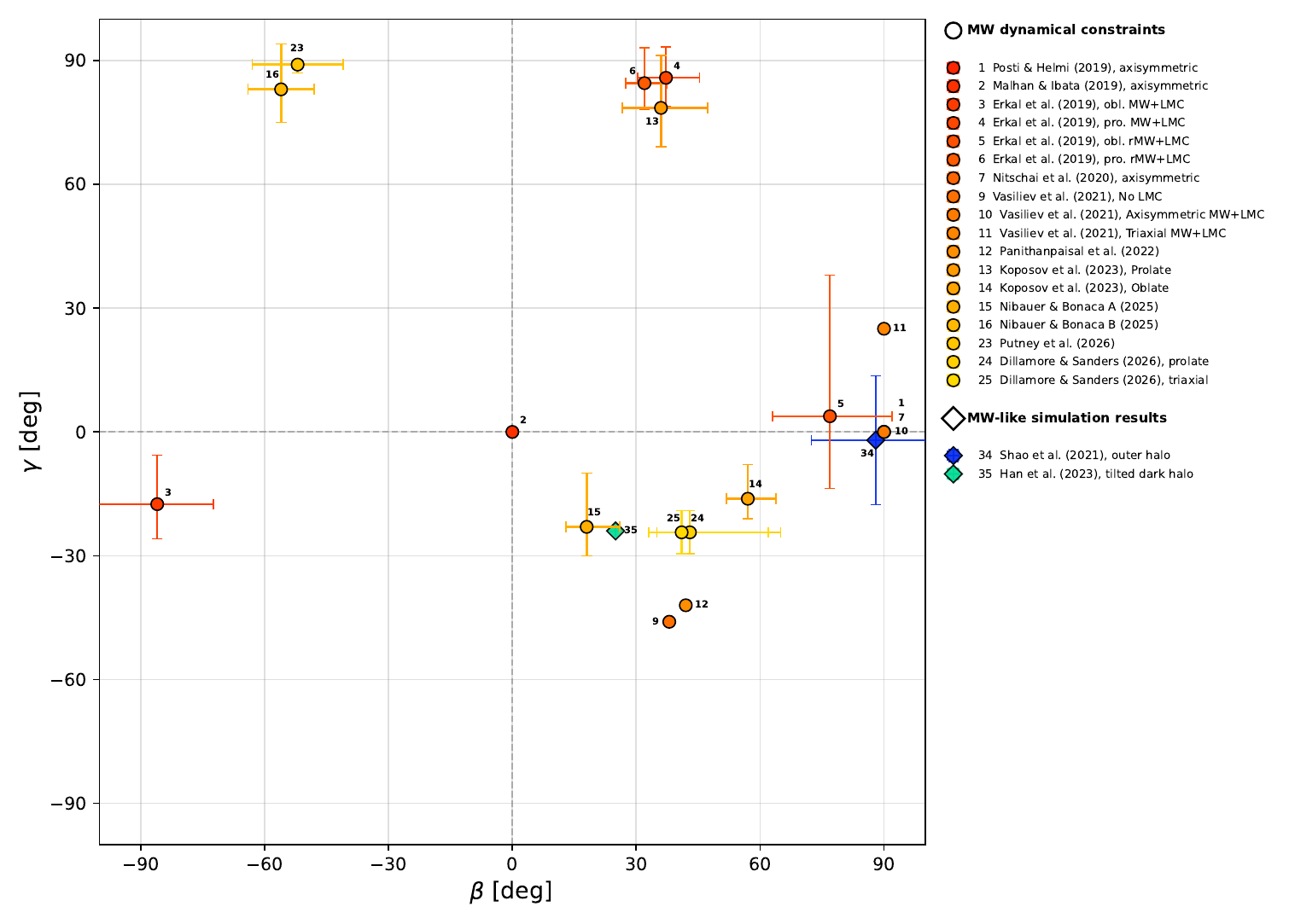}
    \caption{\em {\bfseries Orientation angles} $\beta$ versus $\gamma$ for entries with a defined orientation. Symbols as in figure~\ref{fig:pq}.}
    \label{fig:beta_gamma}
\end{figure}

\begin{table*}[t]
\centering
\scriptsize
\setlength{\tabcolsep}{1.5pt}
\begin{tabular}{lcccccc}
\hline
{\footnotesize Model} & $p$ & $q$ & $\alpha$ & $\beta$ & $\gamma$ & {\footnotesize Conversion(s)} \\
\hline
\noalign{\vskip 1mm}
Abadi+ '10~\cite{Abadi_2010}
& 0.950 & 0.860 & -- & -- & -- & -- \\

Vera-Ciro+ '11, {\tiny Aquarius DMO, inner halo}~\cite{VeraCiro_2011}
& 0.40--0.60 & 0.40--0.60 & -- & -- & -- & -- \\

Zemp+ '12, {\tiny non-radiative}~\cite{Zemp_2012}
& 0.55 & 0.40 & $0^{\circ}$ & $0^{\circ}$ & -- & -- \\

Zemp+ '12, {\tiny full physics}~\cite{Zemp_2012}
& 0.95 & 0.80 & $0^{\circ}$ & $0^{\circ}$ & -- & -- \\

Bryan+ '13, {\tiny OWLS DMO}~\cite{Bryan_2013}
& 0.80--0.81 & 0.63--0.64 & -- & -- & -- & -- \\

Bryan+ '13, {\tiny OWLS baryons}~\cite{Bryan_2013}
& 0.84--0.86 & 0.66--0.71 & -- & -- & -- & -- \\

Bernal+ '16, {\tiny DMO}~\cite{Bernal2016}
& 0.75--0.85 & -- & -- & -- & -- & -- \\

Bernal+ '16, {\tiny hydrodynamic}~\cite{Bernal2016}
& 0.90--0.98 & -- & -- & -- & -- & -- \\

Dai+ '18, {\tiny Eris}~\cite{Dai_2018}
& 0.950 & 0.850 & $0^{\circ}$ & $0^{\circ}$ & -- & -- \\

Dai+ '18, {\tiny ErisDark}~\cite{Dai_2018}
& 0.850 & 0.750 & $0^{\circ}$ & $0^{\circ}$ & -- & -- \\

Prada+ '19, {\tiny Auriga hydro, $R_{200}/16$}~\cite{Prada_2019}
& 0.54--0.99 & 0.49--0.88 & -- & -- & -- & -- \\

Emami+ '21, {\tiny TNG50 hydro}~\cite{Emami_2021}
& $0.944^{+0.022}_{-0.048}$ & $0.752^{+0.062}_{-0.078}$ & -- & -- & -- & {\tiny AR} \\

Emami+ '21, {\tiny TNG50 DMO}~\cite{Emami_2021}
& $0.764^{+0.052}_{-0.123}$ & $0.571^{+0.063}_{-0.053}$ & -- & -- & -- & {\tiny AR} \\

Shao+ '21, {\tiny inner halo}~\cite{Shao_2020}
& 0.95 & 0.85 & $0^{\circ}$ & $0^{\circ}$ & -- & -- \\

Shao+ '21, {\tiny outer halo}~\cite{Shao_2020}
& $\lesssim0.950$ & $\lesssim0.850$ & $0^{\circ}$
& $88^{\circ}\pm15.6^{\circ}$ & $-2^{\circ}\pm15.6^{\circ}$ & {\tiny PA, ANG} \\

Han+ '23, {\tiny tilted dark halo}~\cite{Han_2023b}
& 0.81 & 0.73 & $0^{\circ}$ & $25^{\circ}$ & $-24^{\circ}$ & {\tiny AR, CF, PA} \\

Hussein+ '25, {\tiny AC inner halo}~\cite{hussein2025theoreticalpredictionsinnerdark}
& 1.000 & 0.75--0.90 & -- & -- & -- & -- \\

Hussein+ '25, {\tiny SBF inner halo}~\cite{hussein2025theoreticalpredictionsinnerdark}
& 1.000 & 0.50--0.70 & -- & -- & -- & -- \\[1mm]
\hline
\end{tabular}
\caption{\em Halo shape and orientation parameters obtained from Milky Way-like galaxies in {\bfseries simulations}, expressed in our convention. Conversion codes and the corresponding formalism are presented in appendix~\ref{app:conversion_formalism}.}
\label{tab:sims}
\end{table*}
These results are visualised in figures~\ref{fig:pq} and~\ref{fig:beta_gamma}, which show $p$ versus $q$ and $\beta$
versus $\gamma$ respectively. Of the dynamical constraints we include only publications
after {\sc Gaia} DR2 (2018), whereas all simulation results with both axis ratios are shown. Circles
denote dynamical constraints and diamonds simulations; points with error bars
have quoted uncertainties, points without bars are single values, and bars
without a central point are ranges. The orientation plot (figure~\ref{fig:beta_gamma}) contains only entries
with a defined orientation and $\alpha=0$ or irrelevant (as for prolate haloes). This excludes only two of the entries with a full orientation~\cite{Law_2010,Zhu_2026}.

As seen in figure~\ref{fig:pq}, the dynamical constraints span a wide region of the $(p,q)$ plane. Many points
lie on $p=1$ or $p=q$, which partly reflects the symmetry imposed by the models adopted in the various publications
rather than a preference for these exact geometries. Constraints including the
LMC mostly sit at moderate flattening~\cite{Erkal_2019,Vasiliev_2020,Koposov_2023}, with stronger flattening found
for the Orphan--Chenab oblate solution~\cite{Koposov_2023} and the near-solar
reconstruction~\cite{putney2026clearpotentialrevealinglocaldark}. The latter stands out for its particularly small minor-to-major axis ratio ($q=0.33$), while having a relatively large intermediate-to-major axis ratio ($p=0.89$). Another notable outlier is the strongly triaxial
configuration obtained by Vasiliev et al.~\cite{Vasiliev_2020}
when neglecting the LMC ($p=0.52$, $q=0.33$), in contrast to the
rounder configurations obtained when the LMC is included.

Hydrodynamical
simulations concentrate at $p\simeq0.8$--$1$ and $q\simeq0.65$--$0.9$
\cite{Zemp_2012,Dai_2018,Emami_2021}, overlapping with the dynamical
constraints, while the more elongated entries are the non-radiative and
DMO cases~\cite{VeraCiro_2011,Zemp_2012,Emami_2021}. In particular, the non-radiative configuration of ref.~\cite{Zemp_2012} stands out with $(p,q)=(0.55,0.40)$, in contrast with the much rounder configuration obtained in the full-physics simulation of the same study, with $(p,q)=(0.95,0.80)$.

In orientation (figure~\ref{fig:beta_gamma}), the points cover a broad
range of $\beta$ and $\gamma$, with no apparent common trend. Some regularities
appear: the prolate solutions of the Orphan and Orphan--Chenab analyses cluster
at $\beta\simeq30^\circ$--$40^\circ$, $\gamma\simeq80^\circ$--$90^\circ$~\cite{Erkal_2019,Koposov_2023}, and several solutions share a similar negative 
$\gamma$ with different
$\beta$~\cite{Erkal_2019,Koposov_2023,Nibauer_2025,Dillamore_2026}. Points at
$\beta=90^\circ$, $\gamma=0^\circ$ correspond to disc-aligned axisymmetric
models imposed by construction~\cite{Posti_2019,Nitschai_2020,Vasiliev_2020}, for which the value of $\gamma$ is in fact irrelevant; the same holds for the oblate model at $\beta=\gamma=0^\circ$~\cite{Malhan_2019}. The only simulation-informed orientations are those
of~\cite{Shao_2020,Han_2023b}. 

Because the entries refer to different radii and tracers, agreement in $(p,q)$ or in the angles does not by itself imply that two studies describe the same halo.
Taken together, the results shown above allow a wide range of shapes with a preference for
moderately flattened, often tilted configurations, while hydrodynamical simulations favour rounder haloes.

\begin{figure}[!t]
    \centering
    \includegraphics[width=\textwidth]{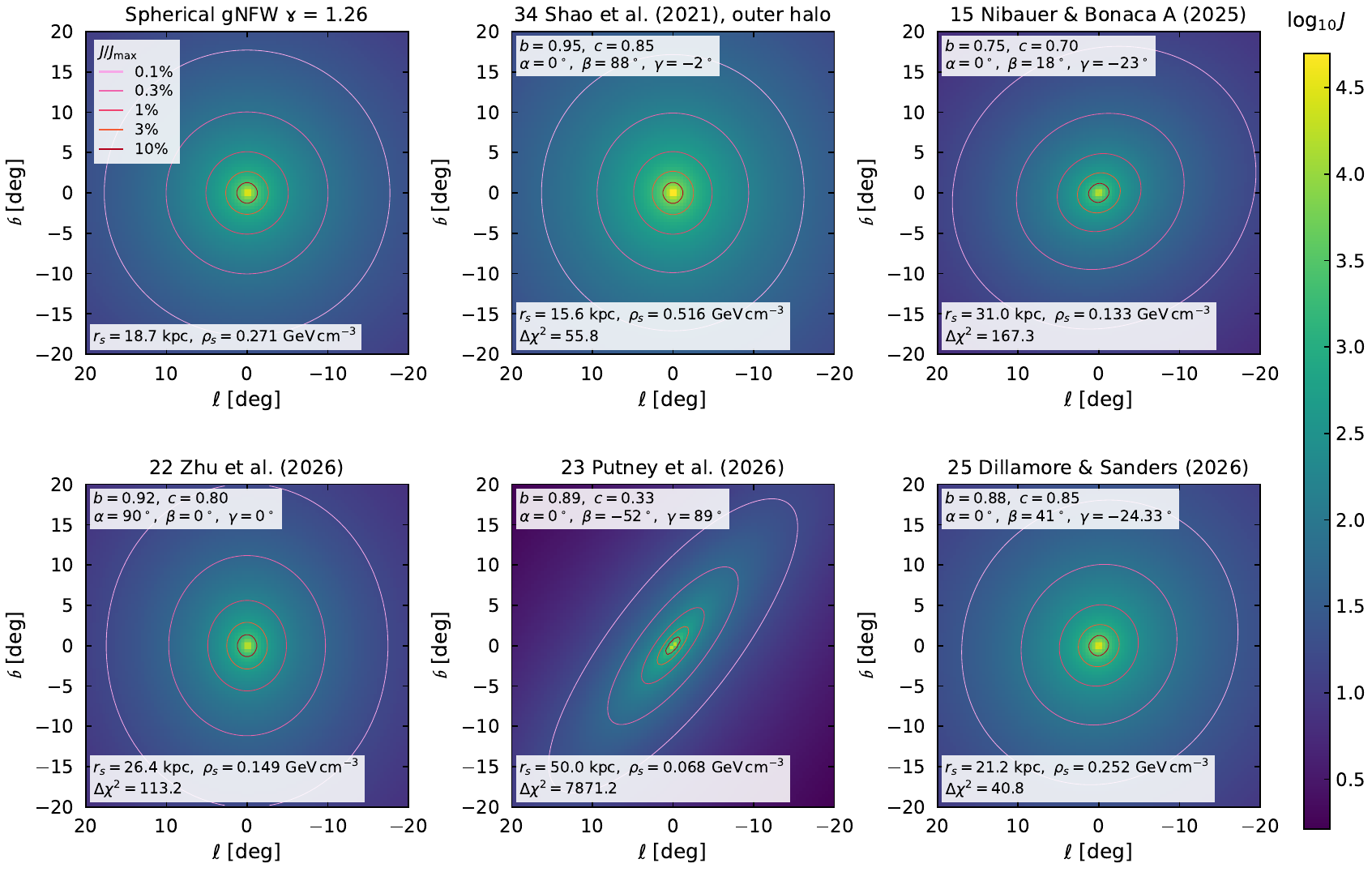}
    \caption{\em {\bfseries $J$-factor maps}
for a spherical gNFW benchmark with $\text{\textramshorns}=1.26$ (top left) and five halo configurations
selected from the literature: Shao et al.~\cite{Shao_2020} (outer halo),
Nibauer and Bonaca~\cite{Nibauer_2025} (configuration A),
Zhu et al.~\cite{Zhu_2026},
Putney et al.~\cite{putney2026clearpotentialrevealinglocaldark},
and Dillamore and Sanders~\cite{Dillamore_2026}.
All maps are shown in galactic coordinates over a
$40^\circ\times40^\circ$ region centred on the GC
and share the same logarithmic colour scale.
The coloured isocontours correspond to $0.1\%$, $0.3\%$, $1\%$,
$3\%$ and $10\%$ of the maximum $J$-factor of each individual map,
as indicated in the legend of the spherical benchmark. For each configuration, the scale parameters $r_s$ and $\rho_s$ are calibrated
as described in section~\ref{sec:parameter_calibration} and reported in the lower-left box. For each non-spherical configuration, we report the intrinsic axis
ratios, the orientation angles in our convention and the value of
$\Delta\chi^2$, which quantifies the morphological deviation of the
annihilation signal from the spherical benchmark, following the
procedure described in section~\ref{sec:analysis}.}
    \label{fig:jfactor_panel}
\end{figure}

To illustrate the implications of this diversity of halo geometries for indirect DM detection, in figure~\ref{fig:jfactor_panel} we show
the $J$-factor maps associated with a selection of
configurations taken from the literature, together with a spherical
benchmark corresponding to a gNFW profile with $\text{\textramshorns}=1.26$ (eq.~\eqref{eq:gnfw_spherical}). For all maps, including the spherical one, the scale parameters $r_s$ and $\rho_s$ are calibrated on the conditions of eqs.~\eqref{eq:rho_sun} and~\eqref{eq:M200} as described in section~\ref{sec:parameter_calibration}. These configurations are chosen to
illustrate different combinations of intrinsic axis ratios and
orientations. The isocontours in each panel
correspond to fixed fractions of the maximum $J$-factor of each
configuration, allowing the morphology of the
projected signals to be compared independently of their overall normalisation, quantified by the common colourmap.

Interestingly, departures from spherical symmetry in the underlying DM density distribution do not necessarily translate into equally
pronounced departures from circular symmetry in the projected
annihilation signal. For instance, the combination of shape and orientation parameters of the outer-halo configuration of
Shao et al.~\cite{Shao_2020} (middle panel in the top row of figure~\ref{fig:jfactor_panel}) produces a nearly circular morphology,
whereas the configuration of Putney et al.
\cite{putney2026clearpotentialrevealinglocaldark} (middle panel in the bottom row) results in a
strongly elongated and tilted signal given the extremely small $q=0.33$ and the rotation around the $y'$ axis of $-52^\circ$. The other configurations
illustrate intermediate cases, with different degrees of elongation
and different orientations in the sky. The morphology of the
annihilation signal therefore depends not only on the intrinsic
shape of the DM halo, but also on its orientation with respect to
the observer.  This motivates the systematic investigation of the
impact of both shape and orientation on the annihilation signal
that we carry out in the following sections.

\section{Methods}
\label{sec:analysis}
In this section, we describe the procedure adopted to investigate
the impact of the DM halo geometry on the morphology of the
annihilation signal. We introduce the parameter space explored,
the construction of the $J$-factor maps and the method used to
quantify their deviations from a spherical reference configuration.
We then describe two complementary approaches to the treatment of
the scale parameters of the density profile and discuss the
degeneracies arising in the morphological comparison.

\subsection{$J$-factor computation and parameter space}
\label{sec:Jfactor}
We compute the $J$-factor based on the construction described in section~\ref{sec:formalism}.  Given the axis ratios $(b,c)$, the Euler angles $(\alpha,\beta,\gamma)$ and the scale parameters $(r_s,\rho_s)$,  we first construct the triaxial density distribution described by the eqs.~\eqref{eq:triaxial_density} and~\eqref{eq:ellipsoidal_radius_normalised}. 
Through the coordinate transformation of eq.~\eqref{eq:complete_coordinate_transformation}, the density is then integrated along the l.o.s.\ to obtain the annihilation $J$-factor, $J(\ell,\glat)$, as defined in eq.~\eqref{eq:triaxial_jfactor}.\footnote{The l.o.s.\ integral is evaluated numerically
using \texttt{python}, and specifically the adaptive quadrature routine \texttt{scipy.integrate.quad}
in $\log_{10}s$, over the interval
$s\in[10^{-6},10^{4}]\,\mathrm{kpc}$, with a relative error of $10^{-5}$.}

The computation is repeated on a grid, varying  the values of the axis ratios and Euler angles.
We explore configurations with $a=1$, following the convention of section~\ref{sec:triaxial_parametrisation}, and with axis ratios $b$ and $c$ ranging from $0.2$ to $1$ in steps of $0.05$, subject to $c\leq b\leq 1$. The three Euler angles vary from $-90^\circ$ to $90^\circ$ in steps of $10^\circ$. This range covers all inequivalent orientations within our parametrisation, taking into account the symmetries of the principal axes discussed in section~\ref{sec:constraint_equivalence}. 
We refer to a given set  $\boldsymbol{\theta}= (b,c,\alpha, \beta,\gamma)$ as one {\em configuration} and denote by $\Theta$ the set of all configurations in the grid.
The whole  grid comprises approximately $10^6$ configurations ($153\times19^3=1\,049\,427$), where some of them describe the same physical halo (for instance $\alpha=\pm90^\circ$, all values of $\alpha$ when $b=c$, and the $\alpha$--$\gamma$ degeneracy at $\beta=\pm90^\circ$).

\medskip
As already mentioned in section~\ref{sec:state_of_the_art}, the literature indicates that both the intrinsic shape and the orientation of the DM halo  might vary with galactocentric distance. 
For example, dynamical studies have suggested different configurations in the inner and outer Galaxy, including a transition from an approximately oblate inner halo to a more triaxial outer halo~\cite{Vera_Ciro_2013}, as well as possible radial variations in shape and orientation inferred from the Sagittarius stream~\cite{Vasiliev_2020}. Constraints based on the flaring of the Galactic H\,\textsc{i} layer have also suggested an increasingly prolate halo at larger radii~\cite{Banerjee_2011}. More recent analyses using stellar data have provided further evidence for non-spherical configurations and radial variations in halo flattening and orientation~\cite{zhang_2025,Zhu_2026}. Tilted halo configurations have also been investigated in recent dynamical models of the Milky Way stellar halo~\cite{Dillamore_2026}. Similar radial variations in halo shape are found in cosmological simulations, where the inner and outer regions can retain different geometries as a consequence of the halo assembly history and baryonic processes~\cite{VeraCiro_2011,Zemp_2012}. On the simulation side, the presence of strong spiral arms in the baryonic distribution could produce correlated spiral arm signals as well in the DM distribution~\cite{Bernet:2025lhm}.

In this work, we nevertheless keep $(b,c,\alpha,\beta,\gamma)$ fixed with galactocentric distance. This choice is motivated by three considerations. First, existing dynamical constraints and simulation results do not establish a unique halo geometry, motivating a systematic exploration of the parameter space rather than the adoption of a specific radial profile. Second, our present goal is to establish whether triaxial configurations can produce an annihilation morphology distinguishable from the spherical reference. Third, the region of interest (ROI) considered here is relatively small, so a single shape and orientation provides a reasonable first description of the halo in the region relevant to our analysis. Our framework could be extended to radius-dependent shapes and orientations, but this would considerably enlarge the parameter space and is not yet sufficiently motivated by the available constraints.

\subsection{Morphological comparison with a reference template}
\label{sec:morphological_comparison}
In order to quantify the morphological differences between the annihilation signal produced by a chosen triaxial configuration and that of a reference configuration, we adopt a simple yet effective and computationally quick method that allows us to perform a signal comparison over the whole ROI, rather than being restricted to specific sectors or directions in the sky. We first describe the method in full generality\footnote{The described method is indeed general and 
could be applied to any reference configuration: e.g.\ another chosen triaxial distribution, an arbitrary 
heteromorphic DM distribution or a template associated with a specific astrophysical emission.} 
and then specify it to our goal: the difference between a triaxial and a spherical configuration.

All configurations  are evaluated over the ROI, a square of $40^\circ$ per side centred on the GC, using a cartesian grid in $(\ell, \glat)$ with an angular pixel size of $0.4^\circ$. We consider two prescriptions for the treatment of the Galactic plane: either the maps are left unmasked, or the region $|\glat|<2^\circ$ is masked.
Since we are interested in the morphology of the signal, each map is normalised so that the sum of the $J$-factor over the pixels included in the analysis equals a fixed value, identical for all configurations:
\begin{equation}
    \sum_i J_i(\boldsymbol{\theta}) = \mathcal{N},
    \label{eq:normalisation}
\end{equation}
where $\mathcal{N}$ is an arbitrary constant, which we set to $\mathcal{N}=1$.  The same normalisation is applied to the reference map. 
The same would hold if the $J$-factor were used to compute a photon flux: the particle-physics factor of eq.~\eqref{eq:flux_ann}, which depends on the DM mass, annihilation cross section and final state, is multiplicative and would therefore be removed by the normalisation. The comparison is therefore sensitive only to the shape of the map, and not to its absolute amplitude.
The order of operations is important. Masking the Galactic plane after normalisation would allow the bright central pixels to contribute to the normalisation, even though they are subsequently excluded from the comparison. Whenever the masked analysis is considered, we therefore apply the mask \emph{before} normalising, so that the sum in eq.~\eqref{eq:normalisation} runs only over the unmasked pixels.

Each triaxial map is compared with the map of the reference configuration through a pixel-wise $\chi^2$ statistics, which we refer to as the {\em morphological difference estimator (MDE)},
\begin{equation}
    \chi^2(\boldsymbol{\theta})
    =
    \sum_{i\in\mathrm{ROI}}
    \frac{\left[J_i(\boldsymbol{\theta})-J_i^{\mathrm{ref}}\right]^2}
    {\left(J_i^{\mathrm{ref}}\right)^2},
    \label{eq:chi2_definition}
\end{equation}
where the sum runs over the pixels of the ROI, excluding the masked ones when the mask is applied, $J_i(\boldsymbol{\theta})$ is the value of the normalised $J$-factor in pixel $i$ for the triaxial configuration $\boldsymbol{\theta}$, and $J_i^{\mathrm{ref}}$ is the corresponding value for the reference map.
Both maps are normalised as in eq.~\eqref{eq:normalisation}. Each pixel therefore contributes through its squared relative deviation from the reference.
In what follows, we refer to the exploration of the full space of halo configurations $\Theta$ through the computation of the $\chi^2$ in eq.~\eqref{eq:chi2_definition} as the \textit{parameter scan}. Unlike a standard $\chi^2$ minimisation, we are interested not only in the halo configurations that yield a $J$-factor map similar to $J^{\mathrm{ref}}$, but also in those that produce significant departures from the reference. We therefore evaluate the $\chi^2$ over the full grid of configurations, rather than using a minimiser, which would concentrate the evaluations around the best fit. This allows us to characterise the distribution of $\chi^2$ values across the parameter space, including its minimum, mean and maximum values, as discussed in section~\ref{sec:results}.

The reference map is used to define a morphological benchmark: the purpose of the comparison is to quantify how departures from the reference morphology, through changes in the intrinsic shape and orientation of the halo, modify the predicted annihilation signal. A small $\chi^2$ identifies configurations whose morphology is well described by the reference, whereas a large $\chi^2$ identifies configurations with more pronounced morphological differences from the reference. The normalisation by the reference value in each pixel ensures that we compare relative rather than absolute differences between the two maps. We stress that, since no measurement uncertainties enter eq.~\eqref{eq:chi2_definition}, this quantity is a figure of merit for the morphological distance between two maps rather than a statistical test in the strict sense.
Throughout this work, we quantify the morphological differences in terms of
\begin{equation}
    \Delta\chi^2(\boldsymbol{\theta})
    =
    \chi^2(\boldsymbol{\theta})
    -
    \min_{\boldsymbol{\theta}'\in\Theta}
    \chi^2(\boldsymbol{\theta}'),
    \label{eq:delta_chi2_definition}
\end{equation}
where the second term, hereafter denoted by
$\chi^2_{\mathrm{global,min}}$, is the minimum value of the MDE over the entire configuration grid $\Theta$. The notation $\Delta\chi^2$ indicates
that the global minimum has been subtracted, irrespective of
any subsequent profiling or averaging operation.
In the following, we compare all our configurations against a {\em reference configuration} consisting of a spherical gNFW profile, eq.~\eqref{eq:gnfw_spherical}, with inner slope $\text{\textramshorns} =1.26$. This value is representative of the range of slopes found to reproduce the spatial morphology of the GCE under the DM interpretation~\cite{Calore2015,DiMauro2021,Song:2024iup}. In our parametrisation, the reference corresponds to $b=c=1$, for which the orientation is irrelevant. We therefore set all Euler angles to zero. For consistency, the same inner slope $\text{\textramshorns} =1.26$ is used for all triaxial configurations, so that differences between the maps arise from the halo geometry and, where applicable, the scale parameters alone. We have verified that the results of our analysis remain
qualitatively unchanged when adopting a slightly different value of
the inner slope.
When considering the spherical configuration as reference, since it is included in
the parameter space  (as $b=c=1, \alpha=\beta=\gamma=0$) and yields $\chi^2=0$,  the minimum of
the $\chi^2$ is zero. Consequently, in our analysis,
$\Delta\chi^2(\boldsymbol{\theta})
=\chi^2(\boldsymbol{\theta})$, and the $\Delta\chi^2$ values reported e.g.\ in our figures directly quantify the morphological deviation from the
spherical reference signal.

A complete comparison with gamma-ray data would instead require specifying a particle-physics model, including the DM mass, annihilation cross section and annihilation channel, so that the predicted flux maps could be compared directly with the observations without normalising them. 
Moreover, it would also require modelling the known contributions to the gamma-ray sky, such as individual sources and diffuse emissions.
This goes beyond the scope of the present work, which focuses on the morphological dependence of the annihilation signal on the halo geometry.

\subsection{Fixed and physically calibrated scale parameters}
\label{sec:parameter_calibration}
We first investigate the shape and orientation of the halo while keeping the scale parameters $r_s$ and $\rho_s$ fixed to the reference values $r_s=20~\mathrm{kpc}$ and $\rho_s=1~\mathrm{GeV\,cm^{-3}}$. These choices are not necessarily consistent with the Milky Way normalisation conditions on the local DM density and virial mass, eqs.~\eqref{eq:rho_sun} and~\eqref{eq:M200}. The purpose of this first investigation is rather to isolate the effect of halo geometry on the $J$-factor morphology, before introducing these additional restrictions.

\medskip

While $\rho_s$ controls only the overall amplitude of the density profile, $r_s$ affects its radial structure and hence the relative intensity of different pixels when projecting along the l.o.s. Changing $\rho_s$ rescales the unnormalised annihilation $J$-factor by a common factor proportional to $\rho_s^2$, which cancels exactly after normalisation. The scale radius, on the other hand, can modify the relative distribution of the signal across the ROI. Fixing both parameters, we can therefore isolate the morphological effects associated with variations in the axis ratios and orientation of the halo. We will refer to this first scan as the $r_s, \rho_s$ {\em fixed} scan.

\medskip

In our second parameter scan, $r_s$ and $\rho_s$ are determined for each configuration by imposing the local density and virial mass normalisation conditions of eqs.~\eqref{eq:rho_sun} and~\eqref{eq:M200}, as discussed in section~\ref{sec:constraint_equivalence}. The scale parameters are therefore no longer independent inputs, but depend on the intrinsic shape and orientation through the adopted constraints.
Notice that, since the two conditions cannot always be satisfied exactly, we determine $r_s$ and $\rho_s$ for each configuration by fitting them simultaneously, using the
values and uncertainties of eqs.~\eqref{eq:rho_sun} and~\eqref{eq:M200}. 
We restrict the scale parameters to $0.5\leq r_s/\mathrm{kpc}\leq50$ and $10^{-3}\leq\rho_s/(\mathrm{GeV\,cm^{-3}})\leq10$.
We find that the two conditions are satisfied exactly for more than $66\%$ of the configurations of the grid. For a further $28\%$ the best fit is compatible with both within $2\sigma$ ($19\%$ within $1\sigma$), so that more than $94\%$ of the configurations are calibrated within $2\sigma$. The remaining $\sim 6\%$ cannot satisfy both conditions within $2\sigma$, and less than $1\%$ deviate by more than $3\sigma$.
We nevertheless keep these configurations in the scan with their best-fit scale parameters, so that the sampling of shapes and orientations is identical in the two scans, and we indicate in section~\ref{sec:results} the regions of the parameter space where they affect the results. We will refer to this second scan as the {\em physically calibrated} scan.

\subsection{Morphological degeneracies and equivalence classes}
\label{sec:morphological_degeneracies}

A feature of the comparison with the spherical benchmark is that the $\chi^2$ remains unchanged when the intrinsic shape is held fixed, one Euler angle is kept fixed and the signs of the other two angles are simultaneously reversed. This follows from the circular symmetry of the spherical template in its two-dimensional sky morphology: reflecting a triaxial map with respect to a Galactic coordinate axis leaves its pixel-wise comparison with the reference unchanged, provided that the ROI and the mask preserve the corresponding reflection symmetry. The resulting maps may therefore differ in orientation on the sky while yielding the same value of $\chi^2$. This degeneracy is specific to the adopted spherical reference and need not persist when comparing against a template with a different morphology.

The same symmetry is present in the physically calibrated scan. The transformations of eq.~\eqref{eq:T_sign_symmetries}, which reverse the signs of two Euler angles, leave the quantity $T$ of eq.~\eqref{eq:T_orientation} unchanged and therefore belong to the equivalence classes discussed in section~\ref{sec:constraint_equivalence}. Configurations within the same class share the same $(b,c)$ and the same $T$, and consequently yield the same values of $r_s$ and $\rho_s$ under the adopted normalisation conditions. The morphological symmetry of the comparison with the spherical reference therefore persists in the physically calibrated scan.

More precisely, $(\alpha,\beta,\gamma)\to(-\alpha,\beta,-\gamma)$ mirrors the map in $\ell$, $(\alpha,\beta,\gamma)\to(-\alpha,-\beta,\gamma)$ mirrors it in $\glat$, and $(\alpha,\beta,\gamma)\to(\alpha,-\beta,-\gamma)$ mirrors it in both, so that each of these configurations has exactly the same $\chi^2$ in both scans.

It is useful to distinguish these two aspects of the degeneracies. The first concerns the invariance of the morphological comparison under reflections of the sky maps, while the second originates from the equivalence relations induced by the Milky Way normalisation conditions. Together, they imply that geometrically distinct configurations, with different orientations, are not always distinguishable by the value of the $\chi^2$.

\section{Results and discussion}
\label{sec:results}
We now present the results of the morphological comparison introduced in section~\ref{sec:analysis}. We first consider the $J$-factor maps corresponding to the fixed scale parameters, in order to isolate the effects of intrinsic shape and orientation on the annihilation signal. We then examine the distribution of morphological differences across the parameter space and investigate how the results change when the scale parameters are physically calibrated to satisfy the Milky Way normalisation conditions introduced in section~\ref{sec:spherical_haloes} (see section~\ref{sec:parameter_calibration} for the calibration).

Throughout this section, we focus on the normalised, unmasked maps. We have also examined the prescription in which the Galactic plane is masked at latitudes $|\glat|<2^\circ$ before normalisation (see section~\ref{sec:morphological_comparison}), finding qualitatively similar results. Differences arise primarily in the relative ordering of configurations with comparable values of the MDE. In particular, configurations whose emission is strongly concentrated within the masked region can be affected differently by the two prescriptions. Since several configurations may yield very similar values of $\Delta \chi^2$, even relatively small changes in the relative pixel intensities can modify which configuration provides the minimum at a given point of the parameter space. The overall trends, however, remain largely unchanged.

\subsection{Interplay between shape and orientation}
\label{sec:results_fixed}

We begin by considering the parameter scan with $r_s=20~\mathrm{kpc}$ and $\rho_s=1~\mathrm{GeV\,cm^{-3}}$, keeping these parameters identical for all triaxial configurations and for the spherical reference. This allows us to investigate the morphological effects associated with variations in the intrinsic axis ratios and Euler angles without introducing configuration-dependent changes in the radial scale of the density profile.

\medskip

For any pair $(x,y)$, we define the {\em minimised-MDE} by taking the minimum of the $\chi^2$ while profiling over the other parameters
\begin{equation}
    \chi^2_{\mathrm{min}}(x,y)
    =
    \min_{\boldsymbol{\theta}\in\mathcal{S}_{x,y}}
    \chi^2(\boldsymbol{\theta}),
    \label{eq:results_min_profile}
\end{equation}
where $\mathcal{S}_{x,y}$ denotes the subset of configurations with the selected values of $(x,y)$, while all remaining parameters are allowed to vary over the scanned grid. 

\begin{figure}[!t]
    \flushleft
    \includegraphics[width=0.32\textwidth]{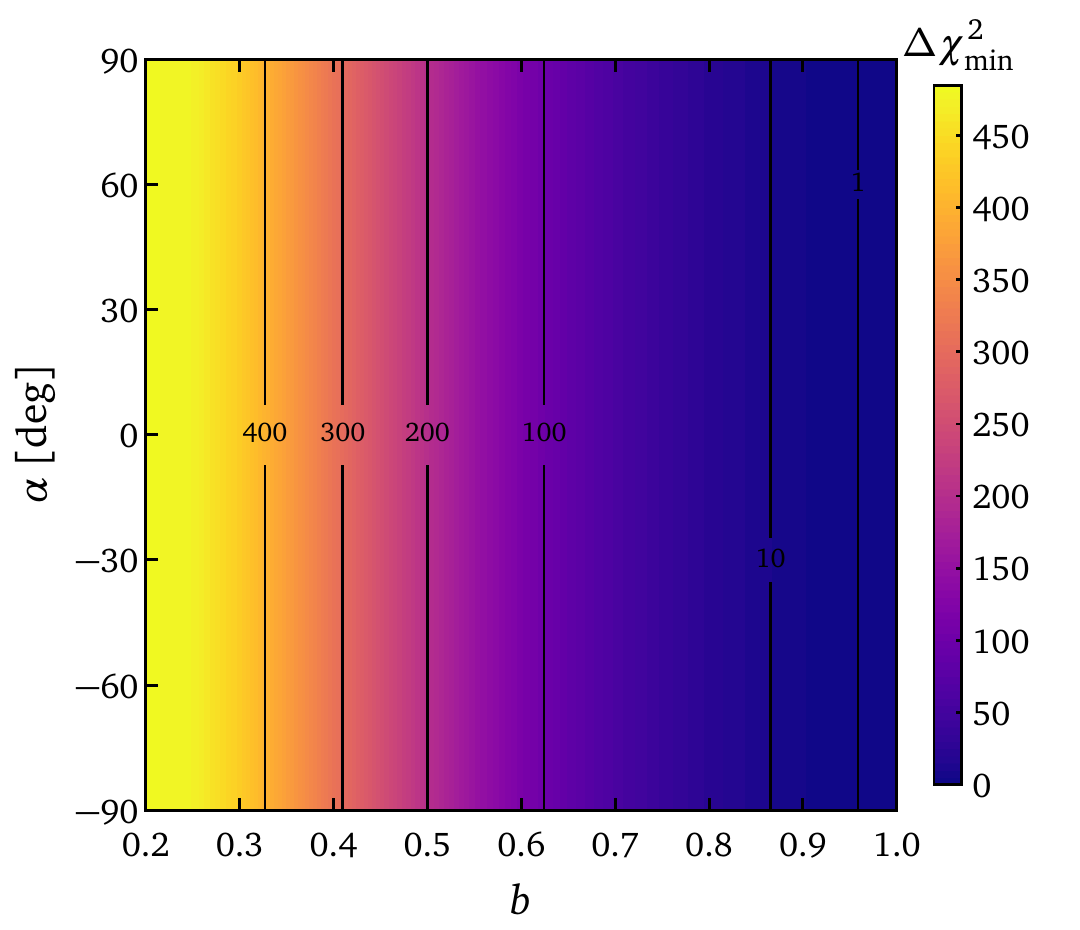}
    \includegraphics[width=0.32\textwidth]{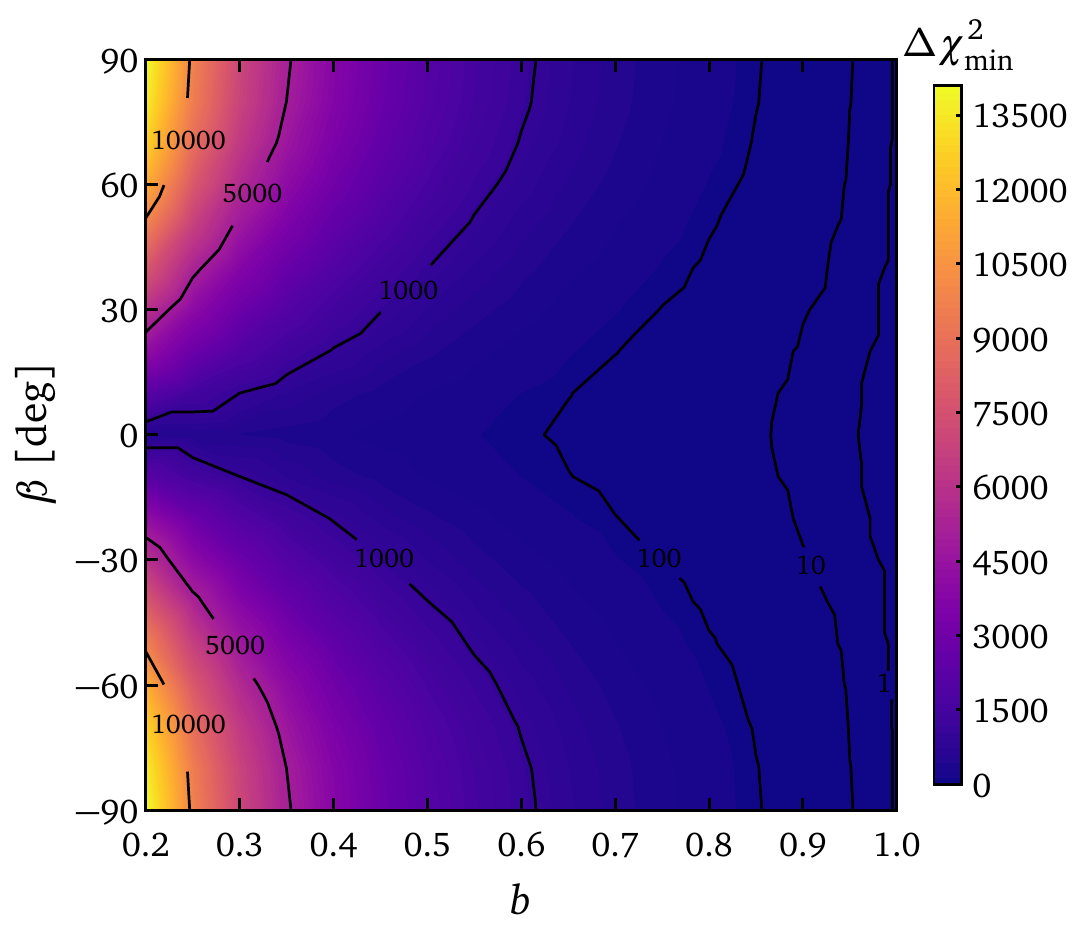}
    \includegraphics[width=0.32\textwidth]{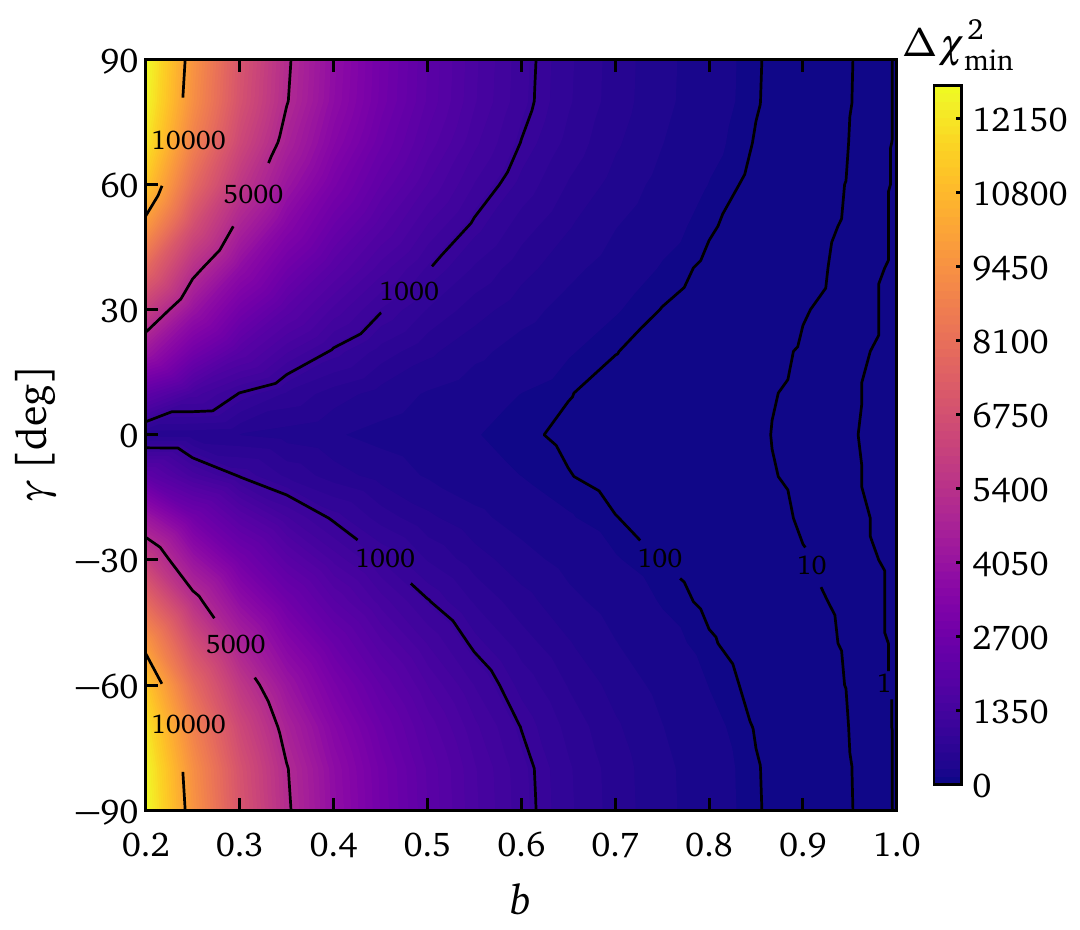} \\
    \includegraphics[width=0.32\textwidth]{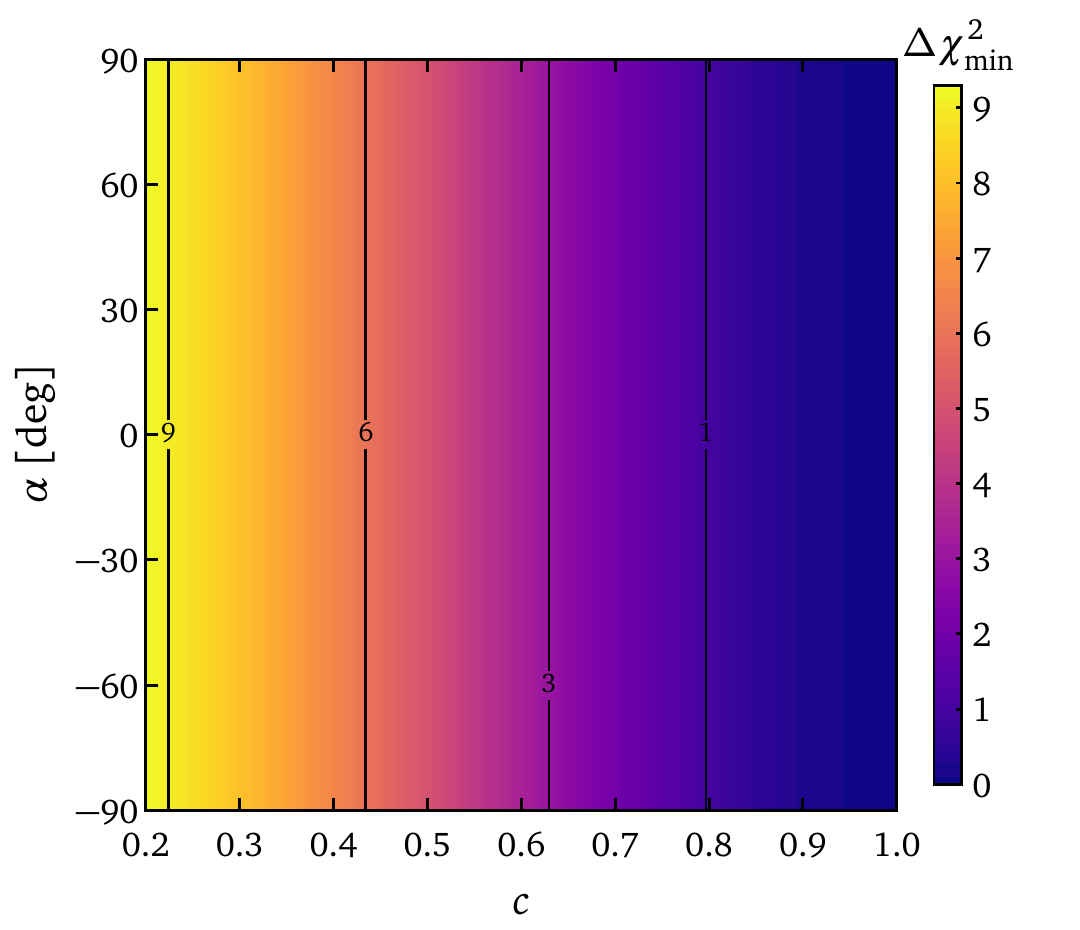}
    \includegraphics[width=0.32\textwidth]{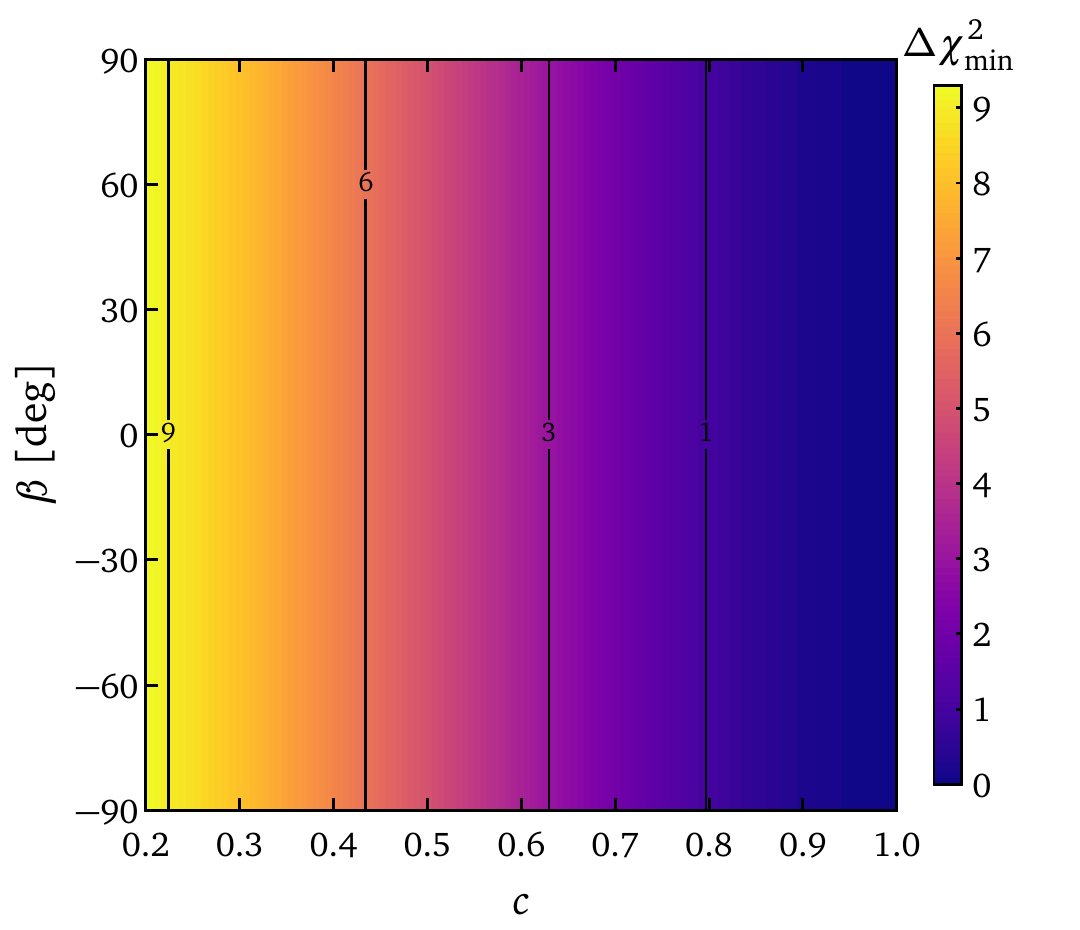}
    \includegraphics[width=0.32\textwidth]{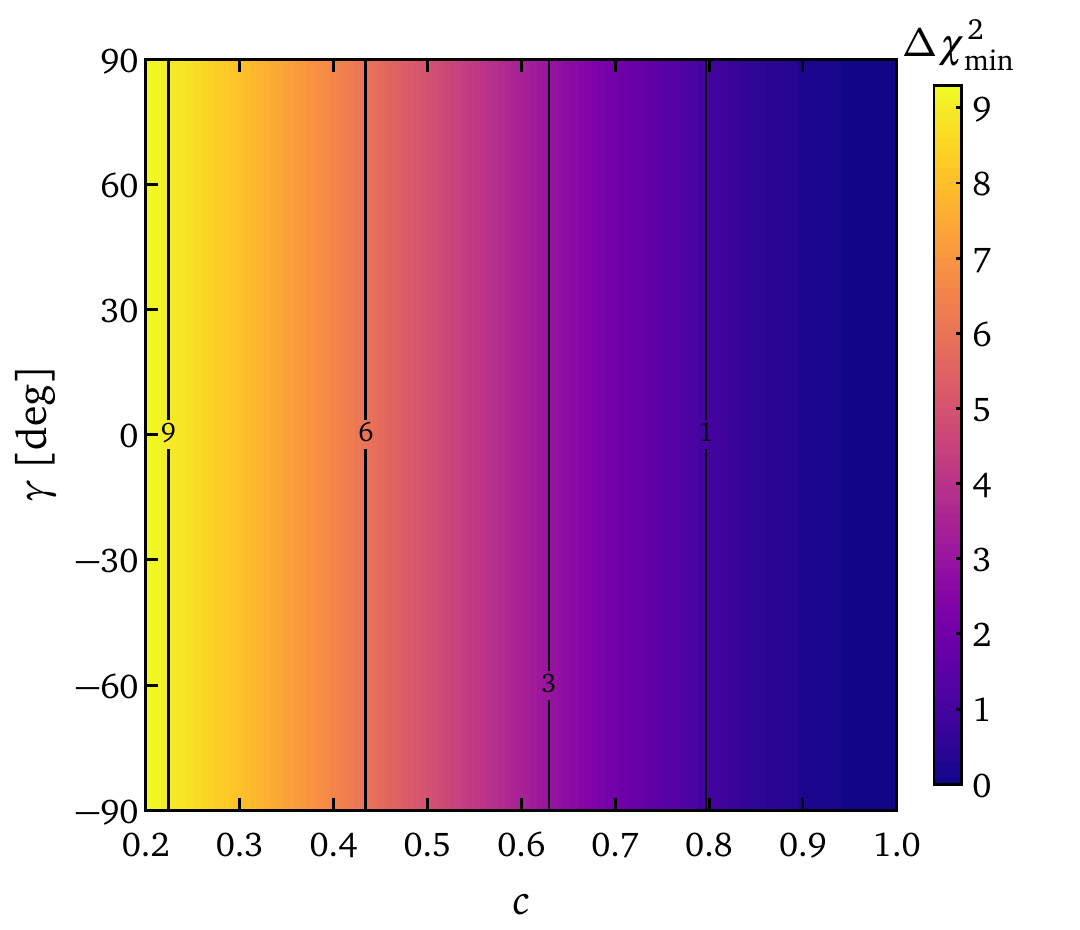} \\
     \par\noindent
    \begin{minipage}[c]{0.32\textwidth}
        \includegraphics[width=\linewidth]{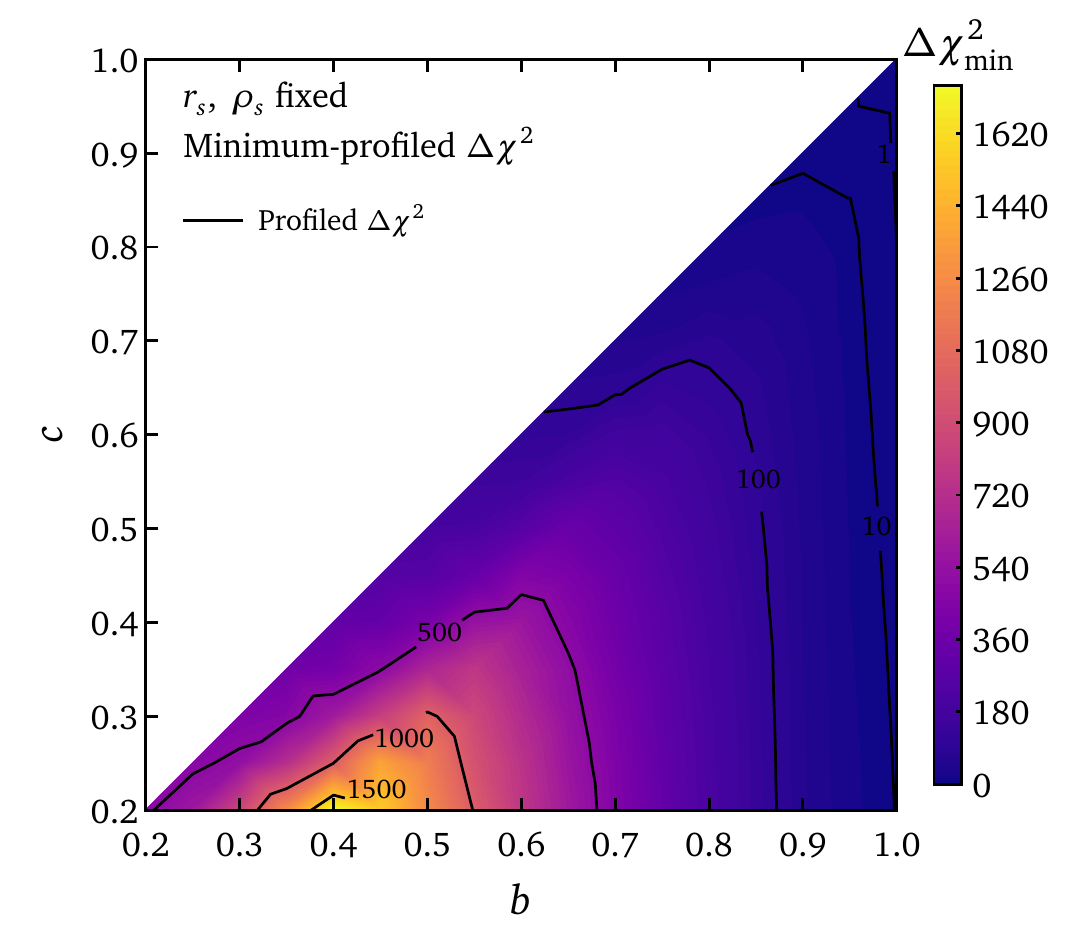}
    \end{minipage}%
    \hspace{0.02\textwidth}%
    \begin{minipage}[c]{0.64\textwidth}
        \captionsetup{width=\linewidth, margin=0pt}
        \caption{\em \textbf{Minimum-profiled morphological differences
        for fixed scale parameters.}
        The minimum-profiled $\Delta\chi^2$ (eq.~\eqref{eq:results_min_profile}) is shown in seven
        parameter planes for
        $r_s=20~\mathrm{kpc}$ and $\rho_s=1~\mathrm{GeV\,cm^{-3}}$.
        The upper and middle rows show $b$ and $c$ versus the
        Euler angles, respectively; the bottom panel shows $(b,c)$.
        At each point, the MDE is minimised over
        the remaining geometrical parameters. The black contours
        indicate selected values of $\Delta\chi^2_{\mathrm{min}}$. }
        \label{fig:min_chi_fixed}
    \end{minipage}
\end{figure}

Figure~\ref{fig:min_chi_fixed} presents this minimised-MDE for the seven two-dimensional projections of the parameter space.
Following the convention introduced in
eq.~\eqref{eq:delta_chi2_definition}, we report in
figure~\ref{fig:min_chi_fixed} the minimised-MDE
$\Delta\chi^2_{\mathrm{min}}$, expressed relative to the
global minimum of the scan. The minimum-profiled maps provide a useful starting point for understanding how the intrinsic geometry of the halo can be compensated by its orientation with respect to the observer. In particular, they allow us to identify regions of the parameter space containing at least one configuration whose projected annihilation morphology closely resembles that of the spherical reference.

Let us recap the procedure so far, and describe its main features, using a specific example. 
Let us choose the pair of parameters $b$ and $c$ and therefore focus on the $(b,c)$ plane (bottom panel of figure~\ref{fig:min_chi_fixed}).
Each point in this plane corresponds to a collection of configurations obtained by scanning all other
parameters (i.e.\ the angles $\alpha, \beta, \gamma$). Each one of these configurations will possess an MDE computed according to eq.~\eqref{eq:chi2_definition} (and eq.~\eqref{eq:delta_chi2_definition}), that quantifies its distance 
from the spherical morphology. Among these configurations, the quantity in eq.~\eqref{eq:results_min_profile} picks the one with the
minimum distance (i.e.\ the most similar to spherical) and assigns this value to the point in the plane. 

Along the boundary $b=1$ (right side of the triangle), the halo is intrinsically oblate, and configurations with different values of $c$ can produce a circular projected morphology when appropriately oriented. In our parametrisation, this occurs when the halo is rotated by $\beta=\pm90^\circ$, aligning its symmetry axis with the observer's direction towards the GC. Therefore, along all this side of the plane, the minimised-MDE is close to zero.
Similarly, along the diagonal $b=c$, the halo is intrinsically prolate (rugby ball shaped) and, when seen from the tip, appears to have a spherical-like morphology. In our parametrisation, this corresponds to configurations with vanishing rotation angles. In both cases, the symmetry axis of the density
distribution is aligned with the direction of the observer,
resulting in a circularly symmetric projected signal. The remaining
differences with respect to the spherical reference arise from
differences in the radial distribution.
In contrast, the largest values of the minimised-MDE are found for strongly triaxial haloes, away from both axisymmetric boundaries. The maximum is reached at $b=0.40$ and $c=0.2$, for which the minimisation finds $\Delta\chi^2_{\mathrm{min}}\simeq 1739$ (for a configuration with angles $(\alpha,\beta,\gamma)=(-90^\circ,0^\circ,0^\circ)$). Although the major axis is aligned with the
l.o.s.\ towards the GC, the two transverse
axes differ by a factor of two, resulting in a non-circular
projected morphology. For this intrinsic shape, even the most favourable orientation among those explored in our scan produces an annihilation morphology that differs substantially from the spherical reference.

These examples illustrate that the observed morphology depends on the combination of intrinsic shape and orientation, rather than on either separately.

\medskip

The remaining parameter planes in figure~\ref{fig:min_chi_fixed} can be interpreted in a similar way. In particular, these minimum-profiled maps show that the axis ratios strongly influence the lowest morphological differences that can be achieved, while the angular parameters determine whether a given intrinsic shape can be oriented so as to approach the spherical reference.
Let us see how the projections 
allow us to investigate this interplay in more detail. In the $(b,\alpha)$ plane, the contours
are essentially vertical, indicating that the minimised-MDE
depends on $b$ but is independent of
$\alpha$. For a given value of $b$, variations in $\alpha$
can therefore be compensated by suitable choices of the remaining parameters. The minimised-MDE nevertheless increases towards
smaller values of $b$, reaching values of several hundred for
the most elongated configurations. A different behaviour is
observed in the $(b,\beta)$ and $(b,\gamma)$ planes, where
the minimised-MDE exhibits a more pronounced
dependence on the orientation, particularly for small values of
$b$. The smallest values of the minimised-MDE are obtained for
values of $\beta$ or $\gamma$ close to zero, while significantly
larger differences are found as the absolute values of these
angles increase, with a maximum  $\Delta\chi^2_{\mathrm{min}}$ for $\beta, \gamma =\pm 90^\circ$. This behaviour can be understood in terms of
the orientation of the major axis of the halo with respect to
the observer: for strongly elongated haloes, rotations that
displace the major axis away from the l.o.s.\ can enhance
the elongation of the projected annihilation signal. As $b$
approaches unity, this angular dependence becomes progressively
less pronounced.

Finally, the three projections involving $c$, shown
in the middle row of figure~\ref{fig:min_chi_fixed}, exhibit
a remarkably similar behaviour. In all three cases, the contours
are vertical and the minimised-MDE 
remains small throughout the parameter plane, with values of order $10$ even for the smallest values of $c$ considered here.
The contrast with the projections involving $b$ can be understood
from the different restrictions imposed on the intrinsic shape
during the profiling operation. For a fixed value of $c$, the
remaining axis ratio can vary over the interval
$c\leq b\leq1$, allowing both oblate and prolate configurations
to be explored. Conversely, fixing $b$ to a small value
restricts $c$ to similarly small values. The profiling operation therefore has greater
freedom to explore different intrinsic shapes that may compensate for the imposed orientation when
$c$, rather than $b$, is held fixed.

\medskip

These arguments show that the minimised-MDE provides an interesting assessment. However, the information it carries about the parameter space is only partial. By construction, it retains only the smallest value of $\Delta \chi^2$ at each point of a two-dimensional projection, regardless of how many other configurations yield comparable values of $\Delta\chi^2$. Consequently, a small value of $\Delta\chi^2 _{\mathrm{min}}$ does not necessarily imply that the corresponding intrinsic shape typically produces a spherical-like signal. It may instead correspond to a relatively special orientation.

\subsection{Morphological extrema and impact of physical calibration}
\label{sec:results_adapted}
The minimum-profiled results discussed
above establish under which geometrical conditions a
non-spherical Galactic DM halo density can produce an annihilation signal
close to the spherical reference. However, the existence
of such configurations does not inform us about how
representative they are of the orientations accessible
to a given intrinsic shape, nor about the magnitude
of the morphological deviations that the same shape
can produce for less favourable orientations.
Furthermore, the previous results were obtained under
the assumption of fixed scale parameters, and it remains
to be established to what extent they are preserved
when the halo is required to satisfy the adopted
Milky Way normalisation conditions.
To address these questions, we extend our analysis
to physically calibrated scale parameters and
complement the minimised-MDE with
additional quantities characterising the distribution
of morphological differences.

\medskip

For a given pair $(x,y)$, we define the {\em maximised-MDE} by taking the maximum of the $\chi^2$ while profiling over the other parameters, analogously to eq.~\eqref{eq:results_min_profile},

\begin{equation}
    \chi^2_{\mathrm{max}}(x,y)
    =
    \max_{\boldsymbol{\theta}\in\mathcal{S}_{x,y}}
    \chi^2(\boldsymbol{\theta}).
    \label{eq:results_max_profile}
\end{equation}
While the minimum identified the configuration most similar to the spherical reference, this maximum identifies the configuration producing the largest morphological difference within the same subset of parameter space.

To characterise the distribution of configurations beyond these extreme values, we introduce {\em global percentile fractions}. Let $\chi^2_P$ denote the value of the MDE corresponding to the $P^{\rm th}$ percentile of the full scan. For each point $(x,y)$, we define two fractions
\begin{equation}
    f_{<P}(x,y)
    =
    \frac{1}{N_{x,y}}
    \sum_{\boldsymbol{\theta}\in\mathcal{S}_{x,y}}
    H\left[
        \chi^2_P-\chi^2(\boldsymbol{\theta})
    \right],
    \label{eq:results_fraction_below}
\end{equation}
and
\begin{equation}
    f_{>P}(x,y)
    =
    \frac{1}{N_{x,y}}
    \sum_{\boldsymbol{\theta}\in\mathcal{S}_{x,y}}
    H\left[
        \chi^2(\boldsymbol{\theta})-\chi^2_P
    \right],
    \label{eq:results_fraction_above}
\end{equation}
where $N_{x,y}$ is the number of configurations in the corresponding subset and $H$ denotes the Heaviside step function. The first is the fraction of configurations with MDE below the percentile threshold, and the second the fraction above it. The percentile thresholds are computed over the entire scan but separately for the fixed one 
and the physically calibrated one, so that the fractions
characterise the distribution of morphological differences
relative to the full distribution of each scan. 

To complement the information provided by the
 MDE and its distribution, we also consider
the {\em radial concentration} of the annihilation signal, defined as
\begin{equation}
    C(\boldsymbol{\theta})
    =
    \frac{I_{\boldsymbol{\theta}}(<3^\circ)}
         {I_{\boldsymbol{\theta}}(<10^\circ)},
    \label{eq:results_concentration}
\end{equation}
where $I_{\boldsymbol{\theta}}(<\psi)$ denotes the integrated intensity of the $J$-factor within an angular distance $\psi$ from the GC. While the MDE quantifies
the overall differences between the two-dimensional maps,
the concentration specifically probes the radial distribution.
Since our analysis focuses on deviations
from the spherical reference, we express the concentration
of each configuration relative to that of the corresponding
spherical benchmark, $C(\boldsymbol{\theta})/C_{\mathrm{sph}}$.
The reference concentrations are $C^{\mathrm{fixed}}_{\mathrm{sph}}=0.543$
and $C^{\mathrm{phys\,cal}}_{\mathrm{sph}}=0.546$ for the fixed and physically
calibrated scans, respectively. 
Values of this ratio larger
(smaller) than unity indicate a more (less) concentrated
annihilation signal with respect to the corresponding
spherical reference. This normalisation allows for a direct
comparison of relative changes in concentration between
the two scans.

\begin{figure}[!t]
    \centering
    \includegraphics[width=0.48\textwidth]{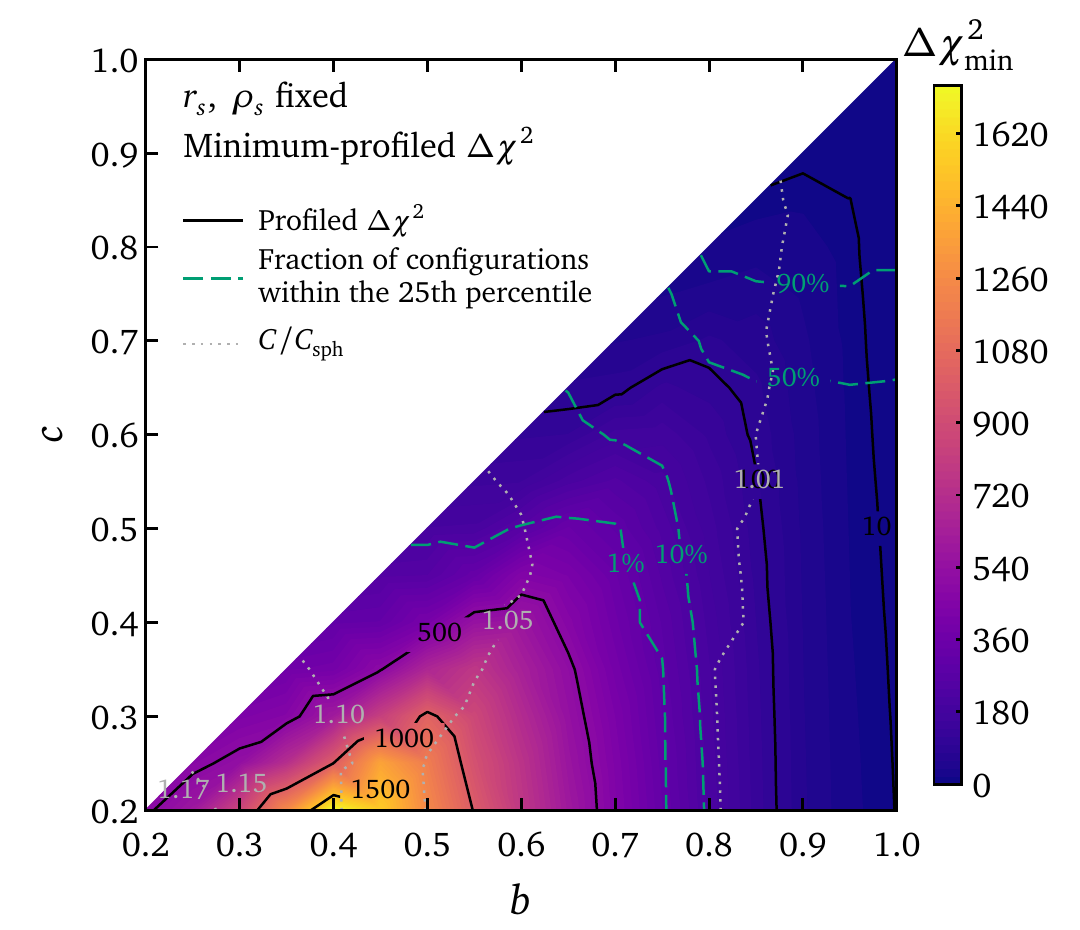}    
    \includegraphics[width=0.48\textwidth]{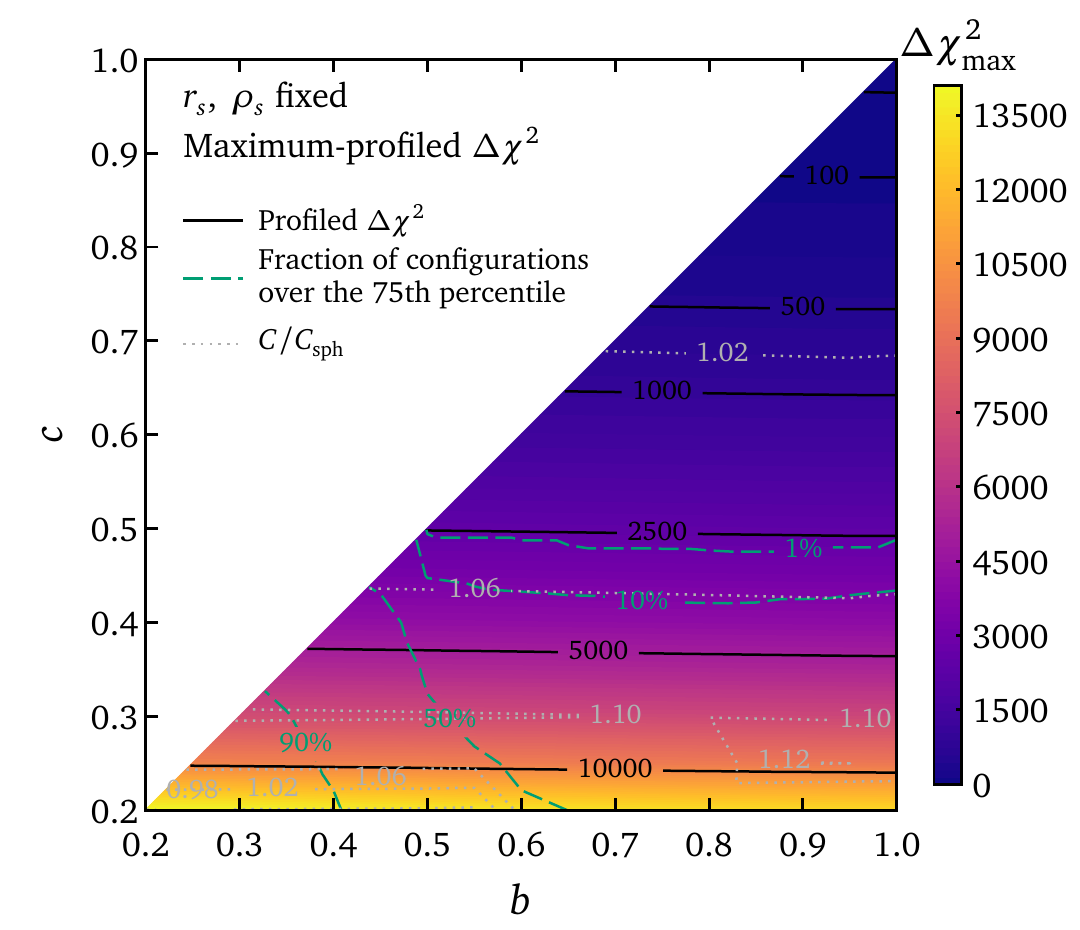} \\
    \includegraphics[width=0.48\textwidth]{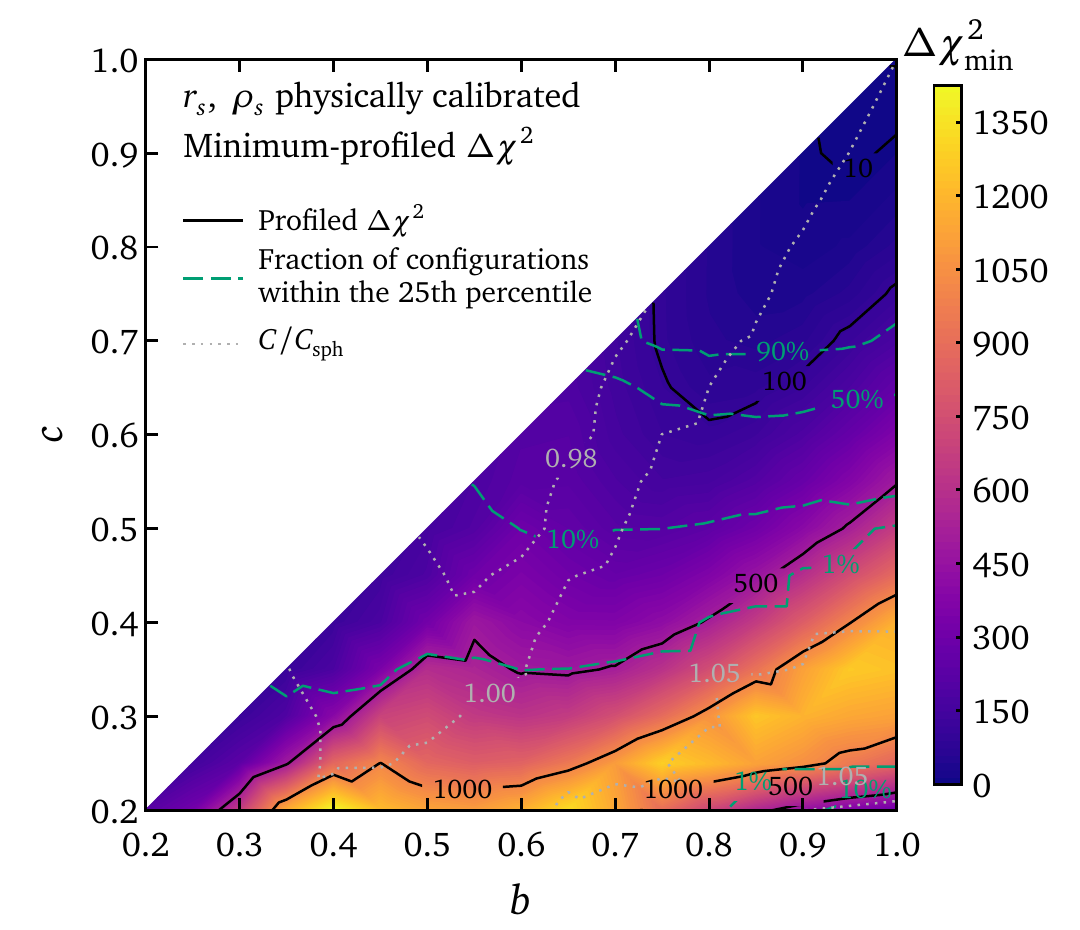} 
    \includegraphics[width=0.48\textwidth]{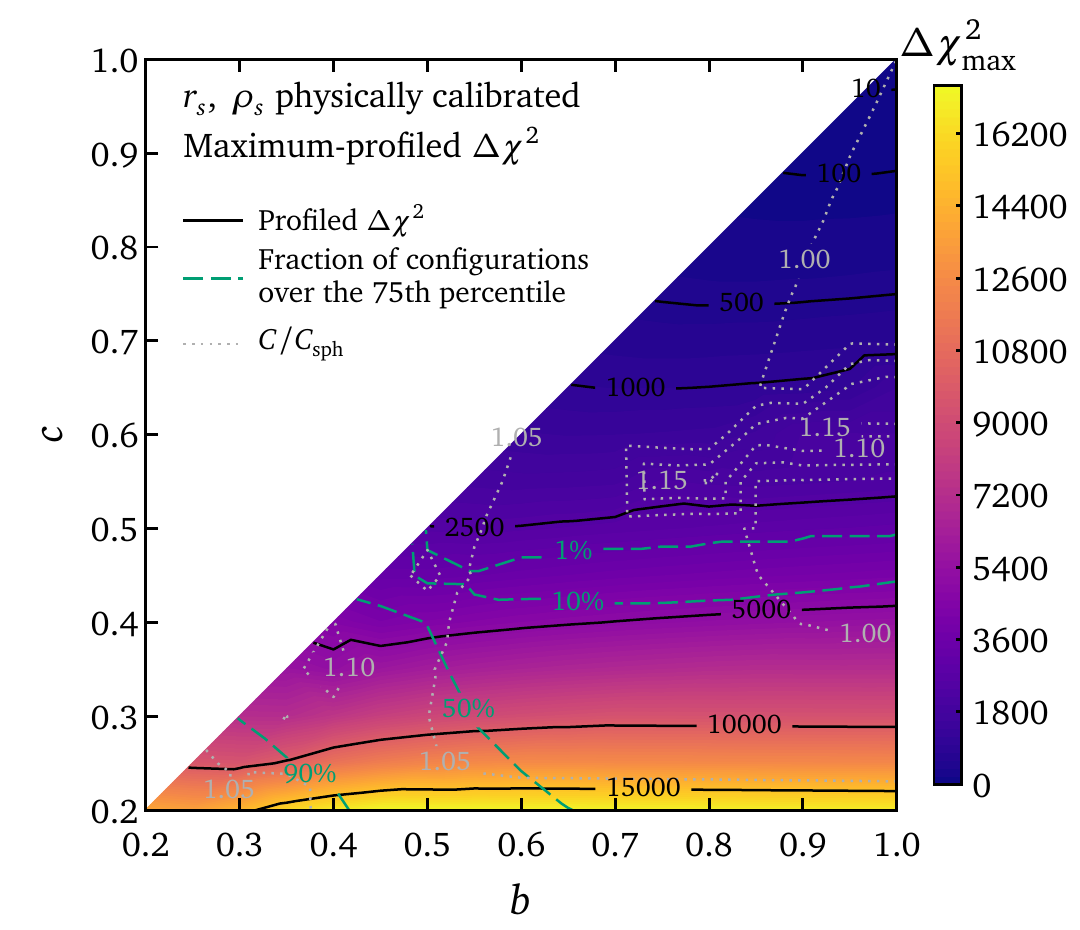}    
    \caption{\em \textbf{Minimum- and maximum-profiled
    morphological differences in the intrinsic axis-ratio plane.}
    The minimum-profiled (left) and maximum-profiled (right)
    $\Delta\chi^2$ are shown in the $(b,c)$ plane for
    fixed (upper row) and physically calibrated (lower row)
    scale parameters.
    The black contours indicate selected values of the
    corresponding profiled MDE.
    The green dashed contours indicate the fraction of
    configurations lying below the global $25^{\rm th}$ percentile
    (left) and above the global $75^{\rm th}$ percentile (right),
    computed separately for each scan.
    The grey dotted contours indicate the concentration
    ratio $C/C_{\mathrm{sph}}$ of the configurations
    selected by the respective profiling operation,
    with $C^{\mathrm{fixed}}_{\mathrm{sph}}=0.543$ and
    $C^{\mathrm{phys\,cal}}_{\mathrm{sph}}=0.546$ for the fixed and
    physically calibrated scans, respectively.}
    \label{fig:min_max_conc_perc}
\end{figure}

\medskip
Let us now illustrate the use of these newly introduced quantities (eqs.~\eqref{eq:results_max_profile},~\eqref{eq:results_fraction_below},~\eqref{eq:results_fraction_above}, ~\eqref{eq:results_concentration}) by focusing on the most interesting (and intuitively understandable) case of the $(b,c)$ plane. Figure~\ref{fig:min_max_conc_perc} shows the minimised- and maximised-MDE  
in the $(b,c)$ plane (left and right panels, respectively), together with contours of $f_{<25}$ and $f_{>75}$. The upper panels correspond to the fixed-scale-parameter scan, while the lower panels show the results obtained with physically calibrated scale parameters. The grey dotted contours indicate the concentration
ratio $C/C_{\mathrm{sph}}$ of the configurations selected
by the respective profiling operations.

The fraction contours provide information that cannot be inferred from the profiled extrema alone. In particular, they distinguish regions where spherical-like configurations are relatively common from regions where a low minimum is achieved only for a restricted set of orientations.

Let us first consider the minimum-profiled
results for fixed scale parameters (upper-left panel of
figure~\ref{fig:min_max_conc_perc}).
As discussed in section~\ref{sec:results_fixed}, small values
of $\Delta\chi^2_{\mathrm{min}}$ are found along both
axisymmetric boundaries, while larger morphological
differences are obtained for strongly triaxial configurations.
The percentile fraction contours, however, reveal a different
behaviour along the two axisymmetric boundaries.
In the region approaching spherical symmetry (upper right corner of the plane), more than
$90\%$ of the configurations lie below the global 25$^{\rm th}$
percentile. Along the oblate boundary ($b=1$), relatively
large fractions persist even for substantially flattened
haloes, whereas the fraction decreases considerably as
$b$ decreases. Along the prolate boundary ($b=c$),
the fraction decreases more rapidly as we move away from
the spherical limit.
Thus, although both oblate and prolate haloes can produce
annihilation morphologies close to the spherical reference,
the fraction of sampled orientations yielding small
morphological differences is generally larger in the
oblate case.

The concentration contours exhibit a stronger dependence
on $b$ than on $c$, particularly towards larger values
of $b$, while along the oblate boundary the concentration is approximately that of the spherical benchmark. All the displayed contours correspond to
$C/C_{\mathrm{sph}}>1$, with the concentration generally
increasing as $b$ decreases.
Interestingly, an enhancement in concentration is also
observed along the prolate boundary, despite the small
values of the minimised-MDE.
This suggests that projection effects can compensate
for the intrinsic geometrical asymmetry of the halo
without necessarily reproducing the radial distribution
of the spherical annihilation signal.

When the scale parameters are physically
calibrated (lower-left panel of
figure~\ref{fig:min_max_conc_perc}), the minimised-MDE retains the general tendency to increase
towards smaller values of both intrinsic axis ratios.
However, the curvature and overall structure of the (black)
contours differ substantially from those obtained
with fixed scale parameters.
In particular, a band of enhanced morphological
deviations emerges around $c\simeq 0.3$--$0.35$,
extending towards the oblate boundary, where
$\Delta\chi^2_{\mathrm{min}}$ reaches values of
about $1100$--$1250$, close to those of the most triaxial
haloes ($\Delta\chi^2_{\mathrm{min}}\simeq 1400$).
Also, the percentile fraction contours exhibit a more
pronounced horizontal structure than in the fixed case, indicating a weaker dependence on $b$.
The aforementioned band is also reflected in the
distribution of the percentile fractions, with less
than $1\%$ of the configurations lying below the global
25$^{\rm th}$ percentile over this band-like extended region of the
parameter plane.
Interestingly, towards the oblate boundary (right side of the plot) and for
very small values of $c$, this fraction increases
again, exceeding $10\%$. This region, however, is where the configurations that
cannot be calibrated within $2\sigma$ are most frequent
(section~\ref{sec:parameter_calibration}): for large $b$ and $c\lesssim 0.35$, the minimum is often attained
by one of them, and at $c=0.2$ all the configurations lying below the 25$^{\rm th}$ percentile near the oblate boundary belong to this subset. The minimum is also often attained by one of them near the prolate boundary, for $c\lesssim0.35$.
Unlike in the fixed case, the concentration contours reveal configurations with both reduced and enhanced concentrations relative to the spherical benchmark. Reduced concentrations, down to $C/C_{\mathrm{sph}}\simeq 0.97$, are found close to the prolate boundary, while the concentration increases towards the oblate boundary, with contours approximately parallel to the prolate boundary. Enhancements larger than $5\%$ are only found for $c\lesssim 0.35$ and sufficiently large $b\gtrsim 0.65$, i.e.\ mostly in the region of the band of enhanced $\Delta\chi^2_{\mathrm{min}}$.
This feature may help explain the enhanced
minimised-MDE observed
at relatively large values of $b$ compared with
the fixed-scale-parameter case.
Indeed, although projection effects can substantially
compensate for the intrinsic geometrical asymmetry
of nearly oblate haloes, the modification of the
radial distribution of the annihilation signal
induced by the physical calibration of the scale
parameters may introduce additional morphological
differences with respect to the spherical benchmark.

\medskip

The maximum-profiled maps (right panels in figure~\ref{fig:min_max_conc_perc}) provide the complementary
perspective, identifying the intrinsic shapes that can
produce the largest deviations from the spherical
reference. The upper-percentile fraction contours then
indicate whether these strongly different morphologies
are typical of a given intrinsic shape or occur only
for particular orientations.

The maximum-profiled results for fixed
scale parameters (upper-right panel of
figure~\ref{fig:min_max_conc_perc}) exhibit a markedly
different behaviour from their minimum-profiled
counterpart.
While the minimised-MDE displays a strong
dependence on both intrinsic axis ratios, the
approximately horizontal contours of
$\Delta\chi^2_{\mathrm{max}}$ indicate that the largest
morphological differences are almost independent of $b$
and increase as $c$ decreases.
This suggests that the largest accessible morphological
deviations are primarily determined by the contrast
between the longest and shortest principal axes of
the halo.
A similar dependence is initially observed in the
percentile fraction contours: for $c\gtrsim 0.5$,
less than approximately $1\%$ of the configurations
lie above the global $75^{\rm th}$ percentile.
While the $1\%$ and $10\%$ contours are approximately
horizontal, the contours corresponding to larger fractions
exhibit an increasingly pronounced dependence on both
intrinsic axis ratios.
Thus, while $c$ primarily determines the magnitude
of the largest accessible morphological deviations,
both axis ratios play a role in determining how common
such deviations are among the sampled configurations.
The concentration ratio also exhibits a predominantly
horizontal contour structure, in contrast to that
observed in the minimum-profiled case.
The concentration initially increases as $c$
decreases, reaching values of $C/C_{\mathrm{sph}}$
of approximately $1.10$ at $c\simeq0.3$, and locally $1.12$ for nearly oblate haloes at $c=0.25$.
For smaller values of $c$, this trend reverses
and the concentration decreases, falling even slightly below that of the spherical benchmark, $C/C_{\mathrm{sph}}\simeq0.98$, at $c=0.2$ and
$b\lesssim 0.55$, while
$\Delta\chi^2_{\mathrm{max}}$ continues to increase.
An increasingly elongated annihilation signal can
therefore exhibit progressively larger morphological
deviations without becoming increasingly concentrated
within circular apertures centred on the GC.

The maximum-profiled results obtained
with physically calibrated scale parameters
(lower-right panel of figure~\ref{fig:min_max_conc_perc})
reach larger values of
$\Delta\chi^2_{\mathrm{max}}$ than the fixed case. The configurations selected by the maximum are all
calibrated within $2\sigma$ (see section~\ref{sec:parameter_calibration}). 
As in the fixed case, the contours are approximately horizontal
over most of the plane, so that $c$ remains the dominant
parameter determining the largest accessible morphological
deviations, with a dependence on $b$ that becomes appreciable only for strongly triaxial haloes, $b\lesssim0.5$.
Similarly, the percentile fraction contours exhibit
a weak dependence on $b$ for small fractions,
whereas the $50\%$ and $90\%$ contours display a
more pronounced dependence on both intrinsic axis
ratios.
In contrast, the concentration contours exhibit
a substantially different structure from that
observed in the fixed case. 
The concentration ratio remains between approximately $0.99$
and $1.08$ over most of the plane, increasing slightly as $c$
decreases. Larger values are only found in small regions of the plane, most notably around $c\simeq0.6$ towards the oblate boundary, where the maximum is
attained by compact haloes with $C/C_{\mathrm{sph}}\simeq1.15$.
Large morphological deviations can therefore be associated with either strongly enhanced or nearly spherical-like concentrations, further illustrating that changes in the radial concentration of the
annihilation signal do not necessarily follow
the overall morphological deviations.

Taken together, the minimum- and
maximum-profiled results reveal a fundamentally
different dependence on the intrinsic geometry
of the halo.
While the smallest accessible morphological deviations
depend strongly on both intrinsic axis ratios and
on the prescription adopted for the scale parameters,
the largest accessible deviations are predominantly
governed by $c$ in both scans.
The physical calibration therefore modifies both
extrema, but in different ways: it reshapes the region
of smallest deviations, and it changes the value rather
than the overall $c$ dependence of the largest ones.
In both cases, the configuration providing the minimum
or the maximum at a given intrinsic shape can differ
between the two scans.
The substantial differences between the corresponding
concentration contours further highlight the
complementary information provided by the
 MDE and the concentration.

\subsection{Average morphological dependence on halo geometry and implications for the Milky Way}

The preceding analysis has revealed
a substantially different dependence on the intrinsic
halo geometry depending on whether the MDE is minimised or maximised over orientations.
Although the percentile fractions provide information
on how representative small and large morphological
deviations are, they characterise the distribution
of configurations with respect to specific thresholds.
We therefore introduce one last quantity: the {\em averaged-MDE}, which provides a complementary description
of the overall behaviour of the configurations
contributing to each point of the parameter space,
without selecting particular orientations or imposing
percentile thresholds. For a pair $(x,y)$, we define

\begin{equation}
    \overline{\chi^2}(x,y)
    =
    \frac{1}{N_{x,y}}
    \sum_{\boldsymbol{\theta}\in\mathcal{S}_{x,y}}
    \chi^2(\boldsymbol{\theta}).
    \label{eq:results_mean_profile}
\end{equation}

Unlike the minimum and maximum, this quantity characterises the overall behaviour of the configurations contributing to each point, rather than selecting a particular one. All configurations contributing to a given
point are assigned equal weights.
The corresponding average concentration is defined as

\begin{equation}
    \overline{C}(x,y)
    =
    \frac{1}{N_{x,y}}
    \sum_{\boldsymbol{\theta}\in\mathcal{S}_{x,y}}
    C(\boldsymbol{\theta}).
    \label{eq:results_mean_concentration}
\end{equation}
As for the concentration associated with
the profiled extrema, we express this quantity relative
to the corresponding spherical benchmark,
$\overline{C}/C_{\mathrm{sph}}$.

\medskip 

\begin{figure}[!t]
    \flushleft
    \includegraphics[width=0.32\textwidth]{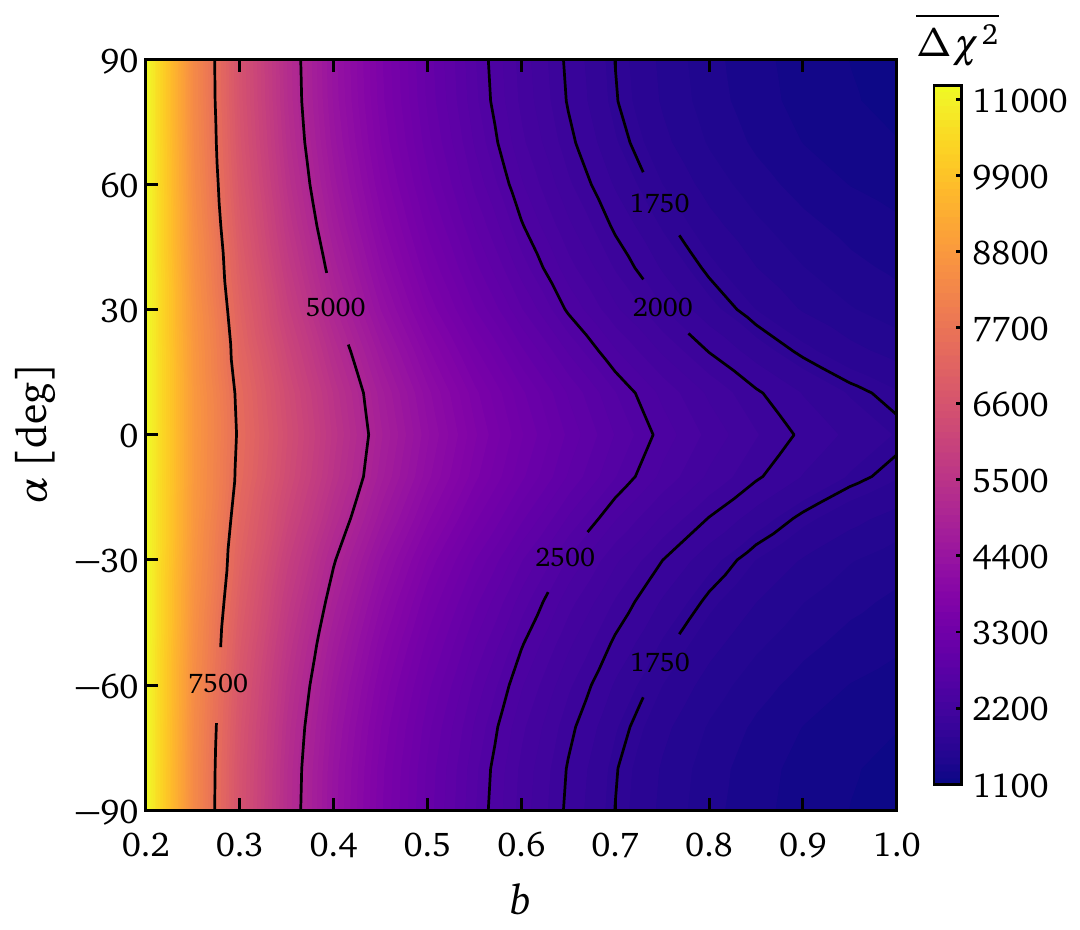}    
    \includegraphics[width=0.32\textwidth]{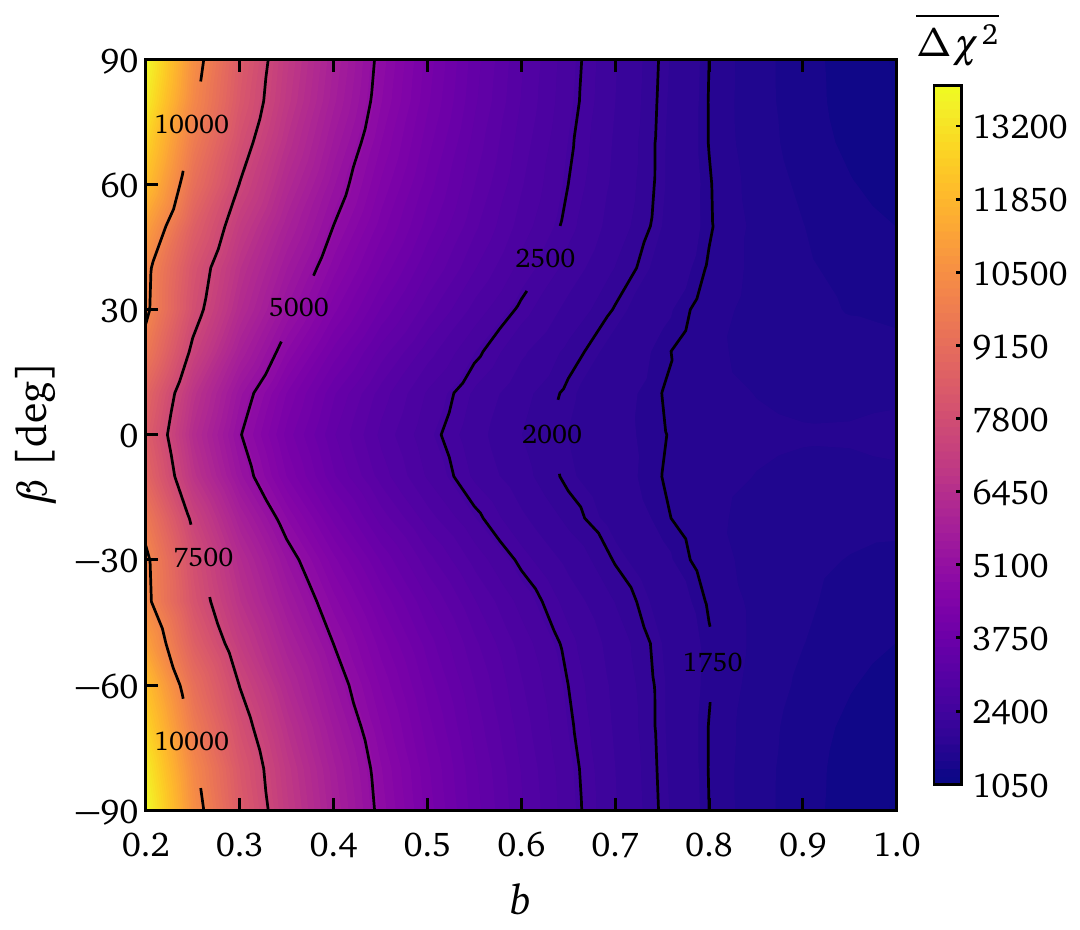}
    \includegraphics[width=0.32\textwidth]{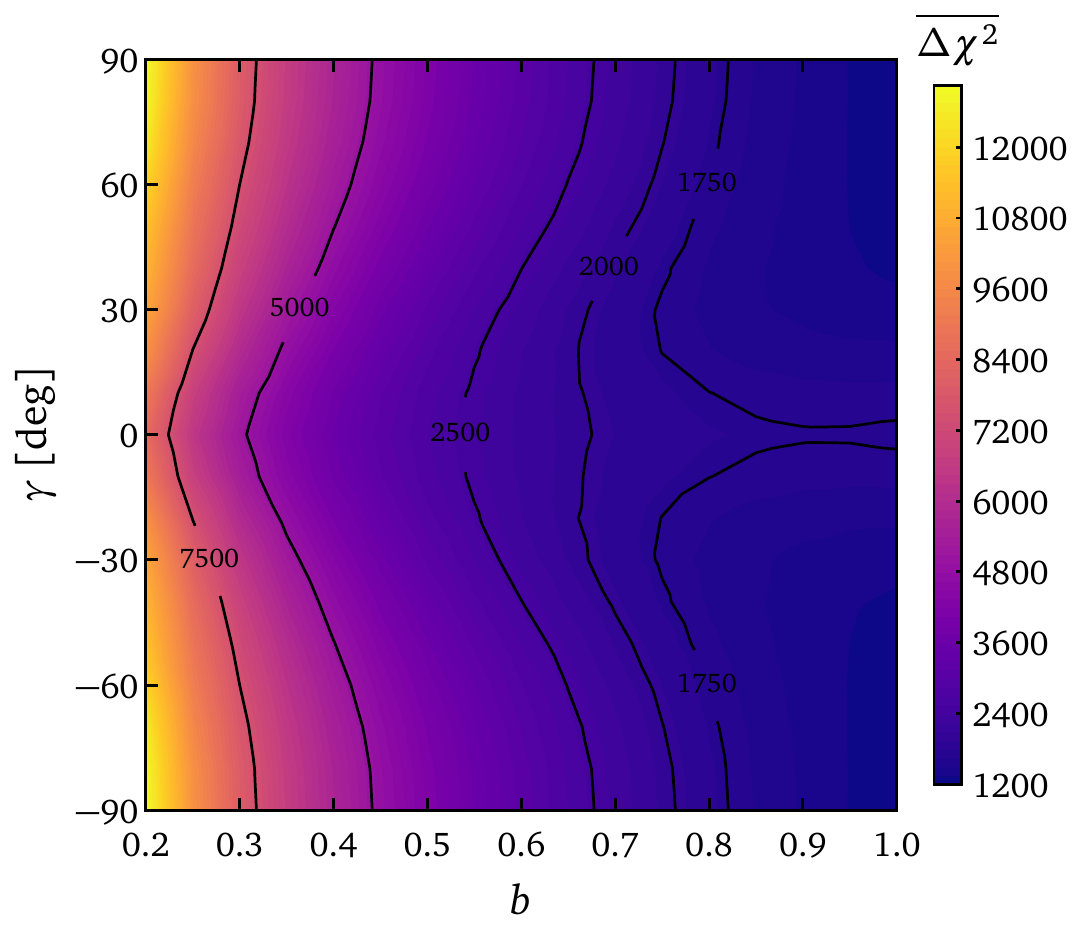} \\
    \includegraphics[width=0.32\textwidth]{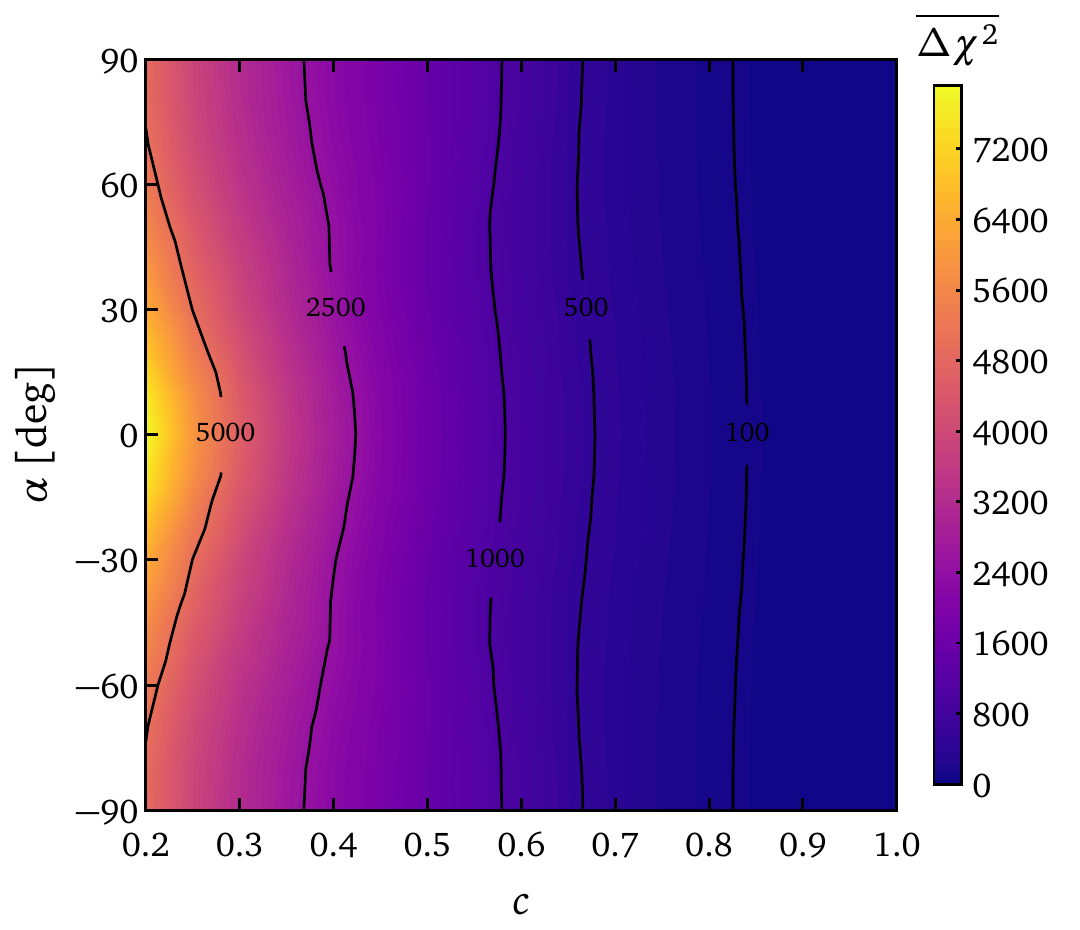}    
    \includegraphics[width=0.32\textwidth]{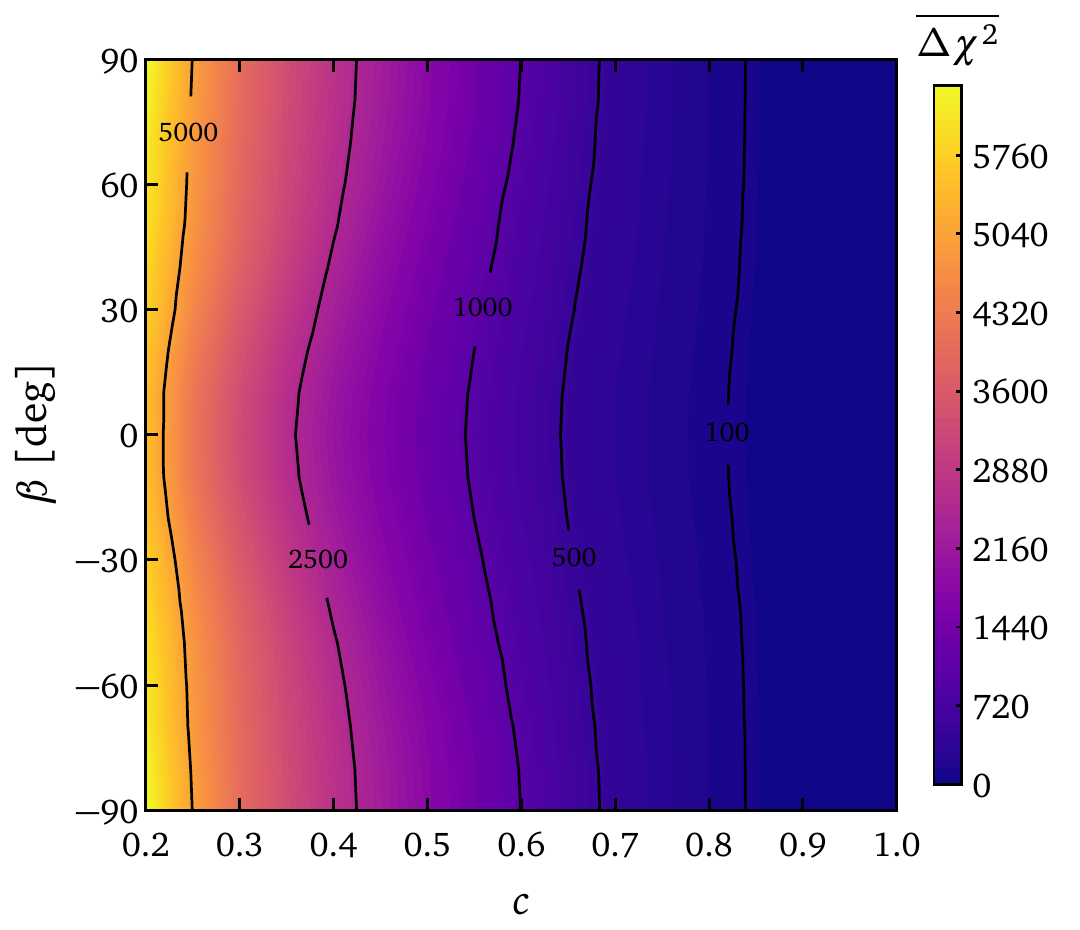}
    \includegraphics[width=0.32\textwidth]{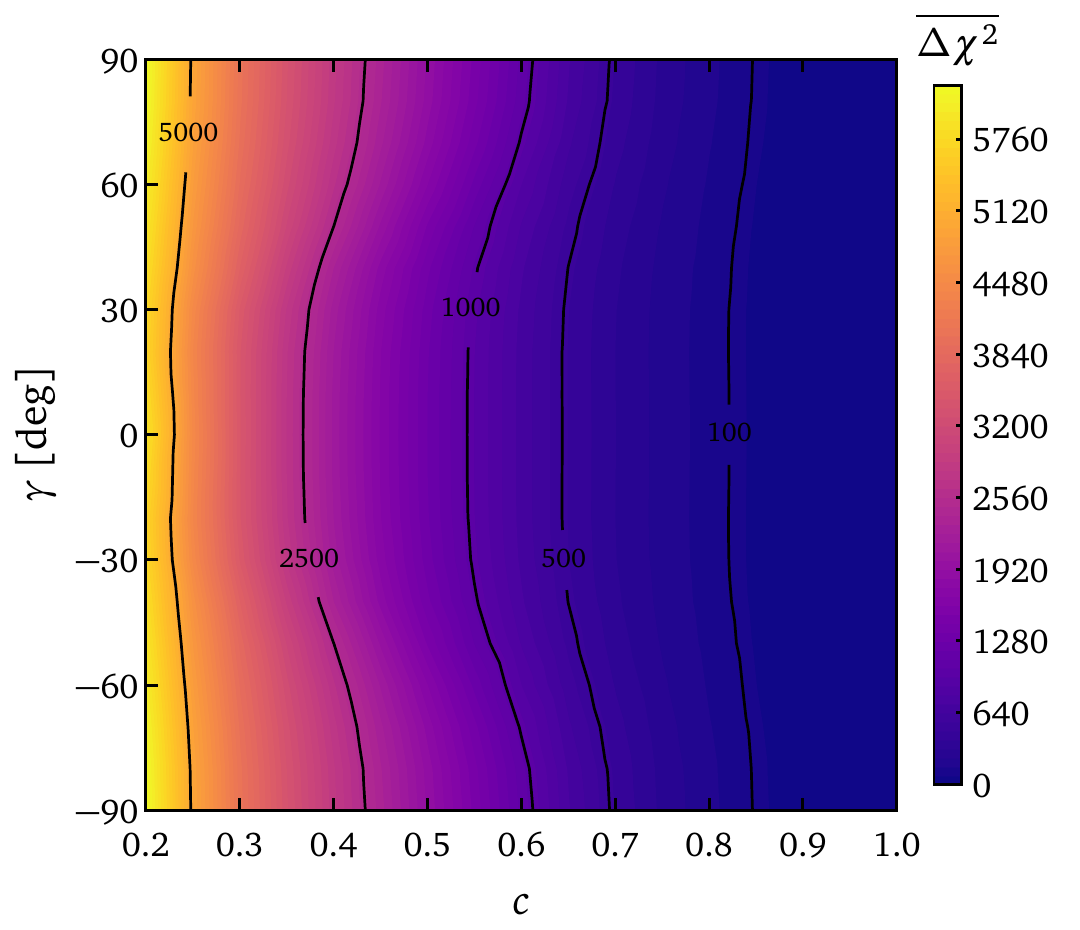} \\
     \par\noindent
    \begin{minipage}[c]{0.32\textwidth}
        \includegraphics[width=\linewidth]{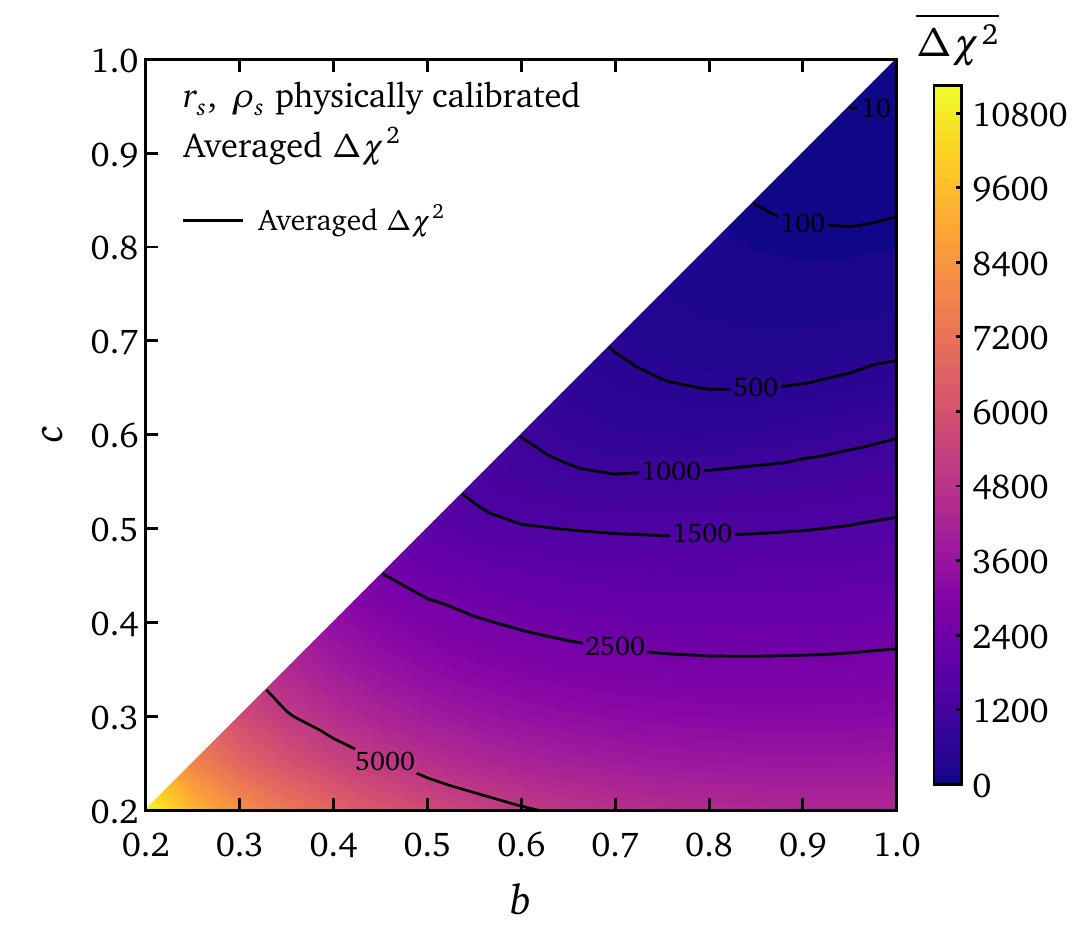}
    \end{minipage}%
    \hspace{0.02\textwidth}%
    \begin{minipage}[c]{0.64\textwidth}
        \captionsetup{width=\linewidth, margin=0pt}
        \caption{\em \textbf{Averaged morphological differences
        for physically calibrated scale parameters.}
        The averaged $\Delta\chi^2$
        (eq.~\eqref{eq:results_mean_profile}) is shown in seven
        parameter planes for physically calibrated $r_s$ and $\rho_s$.
        The upper and middle rows show $b$ and $c$ versus the
        Euler angles, respectively; the bottom panel shows $(b,c)$.
        At each point, the MDE is averaged over
        the remaining geometrical parameters.
        The black contours indicate selected values of
        $\overline{\Delta\chi^2}$.}
        \label{fig:mean_chi_gaia}
    \end{minipage}
\end{figure}

Figure~\ref{fig:mean_chi_gaia} presents
the averaged-MDE in the same seven parameter
planes of figure~\ref{fig:min_chi_fixed}. Here, however, we focus on the case 
in which the scale parameters of each
configuration are calibrated on the adopted Milky Way
normalisation conditions.
Indeed, we have checked that these averaged maps do not exhibit significant differences when obtained with fixed rather than with physically calibrated scale parameters.
Compared with the minimum-profiled results, the averaged
maps exhibit an overall slightly more pronounced dependence on the orientation angles.
In the top left panel of 
figure~\ref{fig:mean_chi_gaia}, corresponding to the
$(b,\alpha)$ plane, the dependence on $\alpha$
becomes less pronounced as $b$ decreases, and vanishes at $b=0.2$, where the halo is prolate and $\alpha$ has no effect; for $b\gtrsim0.5$, the averaged-MDE around $\alpha=0^\circ$ is about $40$--$60\%$ larger than at $\alpha=\pm90^\circ$.
In the $(b,\beta)$ and $(b,\gamma)$ planes (the remaining panels in the top row of figure~\ref{fig:mean_chi_gaia}), in contrast to the behaviour observed in the $(b,\alpha)$ plane, larger morphological deviations are found towards larger absolute values of $\beta$ and $\gamma$ for $b\lesssim0.5$. This dependence weakens as $b$ increases, vanishes around $b\simeq0.8$ and is reversed for nearly oblate haloes.

In the middle row, the dependence on $c$ is
particularly pronounced: between $c=0.2$ and
$c\simeq0.85$ the averaged-MDE decreases by almost
two orders of magnitude, so that the contours are
approximately vertical in all three planes. At fixed $c$, the angular dependence is nevertheless
not negligible. The  averaged-MDE is generally larger at large
absolute values of $\beta$ and $\gamma$, by up to about
$45$--$60\%$ at intermediate flattening, $c\simeq0.5$, while
in the $(c,\alpha)$ plane the angular dependence is weaker
and not monotonic. For $c\lesssim 0.25$, the angular dependence is reduced by the configurations that
cannot be calibrated within $2\sigma$
(see section~\ref{sec:parameter_calibration}). These are more frequent
at large absolute values of the Euler angles and yield
smaller values of the MDE, lowering the average
there by up to about $30\%$ at $c=0.2$. The planes involving $b$ are
essentially unaffected, with changes in the average
below $5\%$, except for $b\lesssim0.35$ around $\beta\simeq0^\circ$ and $\gamma\simeq0^\circ$, where the configurations that cannot be calibrated within $2\sigma$ (see section~\ref{sec:parameter_calibration}) lower the average by up to about $20\%$.

The bottom panel of figure~\ref{fig:mean_chi_gaia}
shows a progressive increase in the averaged-MDE towards smaller values of
both intrinsic axis ratios.
Over most of the parameter plane, the dependence
on $c$ is more pronounced than that on $b$,
with the latter becoming increasingly relevant
when both axis ratios approach very small values.
Unlike in the minimum-profiled maps, the axisymmetric
boundaries are no longer associated with distinct
regions of particularly small morphological deviations.
This indicates that, although specific orientations
of axisymmetric haloes can reproduce annihilation
morphologies close to the spherical reference,
these orientations do not dominate the distribution
of configurations contributing to the average.

The averaged results thus suggest that, although
orientation can be crucial for individual configurations,
the overall magnitude of the morphological deviations
is primarily governed by the intrinsic shape of the halo,
with the minor-to-major axis ratio (i.e.~$c$) playing a particularly
important role.
It is therefore natural to return to the intrinsic
axis-ratio plane to examine in more detail the
similarities and differences between the fixed and
physically calibrated scans and, more importantly,
to establish where the halo shapes motivated by
observations and simulations lie within this
distribution of morphological deviations.

\medskip

\begin{figure}[!t]
    \centering
    \includegraphics[width=0.48\textwidth]{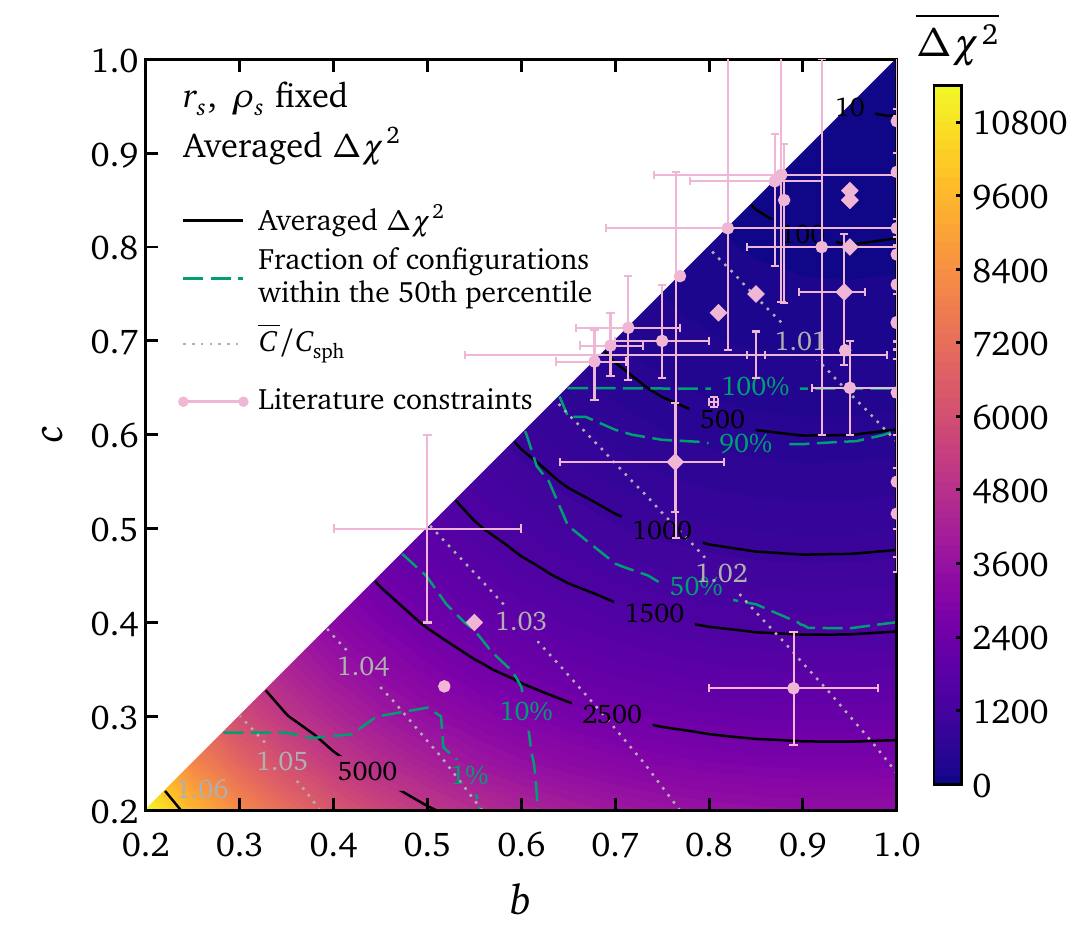}    
    \includegraphics[width=0.48\textwidth]{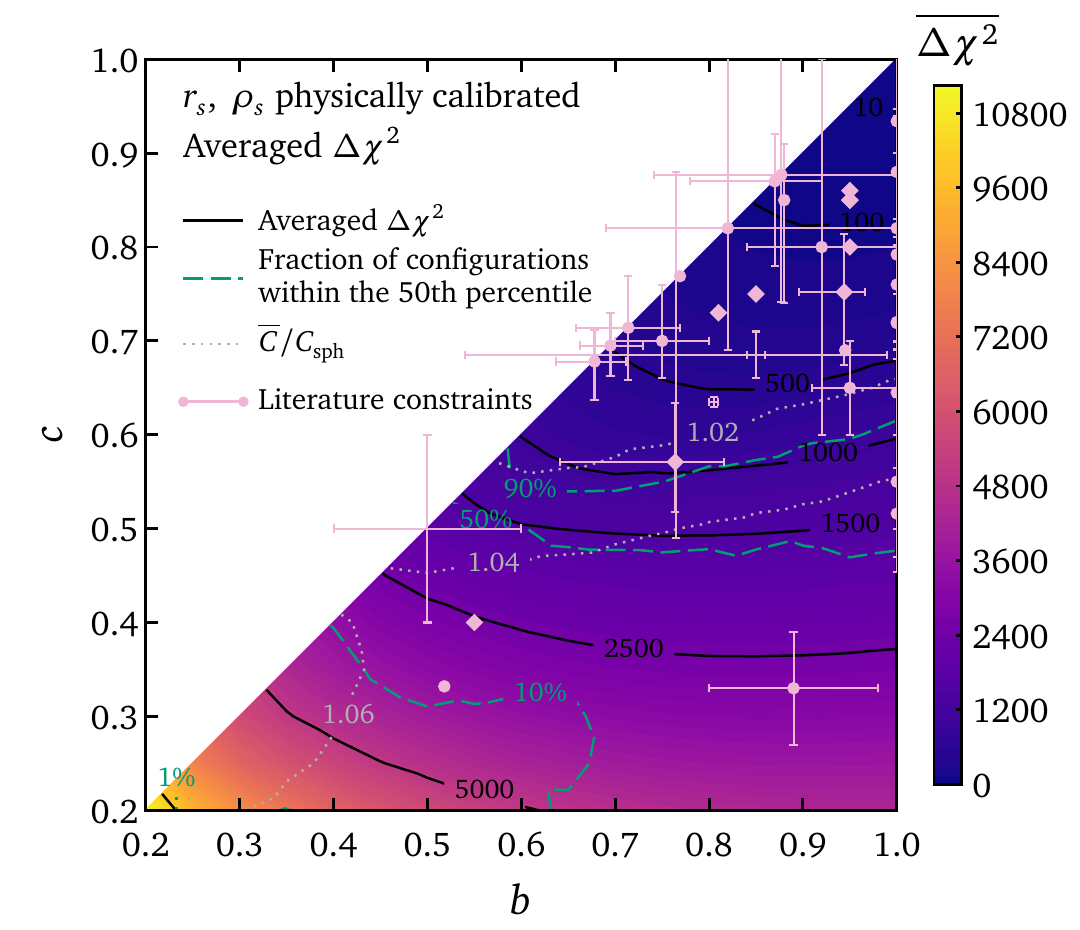}  
    \caption{\em \textbf{Averaged morphological differences
    in the intrinsic axis-ratio plane.}
    The averaged $\Delta\chi^2$ is shown in the $(b,c)$
    plane for fixed (left) and physically calibrated (right)
    scale parameters.
    The black contours indicate selected values of
    $\overline{\Delta\chi^2}$.
    The green dashed contours indicate the fraction of
    configurations lying below the global 50$^{\rm th}$ percentile,
    computed separately for each scan.
    The grey dotted contours indicate the average
    concentration ratio $\overline{C}/C_{\mathrm{sph}}$,
    with $C^{\mathrm{fixed}}_{\mathrm{sph}}=0.543$ and
    $C^{\mathrm{phys\,cal}}_{\mathrm{sph}}=0.546$ for the fixed and
    physically calibrated scans, respectively.
    The pink points indicate the intrinsic axis ratios
    of the halo configurations reported in the literature
    and discussed in section~\ref{sec:state_of_the_art}.}
    \label{fig:mean_conc_perc_literature}
\end{figure}

Figure~\ref{fig:mean_conc_perc_literature}
compares the averaged-MDE in the
$(b,c)$ plane for the fixed and physically calibrated
scans, together with contours of the fraction of
configurations lying below the global 50$^{\rm th}$ percentile,
$f_{<50}$, and of the corresponding average concentration
ratio, $\overline{C}/C_{\mathrm{sph}}$.

As anticipated above, the averaged-MDE
exhibits a remarkably similar qualitative behaviour in the
two scans, increasing towards smaller values of both
intrinsic axis ratios and reaching comparable maximum
values, $\overline{\Delta\chi^2}\simeq 10^{4}$.
The
physical calibration of the scale parameters (right panel) does
not substantially modify the overall structure of
the averaged-MDE, but shifts its contours
towards larger values of $c$: for instance, the
$\overline{\Delta\chi^2}=2500$ contour moves from
$c\simeq 0.27$ to $c\simeq 0.37$ for nearly
oblate haloes.
This behaviour is reminiscent of that observed for
the maximised-MDE, although the averaged-MDE exhibits a more pronounced dependence on
both intrinsic axis ratios, particularly in the region
of strongly triaxial haloes.

The percentile fraction contours also exhibit a similar
structure in the two scans.
Large fractions of configurations lying below the
global 50$^{\rm th}$ percentile are found in the region of
moderately flattened and nearly spherical haloes,
while the fraction progressively decreases towards
smaller values of both intrinsic axis ratios.
The decrease is particularly pronounced towards
small values of $c$, consistently with the behaviour
of the averaged-MDE. In the physically calibrated scan, for $b\gtrsim 0.8$ the fraction instead remains at about $25$--$45\%$ down to $c=0.2$. Down to $c\simeq0.35$ most of these configurations are calibrated within $2\sigma$, whereas for smaller $c$ an increasing share of them, almost all for $c\leq0.25$, is not.
The simultaneous increase in the averaged-MDE 
and decrease in the percentile fractions indicate
that the large average morphological deviations
associated with strongly flattened haloes are not
merely driven by a few extreme orientations, but
reflect a more general property of the sampled
configurations.
We recall, however, that the percentile thresholds
are determined separately for each scan, so that
similar fractions do not necessarily correspond to
the same absolute values of $\Delta\chi^2$.

The average concentration ratio generally increases
towards smaller intrinsic axis ratios, although the
detailed structure of the contours differs between
the two scans.
The displayed contours reach values of approximately
$1.06$ in both scans, corresponding to an average
enhancement in concentration of about $6\%$ with
respect to the corresponding spherical benchmark.
As already observed for the minimum- and
maximum-profiled results, the concentration contours
do not necessarily follow those of the averaged-MDE.
The physical calibration of the scale parameters
can therefore modify the radial distribution of
the annihilation signal while largely preserving
the qualitative dependence of the averaged-MDE on the intrinsic halo shape.

\medskip

To connect these results with the current understanding
of the Milky Way DM halo, we superimpose on both panels
of figure~\ref{fig:mean_conc_perc_literature} the determinations from the literature discussed in section~\ref{sec:state_of_the_art}.
Most of these determinations populate the region of
moderately flattened haloes, associated with relatively
small values of the averaged-MDE
and large fractions of configurations lying below
the global 50$^{\rm th}$ percentile.
Notable exceptions are the strongly flattened
configuration of the near-solar reconstruction of
ref.~\cite{putney2026clearpotentialrevealinglocaldark}, the strongly triaxial configuration obtained
in ref.~\cite{Vasiliev_2020} when neglecting the LMC and the results obtained from a non-radiative simulation in ref.~\cite{Zemp_2012},
which occupy regions associated with larger average
morphological deviations. All the literature points lie in regions where the
scale parameters can be calibrated within $2\sigma$ for
all the sampled orientations, with the exception of the
configuration of
ref.~\cite{putney2026clearpotentialrevealinglocaldark},
at $c=0.33$, where this holds for more than $80\%$
of them.

It is important to stress that the values of the
averaged-MDE at the positions of the literature
points do not necessarily represent the morphological deviations
of the individual halo configurations reported in
those studies.
Rather, they characterise the average morphological
behaviour associated with their intrinsic axis
ratios across the sampled orientations.
The morphology of an individual literature
configuration can differ substantially from this
average, as illustrated by the annihilation
$J$-factor maps shown in
figure~\ref{fig:jfactor_panel}.

\section{Summary and conclusions}
\label{sec:conclusions}

In this work, we have studied the shape and orientation of triaxial DM haloes in the Milky Way, with the goal of establishing whether they can produce an annihilation morphology that is distinguishable from a spherical reference. 
This issue is, in general, central for indirect DM searches based on gamma rays, and is also particularly relevant in the context of the study of the GCE, whose morphology has been exploited in order to obtain clues to its origin. 
However, the conventional association of a spherical morphology with DM annihilation, and of an elongated, asymmetric morphology with an unresolved population of faint astrophysical sources, may no longer be
sufficient to discriminate between the two hypotheses, in light of recent results pointing to non-spherical DM haloes.
Quantifying the morphological differences between the competing hypotheses is therefore crucial to determine the source of the excess. 

\smallskip

We have constructed the formalism needed to describe and manipulate arbitrary triaxial DM haloes. Each individual halo configuration is specified by the three semi-axes $a, b, c$, with $a>b>c$ and conventionally $a=1$ (or equivalently $p=b/a$ and $q=c/a$), which determine its intrinsic shape, and by the three Euler angles $\alpha, \beta, \gamma$ which define its orientation. 
We note that our formalism limits itself to the case in which the intrinsic shape of a halo and its orientation do not vary with galactocentric distance. 
While deformed and twisted haloes are in principle possible, including these further degrees of freedom would not only go beyond the scope of this work but would also be not particularly motivated (as argued in section~\ref{sec:Jfactor}). 

We have then presented an extensive survey of the literature, collecting the determinations of Galactic halo shapes and orientations obtained from dynamical constraints (mostly limiting to recent, post-{\sc Gaia} studies) and from numerical simulations. To our knowledge, such a systematic mapping of the existing results had not been performed yet, and constitutes a precious snapshot of the current knowledge. The determinations are detailed in tables~\ref{tab:dyn_constraints} and~\ref{tab:sims}, and in figures~\ref{fig:pq} and~\ref{fig:beta_gamma}. 

\smallskip

Concerning the Galactic DM density profile, we have adopted a standard generalised NFW profile, adapted to the triaxial case, with an inner slope $\text{\textramshorns}=1.26$. 
Its scale parameters $r_s$ and $\rho_s$ are determined according to two different strategies: either kept fixed at reference values $r_s=20~\mathrm{kpc}$ and $\rho_s=1~\mathrm{GeV\,cm^{-3}}$, or calibrated in order to satisfy the two normalisation conditions on the local DM density and the total virial mass of the Galaxy (see section~\ref{sec:spherical_haloes}). 
The two strategies are complementary: the former allows us to isolate the morphological effect of the halo geometry on the gamma-ray signal, while the latter evaluates this effect in physically motivated realisations of the halo. 
Their comparison also allows us to assess how the interplay between geometry and the scale parameters affects the morphological differences with respect to the spherical reference.

\smallskip

We then defined a number of quantities aimed at assessing the dissimilarities between the explored configurations.
The {\em morphological difference estimator (MDE)}, defined in eq.~\eqref{eq:chi2_definition}, quantifies the global difference in the pixel-by-pixel annihilation signals produced by an arbitrary triaxial configuration and a reference spherical one. 
Although simple and not intended as a formal statistical test, it effectively captures the diversity among the configurations, and allows us to organise them in the complex multi-dimensional space of shape and orientation parameters. 
The other quantities are derived from the MDE. 
The {\em minimised-MDE} (eq.~\eqref{eq:results_min_profile}) selects the configuration that is most similar to the spherical one, having fixed two parameters.
On the contrary, the {\em maximised-MDE} (eq.~\eqref{eq:results_max_profile}) picks the one that is farthest from the spherical reference. 
The {\em averaged-MDE} (eq.~\eqref{eq:results_mean_profile}) weights all the configurations possible for a given choice of two parameters, thus providing a complementary perspective to the minimised and maximised extrema and revealing the overall dependence of the annihilation morphology on the intrinsic geometry of the halo rather than
the behaviour of peculiar orientations.
Taken together, the minimised, maximised, and averaged results provide complementary information on the morphological impact of departures from spherical symmetry.
We also defined {\em global percentile fractions} (eqs.~\eqref{eq:results_fraction_below} and ~\eqref{eq:results_fraction_above}) that help describe how configurations populate the MDE space, e.g.~whether they cluster close to the most spherical or the least spherical configurations or rather distribute themselves more evenly. 
Finally, we defined the {\em radial concentration} relative to the spherical one (eq.~\eqref{eq:results_concentration}), which quantifies how centrally peaked the emission is for a given configuration.

\medskip

Our findings are multipronged.
First, we find, as perhaps expected, that the intrinsic axis ratios (i.e.~$b$ and $c$) are the most important parameters in the determination of the range and overall distribution of morphological deviations from sphericity. 
However, the orientations (identified by $\alpha, \beta$ and $\gamma$) can substantially reduce the differences with respect to the spherical reference, by orienting the halo so that its projection resembles a round one.

Second, we note that the physical calibration of the scale parameters of the DM density profile affects the extent to which these differences can be compensated through orientation, but in an unequal way depending on which quantity is considered. The minimised-MDE (and the concentration) is more affected, while the  averaged-MDE and (to a large extent) the maximised-MDE are less so. 
In other words, the configurations that mimic well sphericity are more difficult to find if the DM density profile is calibrated with the  normalisation conditions, but the bulk of the configurations, as well as the maximally non-spherical ones, are mostly not affected. 

Our third, and main, conclusion is that, when comparing with the literature results, we find that most of the halo shapes motivated by observations and simulations occupy regions of relatively small average morphological deviations, i.e.~relatively difficult to distinguish from spherical. 
However, their specific orientations remain crucial for determining the morphology of the actual annihilation signals.

\medskip

We stress that our study is carried out without assuming any specific particle
physics model for DM annihilations, nor any instrument response functions. It therefore provides a baseline framework that can be tailored to the requirements of specific indirect detection studies.
Looking ahead, the application of this formalism to concrete study cases such as the GCE, and the comparison with actual flux maps from, e.g., {\sc Fermi-Lat} will allow us to gain quantitative insight on the origin of such emissions, and assess the extent to which it is possible to discriminate between a spherical DM emission, a triaxial DM emission and an emission correlated with an astrophysical population.

\small
{\section*{Acknowledgements}
\footnotesize{
The authors thank J.~Nibauer and Shi Shao for useful communications, and acknowledge the hospitality of the Institut d'Astrophysique de Paris ({\sc Iap}) where part of this work was done. M.C. also acknowledges the hospitality of the Theory Department at {\sc Cern} and of the {\sc Tsung-Dao Lee Institute} (Shanghai), the latter in the context of the {\sc Sorbonne-Tdli} collaboration.}

\footnotesize{
\noindent {\bf Funding and research infrastructure}:
This project has received financial support from the {\sc Cnrs} through the {\sc Miti} interdisciplinary programmes ({\sc Gamma-Nu} project).
SM and MS acknowledge the support of the French {\em Agence Nationale de la Recherche} (ANR) under the grant ANR-24-CPJ1-0121-01.}

\footnotesize{
\noindent {\bf AI statement}:
The authors acknowledge the use of OpenAI's \texttt{ChatGPT} and Anthropic's \texttt{Claude} for the optimisation of the analysis and plotting codes in \texttt{python}, for cross-checks of the calculations and of the literature conversions, and for the editing of the text. The scientific ideas, the analysis choices and the interpretation of the results are those of the authors. All AI-assisted output was checked, reviewed and edited by the authors, who take full responsibility for the content of this paper.}
}

\appendix
\section{Conversions}
\label{app:conversion_formalism}

To express literature results  presented in section~\ref{sec:state_of_the_art} in the unified  geometrical convention introduced in section~\ref{sec:formalism}, we have used the following conversions. The codes are those listed in the last column of tables~\ref{tab:dyn_constraints} and~\ref{tab:sims}.

\paragraph{AR (axis ratios).} Published axis ratios are rewritten with $a\geq b\geq c$ and
normalised to the major axis, $p=b/a$, $q=c/a$. Inverse ratios are inverted,
$b/a=(a/b)^{-1}$, $c/a=(a/c)^{-1}$; ratios relative to $c$ give
$b/a=(b/c)/(a/c)$, $c/a=1/(a/c)$. If the axes are labelled differently, they
are first identified by their physical meaning and then reordered. For
axisymmetric models the equality of the two equal axes is imposed.

\paragraph{ANG (angular range).} Owing to the symmetries described in section~\ref{sec:constraint_equivalence}, configurations with angles outside the range
$[-90^\circ,90^\circ]$ are mapped to equivalent configurations with angles within this range.

\paragraph{PA (principal axes).} Some studies report the galactic direction $(\ell,\glat)$ of one or more
principal axes or provide angles from which it can be derived. In our galactocentric frame, this direction corresponds to the unit vector
\begin{equation}
    \hat{\mathbf n}(\ell,\glat)=
    (-\cos\glat\cos\ell,\,-\cos\glat\sin\ell,\,\sin\glat).
    \label{eq:axis_direction}
\end{equation}
Since the rows of the rotation matrix $R$ of eq.~\eqref{eq:full_rotation_matrix} are the
major, intermediate and minor axes of the halo, the angles follow from matching
$\hat{\mathbf n}$ to the corresponding row.

If a single axis is given, we set $\alpha=0^\circ$, so that the intermediate axis lies in the
Galactic plane. This involves no loss of generality for axisymmetric haloes. For a major axis
pointing towards $(\ell,\glat)$ we obtain
\begin{equation}
    (\alpha,\beta,\gamma)=
    (0^\circ,\,\glat,\,180^\circ-\ell),
    \label{eq:major_axis_angles}
\end{equation}
and for a minor axis
\begin{equation}
    (\alpha,\beta,\gamma)=
    (0^\circ,\,90^\circ-\glat,\,360^\circ-\ell).
    \label{eq:minor_axis_angles}
\end{equation}
This applies to Erkal et al.~\cite{Erkal_2019}, Panithanpaisal et
al.~\cite{Panithanpaisal_2022}, Koposov et al.~\cite{Koposov_2023}, Shao et
al.~\cite{Shao_2020}, Dillamore and Sanders~\cite{Dillamore_2026} and Han et
al.~\cite{Han_2023b}.

If the directions of all three axes are known (Law and Majewski~\cite{Law_2010}, Vasiliev et
al.~\cite{Vasiliev_2020}, Zhu et al.~\cite{Zhu_2026}), we use them as the rows of $R$, choosing
their signs such that $R_{11}\geq0$, $R_{33}\geq0$ and $\det R=+1$, and
obtain the angles from its elements:
\begin{equation}
    \sin\beta=R_{13},\qquad
    \tan\gamma=-\frac{R_{12}}{R_{11}},\qquad
    \tan\alpha=-\frac{R_{23}}{R_{33}}.
    \label{eq:euler_extraction}
\end{equation}

\paragraph{CF (coordinate frame).} The reference frames and the definitions of the rotations
differ between publications, so that no single formula applies to all of them. The most common
difference is the position of the Sun: many studies adopt a right-handed galactocentric frame
with the Sun on the negative $x$-axis, which is related to ours by a rotation of $180^\circ$
around the $z$-axis, i.e.\ by the matrix $D=\mathrm{diag}(-1,-1,1)$. When a study provides the
direction of a principal axis in such a frame, we apply $D$ to the corresponding unit vector to
obtain $\hat{\mathbf n}$ of eq.~\eqref{eq:axis_direction}, and then derive the angles as described
in PA; these entries carry both codes.

Studies that describe the
orientation through a yaw angle $\psi$ (the azimuth of the major axis in the Galactic plane) and
a pitch angle $\theta$ (its inclination with respect to that plane), both defined as right-handed rotations, are converted as follows.
Nibauer and Bonaca~\cite{Nibauer_2025} place the Sun on the negative $x$-axis, which gives
$(\alpha,\beta,\gamma)=(0^\circ,\,-\theta,\,180^\circ-\psi)$. Putney et
al.~\cite{putney2026clearpotentialrevealinglocaldark} adopt the same frame as ours, so that
$(\alpha,\beta,\gamma)=(0^\circ,\,-\theta,\,-\psi)$. Vasiliev et
al.~\cite{Vasiliev_2020} define the orientation through a different sequence of Euler rotations,
with matrix $R_V$. Neglecting the small displacement of the Sun above the Galactic plane, we compute
$R_V D$, reorder its rows from the major to the minor axis, and extract the angles with
eq.~\eqref{eq:euler_extraction}.

\bibliographystyle{jsty3-author}
\bibliography{bibliography}

\end{document}